\documentclass[11pt,a4paper]{article}
\usepackage{amsmath, amsfonts,amssymb,mathtools,nicefrac,nccmath,cases}
\usepackage{microtype,booktabs,multirow}
\usepackage[scr]{rsfso}
\usepackage[usenames,dvipsnames,table]{xcolor}
\usepackage{dsfont}
\usepackage{bbm}
\usepackage{colortbl}
\usepackage{tikz}
\usepackage{verbatim}
\usetikzlibrary{shapes,arrows}
\usetikzlibrary{calc,shapes.callouts,shapes.arrows,bending,intersections}
\usetikzlibrary{shapes.geometric}
\usetikzlibrary{arrows.meta,arrows}
\usetikzlibrary{decorations.pathmorphing}
\usetikzlibrary{decorations.markings}
\usetikzlibrary{shapes.multipart}
\usetikzlibrary{tikzmark}
\usepackage{arydshln}
\usepackage{caption}
\usepackage{subcaption}
\usepackage{bm}
\usepackage[nosort]{cite}
\usepackage{colortbl}
\usepackage{amsthm}
\usepackage{soul}

\usepackage{xcolor}
\usepackage{lipsum}

\usepackage[percent]{overpic}

\usepackage[linktocpage=true]{hyperref}
\hypersetup{colorlinks=true,linkcolor=nicecolor,citecolor=nicecolor,urlcolor=nicecolor}
\definecolor{nicecolor}{rgb}{0.1, 0.3, 0.4}

\definecolor{blue}{rgb}{0.06, 0.3, 0.57}
\definecolor{Gray}{gray}{0.4}

\definecolor{nicecolor}{rgb}{0.1, 0.3, 0.4}
\definecolor{blue}{rgb}{0.06, 0.3, 0.57}
\definecolor{Gray}{gray}{0.4}
\colorlet{tableheadcolor}{gray!15} 
\colorlet{tablerowcolor}{gray!7} 

\usepackage[most]{tcolorbox}

\newtcolorbox[auto counter, number within=section]{principlebox}[1][]{
  title={\textbf{Imaginary Wormhole Spectral Principle (IWSP)}
         \hfill(\thetcbcounter)},
  colback=gray!5,
  colframe=white,
  fonttitle=\centering,
  sharp corners,
  boxrule=0.8pt,
  #1
}

\def\hybrid{\topmargin -20pt    \oddsidemargin 0pt
	\headheight 0pt \headsep 0pt
	\textwidth 6.5in        
	\textheight 9in         
	\textwidth 6.25in       
	\textheight 9 in       
	\marginparwidth .875in
	\parskip 5pt plus 1pt 
	\jot = 1.5ex
}
\hybrid
\numberwithin{equation}{section}
\numberwithin{table}{section}
\usepackage{float}
\usepackage{tabularx}
\usepackage{multirow}
\usepackage{hhline}
\usepackage{stackengine}

\usepackage[most]{tcolorbox}

\newcolumntype{D}{>{\centering\arraybackslash}X}
\newcolumntype{L}{>{$}l<{$}}
\newcolumntype{R}{>{$}r<{$}}
\newcolumntype{C}{>{$}c<{$}}
\usepackage{IEEEtrantools}

\newcommand{\beq}{\begin{equation}}  \newcommand{\eeq}{\end{equation}}
\newcommand{\bal}{\begin{aligned}}   \newcommand{\eal}{\end{aligned}}
\newcommand{\bea}{\begin{eqnarray}}  \newcommand{\eea}{\end{eqnarray}}
\def\beqa{\begin{eqnarray}}
\def\eeqa{\end{eqnarray}}

\newcommand{\bmat}{\left(\begin{array}}
\newcommand{\emat}{\end{array}\right)}

\usepackage{cancel}

\usepackage[section]{placeins} 

\newcommand{\be}{\begin{equation}}
\newcommand{\ee}{\end{equation}}

\definecolor{Gray}{gray}{0.95}
\definecolor{darkspringgreen}{rgb}{0.09, 0.45, 0.27}
\definecolor{darkseagreen}{rgb}{0.56, 0.74, 0.56}
\definecolor{darkmouthgreen}{rgb}{0.05, 0.5, 0.06}
\definecolor{darkcyan}{rgb}{0.0, 0.55, 0.55}

\newcounter{prediction}
\newcommand{\predtitle}[1]{\refstepcounter{prediction}\label{#1}\centerline{\bf Prediction \theprediction}}
\DeclareRobustCommand{\Pred}[1]{\hyperref[pred:#1]{Prediction~\ref*{pred:#1}}}

\newcounter{refprediction}
\newcommand{\refpredtitle}[1]{\refstepcounter{refprediction}\label{#1}\centerline{\bf Refined Prediction \therefprediction}}
\DeclareRobustCommand{\RefPred}[1]{\hyperref[refpred:#1]{Refined Prediction~\ref*{refpred:#1}}}

\def\d {{\rm d}}
\def\del          {\partial}

\def\ii           {{\rm i}}

\def\Re           {{\rm Re\hskip0.1em}}
\def\Im           {{\rm Im\hskip0.1em}}

\def\cala         {{\cal A}}

\def\calc         {{\cal C}}
\def\cald         {{\cal D}}
\def\cale         {{\cal E}}
\def\calf         {{\cal F}}
\def\calg         {{\cal G}}

\def\calj         {{\cal J}}

\def\call         {{\cal L}}
\def\calm         {{\cal M}}
\def\caln         {{\cal N}}
\def\calo         {{\cal O}}
\def\calp         {{\cal P}}

\def\cals         {{\cal S}}

\def\calu         {{\cal U}}

\def\calw         {{\cal W}}

\def\caly         {{\cal Y}}

\def\Pl      {{\text{\tiny P}}}

\def\sfA         {\mathsf{A}}
\def\sfB         {\mathsf{B}}
\def\sfC         {\mathsf{C}}
\def\sfD         {\mathsf{D}}
\def\sfE         {\mathsf{E}}

\def\sfM         {\mathsf{M}}

\def\sfP         {\mathsf{P}}

\def\sfU         {\mathsf{U}}
\def\sfV         {\mathsf{V}}
\def\sfW         {\mathsf{W}}

\def\sfY        {\mathsf{Y}}

\def\Pl      {{\text{\tiny P}}}
\def\tP      {{\text{\tiny P}}}
\def\tR      {{\text{\tiny R}}}
\def\tL      {{\text{\tiny L}}}

\def\tE      {{\text{\tiny E}}}

\usepackage{xcolor}
\definecolor{colorloc1}{RGB}{0,0,102}  
\definecolor{colorloc2}{RGB}{0,125,253} 
\usepackage[framemethod=default]{mdframed}
\newmdenv[skipabove=10pt,
skipbelow=7pt,
rightline=false,
leftline=true,
topline=false,
bottomline=false,
linecolor=colorloc1,
backgroundcolor=colorloc2!5,
innerleftmargin=4pt,
innerrightmargin=0pt,
innertopmargin=0pt,
leftmargin=2pt,
rightmargin=0pt,
linewidth=2pt,
innerbottommargin=0pt]{lbBox}

\begin{document}

\baselineskip=14pt
\parskip 5pt plus 1pt

\vspace*{-1.5cm}
\begin{flushright}    
  {\small 
  }
\end{flushright}

\vspace{2cm}
\begin{center}        

\textbf{\textsc{\huge Wormholes as  detectors}}\\
\vspace{3mm}
\textbf{\textsc{\huge  in the $\caln=2$ axiverse}}\\[.3cm]  


\end{center}

\vspace{0.5cm}
\begin{center}        
{\large Fabio Apruzzi and  Luca Martucci}
\end{center}

\vspace{0.15cm}
\begin{center}  
 \emph{Dipartimento di Fisica e Astronomia ``Galileo Galilei",  Universit\`a degli Studi di Padova} \\ 
\emph{\& INFN Sezione di Padova, Via F. Marzolo 8, 35131 Padova, Italy}
\\
\end{center}

\vspace{2cm}


\begin{abstract}

\noindent We investigate the implications of the Imaginary Distance Bound (IDB) in four-dimensional $\mathcal{N}=2$ axiverse models, exploring how axion wormholes with analytically extended Dirichlet boundary conditions can act as detectors of quantum gravity corrections. We first clarify how rational axion shifts survive at the quantum level as non-invertible symmetries, which underlie the fixed-charge spectral decomposition of the wormhole path integral. This sets the stage for formulating an Imaginary Wormhole Spectral Principle (IWSP), according to which this spectral decomposition encodes coarse-grained information about the fundamental instantons required by the IDB. Together, the IDB and the IWSP predict infinite towers of instanton corrections to the prepotential and require the corresponding instanton actions to remain non-negative throughout the enlarged quantum moduli space. We test these predictions in type IIA compactifications on Calabi--Yau threefolds and find that they hold in every model we consider. In particular, the instanton actions stay non-negative, and the bound is saturated only at infinite field distance.

\end{abstract}

\thispagestyle{empty}
\clearpage

\setcounter{page}{1}


\newpage

  \tableofcontents


\section{Introduction and summary }

Recent proposals \cite{DiUbaldo:2026rly,Maldacena:2026jqd} argue that wormhole contributions to  gravitational path integral amplitudes  with imaginary Dirichlet boundary conditions provide IR diagnostics of theories lacking a consistent UV completion. In this paper, as in \cite{Licciardello:2026roi}, we will loosely refer to such wormhole contributions as \emph{imaginary wormholes}. In the Euclidean description emphasized in \cite{Maldacena:2026jqd}, imaginary wormholes are saddles along which the moduli traverse a universal imaginary distance $D_{\text{\tiny IDB}}$, depending only on the effective field theory (EFT) dimension \cite{Arkani-Hamed:2007cpn}. This motivated  a  formulation  of the {\em Imaginary Distance Bound (IDB)} \cite{DiUbaldo:2026rly,Maldacena:2026jqd} that states that, in a quantum gravity theory, there should
be some effect that renders the low-energy EFT invalid
either at or before $D_{\text{\tiny IDB}}$, as the asymptotic values of the moduli are extended to imaginary values. In simple axion models, the complementary description emphasized instead in  \cite{DiUbaldo:2026rly} decomposes each imaginary wormhole into fixed-charge saddles. As the boundary conditions approach the IDB, every term becomes of order one and the partition function diverges. This interpretation crucially relies on the presence of global axion shift symmetries, whose charges organize the decomposition.

According to \cite{DiUbaldo:2026rly,Maldacena:2026jqd}, the degeneration of imaginary wormholes signals a pathology of the EFT (see also \cite{DiUbaldo:2026tkx}), indicating that it must be modified by UV effects. In particular, although these modifications are strongly suppressed for real boundary conditions, they become increasingly important upon analytically continuing the boundary conditions to imaginary values, becoming sizable before the IDB is reached. Among the possible UV effects, the most natural candidates are fundamental instanton corrections -- namely corrections generated by non-solitonic point-like instanton configurations that cannot be resolved within the EFT description. These corrections typically break the global symmetries of the original theory and become of order one before the IDB is attained. This provides a concrete realization of the expected breaking of apparent global symmetries in quantum gravity \cite{Misner:1957mt,Hawking:1982dj,Banks:2010zn,Harlow:2018tng}; see also \cite{Harlow:2022gzl,Reece:2023czb}. In simple axion models, the relevant global symmetry is the axion shift symmetry, the fixed-charge wormholes are the axion wormholes first constructed in \cite{Giddings:1987cg}, and the IDB implies a specific form (already proposed in \cite{Montero:2015ofa} based on other arguments) of the axion Weak Gravity Conjecture~\cite{DiUbaldo:2026rly,Maldacena:2026jqd}; see also~\cite{Licciardello:2026roi} for the generalization to multiple axions coupled to U(1) gauge fields, where rational axion shift symmetries are realized as non-invertible symmetries. In a sense, the presence of an apparent low-energy global symmetry  allows for the existence of imaginary wormholes, which in turn signal that the EFT under consideration is incomplete.

In this paper we will focus on $\caln=2$ axiverse models characterized by global axion shift symmetries, albeit generically realized in a non-invertible way. For our purposes, we can therefore specialize the general IDB to the following more specific statement for axiverse models:

\smallskip

\noindent
\refstepcounter{equation}\label{IDB}%
\makebox[\linewidth][c]{%
  \begin{minipage}[c]{0.86\linewidth}
  \begin{tcolorbox}[
    width=\linewidth,
    title={\centering  Axion Imaginary Distance Bound},
    colback=gray!3,
    colframe=black!70,
    colbacktitle=gray!12,
    coltitle=black,
    fonttitle=\bfseries,
    sharp corners,
    boxrule=0.5pt,
    boxsep=1.2mm,
    left=0.5mm, right=0.5mm,
    top=0.5mm, bottom=0.5mm,
    before skip=0pt,
    after skip=0pt
  ]
  Consider an axiverse EFT with axion shift symmetries and admitting a family of imaginary axion wormholes. Any UV completion compatible with quantum gravity must introduce fundamental instanton corrections that break the axion shift symmetries and invalidate the EFT description at or before reaching  $D_{\text{\tiny IDB}}$, as the asymptotic axion values are analytically continued along the directions selected by the imaginary axion wormholes.

  \end{tcolorbox}
  \end{minipage}%
  \rlap{\hspace{1em}\textup{(\theequation)}}%
}\par

\smallskip

\noindent In this paper, whenever we mention the IDB, we implicitly refer to its more specific axion formulation \eqref{IDB}. Note that, unlike the more general formulations of the IDB proposed in \cite{DiUbaldo:2026rly,Maldacena:2026jqd}, \eqref{IDB} explicitly assigns to imaginary wormholes the role of determining the imaginary directions along which the axion IDB applies. A priori, the bound need not hold along arbitrary imaginary directions. This feature, which will play a key role in this paper, is already apparent in some of the examples of \cite{Maldacena:2026jqd} and was explicitly emphasized for $\caln=1$ axiverse models in \cite{Licciardello:2026roi}.

The role of wormholes in realizing the breaking of global symmetries in quantum gravity has been recognized since the 1980s; see, e.g., \cite{Abbott:1989jw,Coleman:1989zu,Kallosh:1995hi}. More recent works exploring the role of axion wormholes in constraining EFTs from quantum gravity include \cite{Montero:2015ofa,Brown:2015iha,Heidenreich:2015nta,Hebecker:2016dsw,Hertog:2017owm,Shiu:2018wzf,Daus:2020vtf,Andriolo:2020lul,Andriolo:2022rxc,Loges:2023ypl,Eichhorn:2024rkc} -- see \cite{Hebecker:2018ofv} for a review and a more comprehensive list of references, and \cite{Brennan:2017rbf,Palti:2019pca,vanBeest:2021lhn,Grana:2021zvf,Agmon:2022thq,VanRiet:2023pnx} for more general reviews on the  Swampland program \cite{Vafa:2005ui,Ooguri:2006in}. However, the perspective put forward in~\cite{DiUbaldo:2026rly,Maldacena:2026jqd} emphasizes that wormholes cannot be the sole mechanism responsible for the breaking of global symmetries. Rather, they should be viewed as signaling the presence of genuine UV effects that ultimately realize this symmetry breaking.

The string theory examples already discussed in \cite{Maldacena:2026jqd} suggest an even stronger version of the IDB, in which the divergent wormhole contribution should be interpreted as a coarse-grained manifestation of an infinite tower of fundamental instanton contributions. We promote this observation to the following: 

\smallskip

\noindent
\refstepcounter{equation}\label{IWSP}%
\makebox[\linewidth][c]{%
  \begin{minipage}[c]{0.86\linewidth}
  \begin{tcolorbox}[
    width=\linewidth,
    title={\centering Imaginary Wormhole Spectral Principle (IWSP)},
    colback=gray!3,
    colframe=black!70,
    colbacktitle=gray!12,
    coltitle=black,
    fonttitle=\bfseries,
    sharp corners,
    boxrule=0.5pt,
    boxsep=1.2mm,
    left=0.5mm, right=0.5mm,
    top=0.5mm, bottom=0.5mm,
    before skip=0pt,
    after skip=0pt
  ]
  In an EFT with axion shift symmetries, the fixed-charge spectrum of a
  divergent imaginary wormhole encodes coarse-grained data about the
  fundamental instantons realizing the corresponding IDB --- in particular,
  their charges and the form of the associated instanton corrections.
  \end{tcolorbox}
  \end{minipage}%
  \rlap{\hspace{1em}\textup{(\theequation)}}%
}\par

\smallskip

\noindent Like the axion IDB \eqref{IDB}, and even more directly, the IWSP depends on the detailed form of the wormhole contribution and therefore on the structure of the EFT. 

Testing the IDB and the IWSP in non-supersymmetric settings is challenging because controlled UV-complete models are scarce, while the EFT landscape allows considerable freedom. By restricting to four-dimensional $\caln=1$ axiverse models, \cite{Licciardello:2026roi} sharpened the predictions of the IWSP for Kähler potentials of the form $K=-\log P({\bm s})$, with $P({\bm s})$ a function of the saxions that is homogeneous of degree $k$.  For $k=3$, the IWSP predicts infinite towers of superpotential corrections generated by EFT instantons \cite{Lanza:2021udy,Martucci:2024trp}, providing a concrete realization of the Supersymmetric Genericity Conjecture \cite{Palti:2020qlc}. By contrast, the sectors with $k=1,2$ and $k\geq4$ appear to probe more general F-term and D-term corrections, respectively.
 
 Although more specific, these predictions remain difficult to test in UV complete models. Indeed, in string compactifications the relevant EFT instanton corrections predicted by the IWSP are generically associated with non-rigid Euclidean branes, whose contributions to the superpotential are difficult to control because of the presence  of non-universal bosonic and fermionic zero modes. Moreover, the analysis of \cite{Martucci:2024trp} indicates that the generation of superpotential or more general  F-terms is associated with imaginary wormholes whose fixed-charge constituents are marginally or completely degenerate. More precisely, while the analytically continued moduli trajectory traverses a finite imaginary distance, its saxionic  projection reaches an infinite field distance point. The degeneration is then associated with the infinite tower of massless states  expected by the Distance Conjecture \cite{Ooguri:2006in}.
 Hence, even whether these saddles contribute to the path integral at all is not obvious. It is therefore important to test the IWSP in settings that are under better  control, both at the EFT level and in their microscopic UV realization. 

In this paper, we address these issues in a closely related class of $\mathcal{N}=2$ axiverse models. As an important preliminary result, building on and completing the analysis of \cite{Apruzzi:2025byj}, we show that these models are characterized by the presence of \emph{non-invertible} axion shift symmetries. Although this result may at first appear unrelated to wormhole physics, it brings into even sharper focus the relevance of non-invertible symmetries in this context, as already emphasized in \cite{Licciardello:2026roi}. In particular, these symmetries provide the structural origin of a universal class of imaginary axion wormholes in these models and enable a fixed-charge spectral decomposition, thereby making it possible to test the IWSP.

As we will show, the implications of the IDB and the IWSP closely parallel those found for their $\mathcal{N}=1$ counterparts, while allowing for substantially greater control both within the EFT and over its UV completion. In particular, we consider the broad class of UV completions arising from type IIA compactifications on Calabi--Yau threefolds. In this setting, we provide compelling evidence for the IDB and the IWSP and obtain a more detailed understanding of the mechanisms through which they are realized.

In this respect, our two main results are the following:

\begin{itemize}

\item We argue that applying the IDB and the IWSP to $\mathcal{N}=2$ axiverses implies the existence of an infinite tower of corrections to the prepotential of the form $\exp(2\pi\ii\, q_i t^i)$, with charges belonging to an appropriately defined discrete cone, ${\bf q}=\{q_i\}\in\mathcal{C}^{\text{\tiny EFT}}_{\rm I}$, namely the cone $\mathcal{C}^{\text{\tiny EFT}}_{\rm I}$ of EFT instanton charges \cite{Lanza:2021udy,Martucci:2024trp}. In type IIA compactifications on Calabi--Yau threefolds, the  corrections predicted by the IWSP turn out to correspond to world-sheet instantons wrapping movable curve classes, a prediction that can be tested directly in several concrete examples using mirror symmetry and results from \cite{Alim:2021vhs,Gendler:2022ztv}.

\item In $\mathcal{N}=2$ axiverses, the combination of the IDB and the IWSP imposes strong constraints on the moduli space of the theory once the non-perturbative corrections due to fundamental instantons are taken into account. In particular, it implies that, in terms of the special coordinates $t^i$ introduced above, the entire non-perturbatively corrected moduli space must lie within the region defined by
\be
q_i\Im t^i\geq 0\,,\qquad \forall{\bf q}\in\mathcal{C}^{\text{\tiny EFT}}_{\rm I}\,.
\ee
This prediction can again be tested in concrete type IIA models using mirror symmetry, and we perform such tests explicitly in several examples. We also observe that this quantitative result resonates with a conjecture proposed by Aspinwall, Greene, and Morrison in \cite{Aspinwall:1993xz}; see also \cite{Witten:1996qb} for related remarks. With more than one modulus, the distinction between the effective cone and the extended K\"ahler cone becomes important. We study four two-moduli examples numerically, finding that the special coordinates remain inside the effective cone, as predicted. In one example they cross a wall of the extended K\"ahler cone, showing why the prediction involves movable curve classes rather than all effective ones. In another, the non-negativity bound is saturated, but only asymptotically, at infinite distance in moduli space.

\end{itemize}

The remainder of the paper is organized as follows. In Section~\ref{sec:4dmodels}, we introduce the $\caln=2$ axiverse models considered in this paper. Section~\ref{sec:noninv} discusses their non-invertible axion shift symmetries. In Section~\ref{sec:WH}, we study the wormhole solutions, their spectral decomposition and their relation to the IDB. Section~\ref{sec:IDBrealization} derives the predictions of the IDB and the IWSP for instanton corrections and the quantum-corrected moduli space. In Section~\ref{sec:tests}, we formulate these predictions for type IIA compactifications on Calabi--Yau threefolds. Section~\ref{sec:explCYtests} tests them using mirror symmetry,  discussing in some detail one- and two-moduli examples. Section~\ref{sec:conclusions} contains our conclusions. Appendix~\ref{app:constr} collects the consistency constraints on the EFT data, Appendix~\ref{app:shiftinv} derives the classical shift invariance, Appendix~\ref{app:non-minimal} proves the gauge invariance of the non-invertible defects, Appendix~\ref{app:cut} contains the proof of the one-modulus bounds, and Appendix~\ref{app:two-moduli} describes the numerical analysis of the two-moduli models.


\section{Four-dimensional $\caln=2$ axiverse models}
\label{sec:4dmodels}

In this section, we discuss several aspects of the four-dimensional $\caln=2$ supergravity theories on which we will focus. In particular, we consider models whose vector-multiplet sectors are maximally invariant under {\em classical} continuous axion-shift symmetries, in a sense to be made precise below. These models naturally admit uplifts to five-dimensional $\caln=1$ supergravity. In Section~\ref{sec:noninv}, we will see how these classical symmetries survive at the quantum level as {\em non-invertible} symmetries. 

We consider $\caln=2$ supergravity theories including $n$ U(1) vector multiplets. In the superconformal formulation, see e.g.\  \cite{Freedman:2012zz}, they are represented by $n+1$ complex superfields, whose lowest components are the complex scalars $X^I$, $I=0,\ldots,n$, where we can choose $ X^0$ to play the role of conformal compensator. We can then parametrize the physical complex moduli by
\be\label{specialcoord} 
t^i\equiv X^i/X^0\,.
\ee
We will refer to $t^i$ as the {\em special} coordinates of the moduli space.  

At the two-derivative level, the dynamics of the vector multiplet sector is decoupled from other matter sectors and  can be fully specified by a  holomorphic  prepotential $\calf( X)$, which is homogeneous of degree two:
\be 
\calf(\lambda X)=\lambda^2\calf( X)\,.
\ee

We will restrict ourselves to models 
with prepotential 
\be\label{N=2prep} 
\calf( X)=-\frac1{3!}\frac{\kappa_{ijk} X^i X^j X^k}{ X^0}+\frac12 y_{IJ} X^I X^J+\frac{\ii}{2}\rho( X^0)^2\,,
\ee
with 
\be\label{realpar} 
\kappa_{ijk},y_{IJ},\rho\in\mathbb{R}\,,
\ee
where $y_{IJ}=y_{JI}$ and $\kappa_{ijk}$ is totally symmetric. Of course, these constants cannot be  completely arbitrary, but must satisfy appropriate constraints in order to give a well defined EFT -- see Appendix \ref{app:constr}. Moreover, in Appendix \ref{app:shiftinv} it is explicitly shown that a prepotential of the form \eqref{N=2prep} is not only sufficient, but also {\em necessary}, to make the theory classically invariant under the continuous shift symmetries 
\be\label{axionshift} 
\left\{\begin{array}{l}
X^0\rightarrow X^0\\
X^i\rightarrow X^i+\alpha^iX^0 
\end{array}\right.\quad\Rightarrow\quad 
t^i\rightarrow t^i+\alpha^i\,,
\ee
with $\alpha^i\in\mathbb{R}$.   We can decompose 
\be 
t^i=a^i+\ii s^i\,,
\ee
and regard $a^i$ as axions, and $s^i$ as saxions. Hence the  invariance of the equations of motion under \eqref{axionshift} can be interpreted as a symmetry under axion shifts: 
\be\label{axionshift2} 
a^i\rightarrow a^i+\alpha^i\,,
\ee
while the saxions $s^i$ remain fixed.\footnote{Note that the constraints \eqref{realpar} fix also a possible ambiguity in the choice of the `origin' of the saxions $s^i$, and hence normalization of $\exp\left(-2\pi s^i\right)$.  Indeed, a priory, one may consider a change $s^i\rightarrow s^i+c^i$, $c^i\in\mathbb{R}$, which corresponds to the complex linear redefinitions $X^i\rightarrow X^i+\ii c^i X^0$ of the projective coordinates.   Clearly such a transformation  would modify \eqref{N=2prep} by changing $y_{ij}$ into $y_{ij}+\ii\kappa_{ijk}c^k$, so that the reality condition is broken. This seems to break the shift symmetry.}

As discussed in Appendix \ref{app:shiftinv},   the classical invariance under \eqref{axionshift} of the two-derivative theory defined by \eqref{N=2prep} requires that \eqref{axionshift} can be embedded into a symplectic transformation of  $(X^I,\calf_J)$, where $\calf_J\equiv\del\calf/\del X^J$  -- see for instance \cite{deWit:2001pz,Freedman:2012zz}. Namely, $(X^I,\calf_J)$ transforms as a $(2n+2)$-dimensional vector  under the action of a symplectic matrix $\cals\in{\rm Sp}(2n+2,\mathbb{R})$. A general symplectic matrix can be decomposed as  
\be\label{genS} 
\cals= \left(\begin{array}{cc} \mathsf{A} & \mathsf{B} \\
\mathsf{C} & \mathsf{D}\end{array}\right)\,,
\ee
in terms of 
the $(n+1)\times (n+1)$ matrices $\mathsf{A,B,C,D}$ 
satisfying
\be 
\sfC^{\rm t}\sfA=\sfA^{\rm t}\sfC\ ,\ \sfD^{\rm t}\sfB=\sfB^{\rm t}\sfD\ ,\ \sfD^{\rm t}\sfA-\sfB^{\rm t}\sfC=\mathds{1}\,.
\ee
It is easy to see that, indeed, \eqref{axionshift} acts on $(X^I,\calf_J)$ by a symplectic matrix $\cals(\bm \alpha)$
specified  by the following  blocks
\begin{subequations}
\label{pertsympl0}
\begin{align}
\mathsf{A}^I{}_J({\bm\alpha})&=\left(\begin{array}{cc}\mathsf{A}^0{}_0 & \mathsf{A}^0{}_j\\
\mathsf{A}^i{}_0 & \mathsf{A}^i{}_j
\end{array}\right)=\left(\begin{array}{cc}1 & 0\\
\alpha^i & \delta^i{}_j
\end{array}\right)\,,\label{pertsympl0a}\\
\mathsf{B}^{IJ}({\bm\alpha})&=0\,,\label{pertsympl0b}\\
\mathsf{C}_{IJ}({\bm\alpha})&=\left(\begin{array}{cc}\mathsf{C}_{00} & \mathsf{C}_{0j}\\
\mathsf{C}_{i0} & \mathsf{C}_{ij}
\end{array}\right)=\left(\begin{array}{cc}P({\bm\alpha})+2y_{0k}\alpha^k & P_j({\bm\alpha})+y_{jk}\alpha^k\\
y_{ik}\alpha^k-P_i({\bm\alpha}) & -P_{ij}({\bm\alpha})
\end{array}\right)\,,\label{pertsympl0c}\\
\mathsf{D}_I{}^J({\bm\alpha})&=(\sfA^{-1})^J{}_I=\left(\begin{array}{rr}1 & -\alpha^j\\
0 & \delta_i{}^j
\end{array}\right)\,,\label{pertsympl0d}
\end{align}
\end{subequations}
where we have introduced the index-free notation ${\bm\alpha}\equiv\{\alpha^i\}\in \mathbb{R}^n$, the homogeneous polynomial
\be\label{Palpha} 
P({\bm\alpha})\equiv \frac1{3!}\kappa_{ijk}\alpha^i\alpha^j\alpha^k\,,
\ee 
and its derivatives
$ P_i({\bm\alpha})\equiv \del_iP({\bm\alpha})=\frac12\kappa_{ijk}\alpha^j\alpha^k$ and  $P_{ij}({\bm\alpha})\equiv \del_i\del_jP({\bm\alpha})=\kappa_{ijk}\alpha^k$. 

The classical invariance  under \eqref{axionshift} is related to the fact that \eqref{axionshift} are isometries of the $t^i$ moduli space. Indeed, the moduli space metric is K\"ahler, with axion shift invariant  K\"ahler potential
\be\label{CYK} 
K(t,\bar t)=-\log\left[P({\bm s})-\frac14\rho\right]\,,
\ee 
where $P({\bm s})$ is defined as in \eqref{Palpha},  $P({\bm s})=\frac1{3!}\kappa_{ijk}s^is^js^k$. 
In particular, the $t^i$ kinetic terms are given by
\be\label{kinetict} 
-\frac12M^2_\Pl\int \calg_{ij}\d t^i\wedge *\d\bar t^j\,,
\ee
with kinetic metric
\be\label{defcalg} 
\calg_{ij}\equiv \frac12\frac{\del^2 K}{\del s^i\del s^j}\,,
\ee
which is clearly invariant under \eqref{axionshift}. Note that the saxions take values in an appropriately defined domain, which must be compatible with the consistency conditions discussed in Appendix \ref{app:constr}. We will come back to this aspect in Section \ref{sec:WH}.

On the other hand, crucially, the complete Lagrangian is {\em not} invariant under \eqref{axionshift}. This is already evident by looking at the kinetic terms of the U(1) gauge fields 
\be\label{U(1)kin}
\frac1{4\pi} \Im\caln_{IJ}\,F^I\wedge *F^J+\frac1{4\pi}\Re\caln_{IJ}\,F^I\wedge F^J\,,
\ee
where 
\be\label{N=2caln} 
\caln_{IJ}\equiv\overline \calf_{IJ}+2\ii\, \frac{(N X)_I (N X)_J}{X^{\rm t}NX}\,,
\ee
where $\calf_{IJ}\equiv \del^2\calf(X)/\del X^I\del X^J$ and $N_{IJ}\equiv \Im \calf_{IJ}$ -- see e.g.\ \cite{Freedman:2012zz}. By computing the explicit form of $\caln_{IJ}$ associated with \eqref{N=2prep}, it is easy to see that $\caln_{IJ}$, and hence \eqref{U(1)kin}, is not invariant under \eqref{axionshift}. Rather, it transforms in a  non-trivial way
\be\label{calntrCY} 
\caln_{IJ}({\bm s},{\bm a}+{\bm \alpha})=\big(\big[\mathsf{C}({\bm\alpha})+\mathsf{A}^{-1{\rm t}}({\bm\alpha})\caln({\bm s},{\bm a})\big]\mathsf{A}^{-1}({\bm\alpha})\big)_{IJ}\,.
\ee
In particular, this transformation never reduces simply to a shift of $\Re\caln_{IJ}$ by constant theta-terms.  
This is related to the fact that
$\caln_{IJ}$ has a non-trivial (up to cubic) dependence on the axions $a^i$ -- see e.g.\  \cite{Grimm:2022xmj} for related discussions. 

At the level of the classical equations of motion, the non-trivial transformation \eqref{calntrCY} can be compensated by a symplectic rotation 
\be \label{bF}
\mathbbm{F}\rightarrow \cals({\bm\alpha})\mathbbm{F}\quad,\quad \mathbbm{F}\equiv\left(\begin{array}{c} F^I \\
G_J\end{array}\right)\,,
\ee
of the field strengths $F^I$ and the dual field strengths 
\be\label{linearG_I} 
G_I\equiv\Im\caln_{IJ}*F^J+\Re\caln_{IJ}F^J\,.
\ee
The classical axion shift symmetry hence combines \eqref{axionshift} and \eqref{bF}, and in fact can be extended to the fermions as well -- see for instance \cite{Andrianopoli:1996cm,Craps:1997gp}. However, being continuous, this transformation violates the U(1) flux quantization conditions, and  hence appears  to be generically broken at the quantum level. This does not happen  precisely if $\cals({\bm\alpha})$  takes integral values, that is  $\cals({\bm\alpha})\in {\rm Sp}(2n+2,\mathbb{Z})$. Indeed, in this case, the transformation \eqref{bF} relates physically equivalent quantum theories -- see e.g.\ \cite[Appendix~B]{Apruzzi:2025byj} for a detailed discussion in the same framework adopted here --  and hence the shift symmetry certainly survives at the quantum level.

This last observation becomes particularly relevant if one is interested, as in the present paper, in periodic  axions. In particular, we choose $a^i=\Re t^i$ to have integral periodicity:
\be\label{aperiod} 
a^i\simeq a^i+1\,.
\ee
We must therefore assume that the integral subgroup $\mathbb{Z}^n\subset \mathbb{R}^n$ of axion shifts, corresponding to the integral shifts  $\alpha^i=m^i\in\mathbb{Z}$,  is not only exact, but actually gauged. 
We will therefore require that  for any $\alpha^i=m^i\in\mathbb{Z}$ the corresponding matrices \eqref{pertsympl0} take integral values, identifying an  integral symplectic matrix $\cals({\bf m})\in {\rm Sp}(2n+2,\mathbb{Z})$.  It is easy to see that this is possible if and only if 
\begin{subequations}
\label{yCcond}
\begin{align}
& \kappa_{ijk}\in\mathbb{Z}\,,\label{yCconda}\\
&\frac12\kappa_{ijk}m^jm^k-y_{ij}m^j\in\mathbb{Z}\,,\label{yCcondb}\\
&\frac16 \kappa_{ijk}m^im^jm^k+2y_{0i}m^i\in\mathbb{Z}\,,\label{yCcondc}
\end{align}
\end{subequations}
for any choice of integers $m^i\in\mathbb{Z}$. In particular, these imply that 
\be\label{ycond} 
y_{ij}\in\frac12\mathbb{Z}\quad,\quad y_{0i}\in\frac1{12}\mathbb{Z}\,.
\ee 
Notice that the $y_{IJ}$ just correspond to constant theta-terms, see \eqref{U(1)kin}. Hence they are determined only up to additive integers, since these do not change the physics.

Some readers may have recognized that the conditions \eqref{yCcond} are automatically realized in type IIA compactifications on Calabi–Yau threefolds -- see e.g.~\cite{Alexandrov:2010ca}. We will return to this point in Section \ref{sec:tests}. For now, we just emphasize that our discussion so far has avoided any direct reference to a microscopic realization.

While the periodicity \eqref{aperiod}, like any gauge symmetry, certainly constrains the EFT structure, the remaining axion shift symmetries, $\mathbb{R}^n/\mathbb{Z}^n\simeq {\rm U}(1)^n$, appear to be broken at the quantum level -- see e.g. \cite{Grimm:2022xmj}. If this were indeed the case, there would be no symmetry principle protecting the prepotential \eqref{N=2prep} at the QFT level.\footnote{It is interesting to observe that the discreteness conditions \eqref{yCcond} further constrain the possible deformations of the theory, which can only be discrete in the $\kappa_{ijk}$ and $y_{IJ}$ parameters.} As we will see in Section \ref{sec:WH}, the structure of \eqref{N=2prep} is crucial for the existence of Euclidean wormholes, which in turn, through the IWSP, will imply a specific pattern of axion shift-symmetry breaking in quantum gravity, which is exponentially small for large saxions, and therefore `technically' natural \cite{tHooft:1979rat}. As we will see, this pattern is indeed realized through fundamental instantons in string theory examples.
Moreover, if the EFT described in this section did not preserve the $\mathbb{R}^n/\mathbb{Z}^n\simeq {\rm U}(1)^n$ axion shifts, there would be no symmetry whose breaking would justify, from the bottom-up perspective, the need for the instanton corrections that are instead observed in string theory.

Therefore, before discussing  wormholes, in Section \ref{sec:noninv} we will discuss  how the EFT specified by \eqref{N=2prep} is protected at the full quantum level by “quasi-continuous” axion shift symmetries.


\section{Non-invertible axion shift symmetries}
\label{sec:noninv}

In this section, we discuss in greater detail the precise sense in which a dense subset of axion shift symmetries is preserved at the quantum level by the EFTs specified in \eqref{N=2prep}. This provides a symmetry principle that motivates their structure, at least at the QFT level.

Adopting the viewpoint emphasized in \cite{Gaiotto:2014kfa}, in QFT global symmetries can be conveniently characterized  in terms of topological operators. This framework naturally extends far beyond the traditional notion of symmetry, encompassing a broad class of generalized symmetries, including so-called non-invertible (alias categorical) ones; see, for instance, the reviews \cite{Schafer-Nameki:2023jdn,Brennan:2023mmt,Bhardwaj:2023kri,Shao:2023gho,Luo:2023ive,Kaidi:2026urc}. In QFT on a fixed geometry, topological operators are supported on a given submanifold and are characterized  by their correlation functions, which should 
only depend on the topological class of the support. The extension of this approach to a quantum gravity framework is less obvious. In particular, in a putative fully non-perturbative definition of a gravitational path integral, one should in principle sum over
all possible spacetime topologies. This would make it impossible to identify in any sensible way the support of the topological operator in the first place -- see e.g.\ \cite{Rudelius:2020orz} for related discussions. However, a satisfactory  non-perturbative definition of the gravitational path integral is not yet available, and, to date, the usual way to concretely deal with it is by studying QFTs  around  classical saddle geometries. We will therefore adopt a pragmatic approach, in which global symmetries are defined by  topological operators on each of the classical saddle geometries.\footnote{It is interesting to note that classical saddles may involve complex metrics, and the possibility of defining consistent QFTs on such backgrounds can be used \cite{Witten:2021nzp} as a criterion  to distinguish allowable saddles from non-allowable ones.}

First of all, let us construct the three-form currents $\calj_i$ generating the axion shifts \eqref{axionshift}. Neglecting first  the interaction with the U(1) vectors, one gets
\be\label{current} 
\calj_i=-M^2_\Pl\, \calg_{ij}({\bm s})*\d a^j,
\ee
where $\calg_{ij}$ has been defined in \eqref{defcalg}.  However, precisely because of the coupling to the U(1) vectors, these currents are not conserved, but rather satisfy the equations 
\be\label{Jviol} 
   \d\calj_i
        =-\frac1{4\pi}\kappa_{ijk}F^j\wedge F^k
        -\frac1{2\pi}F^0\wedge G_i
        +\frac1{2\pi}y_{0i}F^0\wedge F^0
        +\frac1{2\pi}y_{ij}F^0\wedge F^j\,.
\ee
This means that the corresponding unitary operator 
\be\label{calualpha} 
\calu_{\bm\alpha}(\Sigma)\equiv\exp\left(\ii\alpha^i\oint_\Sigma\calj_i\right)\,,
\ee
supported on any closed submanifold $\Sigma$, is not topological. The naive solution of this problem would be to write the r.h.s.\ of \eqref{Jviol} as 
$\d\caly_i$, and replace  
 $\calj_i$ by the Page current $\tilde\calj_i\equiv \calj_i-\caly_i$  in \eqref{calualpha}. However, for non-integral $\alpha^i$,  the resulting operator would face  the same  gauge non-invariance issues that appear   in  Chern-Simons  theories  of non-integral level.\footnote{Furthermore, the most natural definition of $\caly_i$  would require the use of the equations of motion $\d G_i=0$.}

In \cite{Apruzzi:2025byj}, it was shown how to circumvent these issues for quite general Gaillard–Zumino (GZ) theories \cite{Gaillard:1981rj}. In the present context, the construction of \cite{Apruzzi:2025byj} allows one to define topological operators $\cald_{\bm\alpha}$ implementing the classical symmetry $a^i\rightarrow a^i+\alpha^i$ discussed in Section \ref{sec:4dmodels} for arbitrary {\em rational} shifts $\alpha^i\in\mathbb{Q}$. These topological defects are obtained as the fusion of \eqref{calualpha}, which acts on the axion and fermionic sector, with an interface $\calw_{\bm\alpha}$ that implements the duality rotation \eqref{bF}: 
\be\label{topdef} 
\cald_{\bm\alpha}(\Sigma)=\calu_{\bm\alpha}(\Sigma)\times \calw_{\bm\alpha}(\Sigma)\,,
\ee
where $\times$ denotes the fusion of the two defects, which is obtained by concatenating them (in a specific order fixed by the bulk orientation).
These defects are generically non-invertible, in the sense that $\cald_{\bm\alpha}\times\overline\cald_{\bm\alpha}\neq\mathds{1}$ (where $\overline\cald_{\bm\alpha}$ denotes the CPT conjugate of $\cald_{\bm\alpha}$), but are invertible for integral shifts $\alpha^i=m^i\in\mathbb{Z}$. Furthermore, generically, the group law is not satisfied, that is, $\cald_{{\bm\alpha}}\times\cald_{{\bm\alpha}'}\neq\cald_{{\bm\alpha}+{\bm\alpha}'}$.

More precisely, the framework of \cite{Apruzzi:2025byj} applies directly to axiverse models with {\em non-periodic} axions, in which the invertible operators $\cald_{\bf m}$ implementing the integral axion shifts $a^i\rightarrow a^i+m^i$ correspond to {\em global} symmetries. In our setting, however, the axions are periodic, so integral axion shifts must be regarded as {\em gauge} symmetries, and the corresponding operators $\cald_{\bf m}$ should be trivial. To adapt the results of \cite{Apruzzi:2025byj}, one must therefore verify that gauging the integral shift symmetries is compatible with the existence of non-invertible global symmetries associated with rational shifts. This amounts to verifying that
\be\label{commcond}
\cald_{\bm\alpha}\times\cald_{\bf m}=\cald_{\bf m}\times\cald_{\bm\alpha}=\cald_{{\bm\alpha}+{\bf m}}\,,
\ee
for all ${\bm\alpha}=\{{\alpha^i}\}\in\mathbb{Q}^n$ and ${\bf m}=\{{m^i}\}\in\mathbb{Z}^n$. In other words, each defect $\cald_{\bm\alpha}$ should be transparent to the invertible defects $\cald_{\bf m}$ and thus survive the gauging of the integral shifts. After gauging, the operators $\cald_{\bf m}$ become trivial, and defects whose shift parameters differ by an integral vector are identified: $\cald_{\bm\alpha}=\cald_{{\bm\alpha}+{\bf m}}$.

To verify \eqref{commcond}, we need to specify the form of $\calw_{\bm\alpha}$ in \eqref{topdef}. As emphasized in \cite{Apruzzi:2025byj}, and as often happens in the context of non-invertible/categorical symmetries, there is no canonical choice of $\calw_{\bm\alpha}$ for non-integral shifts. Although this may seem like a limitation, it is actually an advantage for our purposes. Indeed, we need only establish the existence of at least one choice of $\calw_{\bm\alpha}$, and hence of $\cald_{\bm\alpha}$, for which \eqref{commcond} holds. The non-uniqueness of $\calw_{\bm\alpha}$ provides additional freedom that helps us satisfy this condition. Other choices of $\calw_{\bm\alpha}$ may or may not satisfy \eqref{commcond}, but this will not concern us here, as our goal is to show that rational axion shifts admit at least one (generically non-invertible) quantum realization even when the axions are periodic.    

One simple choice of $\calw_{\bm\alpha}$ that works for our purposes  is a slight modification of the interface described in Section 7 of \cite{Apruzzi:2025byj}. In order to describe it, let us first set 
\be 
\alpha^i=q^i/p^i\in\mathbb{Q}\,,
\ee 
 with $q^i,p^i\in\mathbb{Z}$, $p^i>0$ and $\gcd(q^i,p^i)=1$. Then the matrix $\sfA({\bm\alpha})$ defined in \eqref{pertsympl0a} admits the factorization
\be\label{Afact} 
\sfA({\bm\alpha})=\sfE^{-1}({\bm\alpha})\sfM({\bm\alpha})
\ee
 in terms of the integral matrices $\sfE({\bm\alpha})$ and $\sfM({\bm\alpha})$ defined by 
\be\label{CYME}
\begin{aligned} 
\mathsf{E}^I{}_J({\bm\alpha})&=\left(\begin{array}{cc}\mathsf{E}^0{}_0 & \mathsf{E}^0{}_j\\
\mathsf{E}^i{}_0 & \mathsf{E}^i{}_j
\end{array}\right)=\left(\begin{array}{cc}1 & 0\\
0 & p^i\delta^i{}_j
\end{array}\right)\,,\\
\mathsf{M}^I{}_J({\bm\alpha})&=\left(\begin{array}{cc}\mathsf{M}^0{}_0 & \mathsf{M}^0{}_j\\
\mathsf{M}^i{}_0 & \mathsf{M}^i{}_j
\end{array}\right)=\left(\begin{array}{cc}1 & 0\\
q^i & p^i\delta^i{}_j
\end{array}\right)
\,.
\end{aligned}
\ee
Let us then combine \eqref{pertsympl0a} and \eqref{pertsympl0c} into 
the symmetric matrix $\tilde{\mathsf{C}}({\bm\alpha})$ of components
\be\label{tildeC} 
\tilde{\mathsf{C}}_{IJ}({\bm\alpha})\equiv (\mathsf{C}\mathsf{A}^{-1})_{IJ}({\bm\alpha})=\left(\begin{array}{cc}\tilde{\mathsf{C}}_{00} & \tilde{\mathsf{C}}_{0j}\\
\tilde{\mathsf{C}}_{i0} & \tilde{\mathsf{C}}_{ij}
\end{array}\right)=\left(\begin{array}{cc}-2P({\bm\alpha})+2y_{0k}\alpha^k -y_{kl}\alpha^k\alpha^l& P_j({\bm\alpha})+y_{jk}\alpha^k\\
P_i({\bm\alpha})+y_{ik}\alpha^k & -P_{ij}({\bm\alpha})
\end{array}\right)\,,
\ee
and pick the {\em smallest} $N({\bm\alpha})\in\mathbb{Z}_{\geq 1}$ such that 
\be\label{tildePdef2} 
\tilde \sfP({\bm\alpha})\equiv N({\bm\alpha})\tilde\sfC({\bm\alpha})\in\text{Mat}(n+1,\mathbb{Z})\,,\quad N({\bm\alpha})\in p^i\mathbb{Z}_{\geq 1}  \quad (\forall i=1,\ldots,n)\,.
\ee

In order to proceed with the definition of the interfaces $\calw_{\bm\alpha}(\Sigma)$, we can focus on a tubular neighborhood of $\Sigma\subset X$, and effectively identify $X$ with the total space of the normal bundle to $\Sigma$.
We can then split $X$ into its left and right regions, $X=X_\tL\cup X_\tR$, with common boundary $\Sigma= \del X_\tL=-\del X_\tR$. We can then distinguish the bulk fields defined on the left or right regions by the subscripts $(\ldots)_\tL$ and  $(\ldots)_\tR$ respectively.

After all these preliminaries, we are finally in a position to define our choice of  $\calw$-interface associated with the axion shifts:\footnote{We assume that $\Sigma$ is torsion free, we will later see that, for the purpose of this paper, $\Sigma=S^3$ will be relevant.}
\be\label{nonminWalpha0} 
\begin{aligned}
\calw_{\bm\alpha}=&\int\cald a\cald c\,\exp\left(-\frac{\ii}{4\pi}N({\bm\alpha})\tilde\sfP_{IJ}({\bm\alpha})\oint_\Sigma  a^I\wedge  \d a^J+\frac\ii{2\pi}\oint_\Sigma c_I \wedge \left[N({\bm\alpha}) \d a^I-F^I_{\text{\tiny L}}\right]\right)\\
&\int\cald b\exp\left(\frac\ii{2\pi}\oint_\Sigma b_I \wedge \left[\sfE^I{}_J({\bm\alpha}) F^J_{\text{\tiny L}}-\sfM^I{}_J({\bm\alpha}) F^J_{\text{\tiny R}}\right]\right) \,.
\end{aligned}
\ee
This formula involves the path-integration over the world-volume  U(1) gauge fields $a^I$,  $b_I$ and $c_I$. This means that the interface supports  a non-trivial TQFT that interacts with the bulk gauge sector. Note that generically $\overline\calw_{\bm\alpha}$ differs from $\calw_{-{\bm\alpha}}$.   

Following \cite{Apruzzi:2025byj}, one can verify that inserting \eqref{nonminWalpha0} into \eqref{topdef} yields a (generically non-invertible) topological operator implementing the corresponding rational axion shifts of the local bulk fields. To make the paper self-contained, we briefly review some of these aspects in Appendix \ref{app:non-minimal}.  Here, we simply note that the presence of a non-trivial topological sector supported on the defect is one of the hallmarks of non-invertible symmetries. 

In the special case of integral shifts, ${\bm\alpha}={\bf m}\in\mathbb{Z}^n$, the operator \eqref{nonminWalpha0} drastically simplifies.  Indeed, in this case we can set $\sf E({\bf m})=\mathds{1}$ and $N({\bf m})=1$, and explicitly integrate out $a$, getting:
\be\label{nonminWm0} 
\begin{aligned}
\calw_{\bf m}=&\exp\left(-\frac{\ii}{4\pi}\tilde\sfC_{IJ}({\bf m})\oint_\Sigma  A_\tL^I\wedge  F^J_\tL\right)\int\cald b\exp\left(\frac\ii{2\pi}\oint_\Sigma b_I \wedge \left[F^I_{\text{\tiny L}}-\sfA^I{}_J({\bf m}) F^J_{\text{\tiny R}}\right]\right) \,.
\end{aligned}
\ee
Note that the quantization conditions  \eqref{yCcond} guarantee that  $\tilde\sfC_{IJ}({\bf m})\in\mathbb{Z}$ and so the first factor on the r.h.s.\ of \eqref{nonminWm0} is a well-defined Chern-Simons term. Note also that $\tilde\sfC(-{\bf m})=-\sfA^{{\rm t}}({\bf m})\tilde\sfC({\bf m})\sfA({\bf m})$ and that  $\sfA({\bf m})=\sfA^{-1}(-{\bf m})$ is unimodular. By using these properties, and taking into account that the CPT conjugation flips the world-volume orientation and swaps the left and right bulk sectors, one can easily check that  $\overline\calw_{\bf m}=\calw_{-{\bf m}}$ and that $\calw_{{\bf m}}\times \calw_{-{\bf m}}=\mathds{1}$. This implies that the topological  defect $\cald_{\bf m}=\calu_{\bf m}\times\calw_{\bf m}$ is invertible, as expected. 

Having fully specified the interface \eqref{nonminWalpha0}, it remains to show that the conditions \eqref{commcond} hold. This ensures that the integral shifts can be treated as gauge symmetries and that the corresponding topological defects $\cald_{\bf m}$ are trivial. Given the factorized structure \eqref{topdef}, it is sufficient to prove that
\be\label{commcond2}
\calw_{\bm\alpha}\times\calw_{\bf m}=\calw_{\bf m}\times\calw_{\bm\alpha}=\calw_{{\bm\alpha}+{\bf m}}\,.
\ee
The proof of this identity involves several technical steps but adds little to the conceptual discussion, and is therefore deferred to Appendix \ref{app:non-minimal}.

To summarize, we have shown that the $\caln=2$ EFTs described in Section \ref{sec:4dmodels} are characterized -- and therefore protected -- by non-invertible global symmetries associated with rational axion shifts ${\bm\alpha}\in\mathbb{Q}^n/\mathbb{Z}^n$. Our discussion has so far been entirely within a  QFT description on a fixed spacetime background. Nonetheless, we expect that these global symmetries, though identified only in this restricted sense, must be explicitly broken in any EFT admitting a UV completion consistent with quantum gravity. The remainder of this paper is devoted to discussing how this can happen.


\section{Wormholes in $\caln=2$ axiverse models, and the IDB}
\label{sec:WH}

\begin{figure}[ht]
\centering
\begin{subfigure}{0.58\textwidth}
\centering
\includegraphics[width=\textwidth]{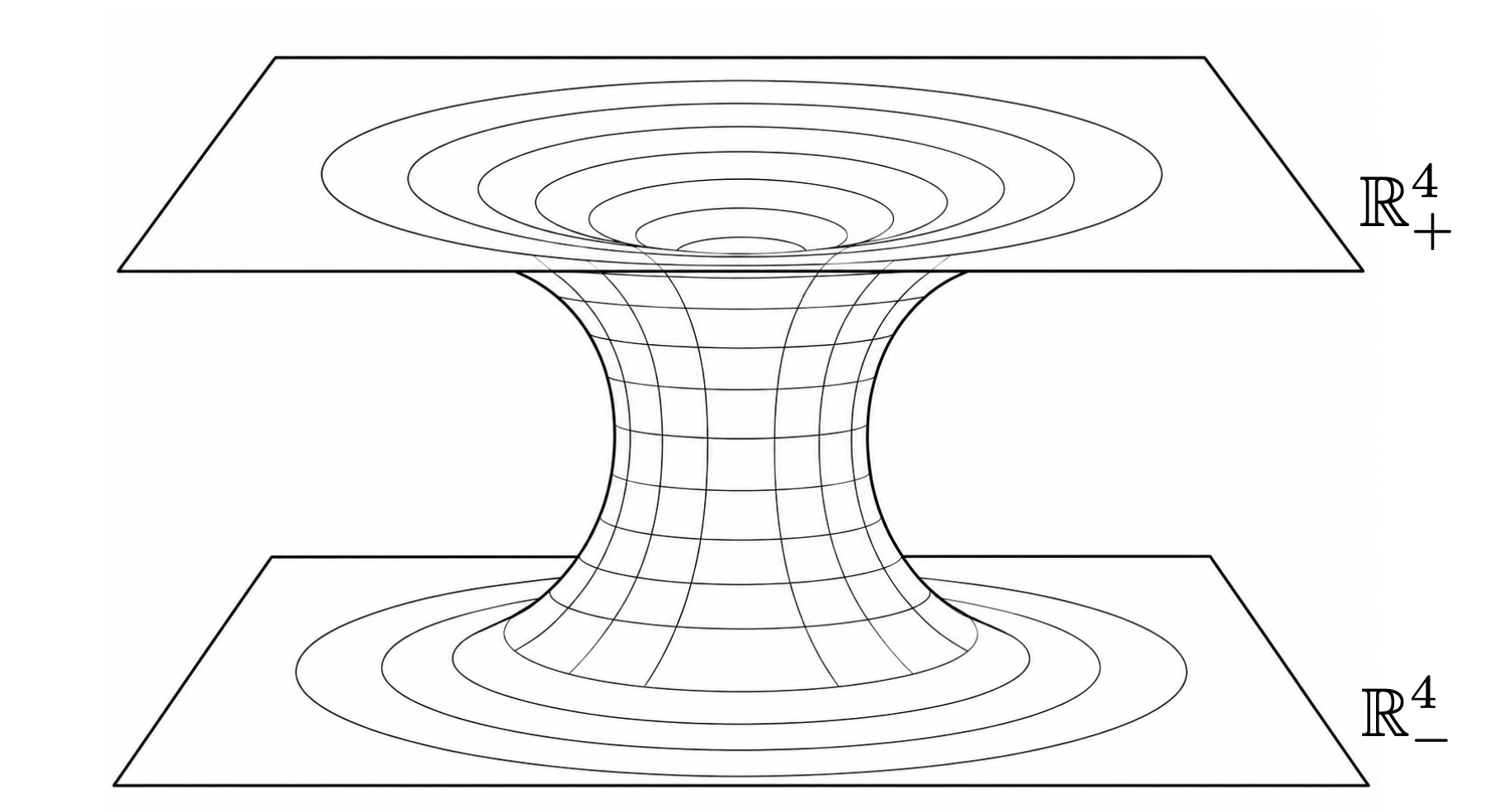}
\end{subfigure}
\hfill
\caption{Axion wormholes connect two asymptotically flat Euclidean regions and are globally diffeomorphic to $\mathbb{R}\times S^3$.}
\label{fig:WH}
\end{figure}

In this section, we investigate axion wormholes in the $\caln=2$ EFTs introduced in Section~\ref{sec:4dmodels}. Our discussion partly follows \cite{Martucci:2024trp,Licciardello:2026roi}, while departing from them in some important respects. We will consider axion wormholes connecting two asymptotically flat regions, as depicted in Figure~\ref{fig:WH}.\footnote{We stress that the non-minimal supersymmetry of our framework enforces a vanishing cosmological constant and hence allows for asymptotically flat solutions, without requiring the unnatural tuning associated with the infamous cosmological constant problem in less supersymmetric settings.}
As we will review in the following, the wormhole metric takes the following universal form originally found in \cite{Giddings:1987cg}:
\be\label{WHmetric} 
\d s^2=\frac{\d r^2_\pm}{1-\frac{L^4}{r^4_\pm}}+r^2_\pm\d\Omega^2\,.
\ee 
Here $\d\Omega^2$ is the line element of a round $S^3$ of radius $1$, and the radial coordinates $r_\pm\in[L,\infty)$ cover the upper and lower half-wormholes, respectively. It is clear that $L$ represents the radius of the wormhole neck. 

It is also convenient to rewrite it  by using an alternative  global radial coordinate 
\be\label{ytaur} 
y\equiv \pm\arccos\left(\frac{L^2}{r^2_\pm}\right)\in \left(-\frac\pi2,\frac\pi2\right)\,,
\ee
in which the metric \eqref{WHmetric} takes the form 
\be\label{ymetric} 
\d s^2=L^2\left(\frac{\d y^2}{4\cos^3 y}+\frac{\d\Omega^2}{\cos y}\right)\,.
\ee
In \eqref{ytaur} we have also indicated the relation with the radial coordinates $r_\pm\in[L,\infty)$ on the two branches $y\in[0,\frac\pi2)$ and $y\in(-\frac\pi2,0]$, respectively. This parametrization makes manifest the smoothness of the  metric and the fact that  the wormhole topology is $\mathbb{R}\times S^3$.

In particular, we will study the information encoded in these wormholes through the Imaginary Distance Bound (IDB) \cite{DiUbaldo:2026rly,Maldacena:2026jqd}. This bound is associated with the divergence of wormhole contributions when the asymptotic axion values at the two ends of the wormhole are analytically continued to critical imaginary values. As discussed in \cite{DiUbaldo:2026rly,Maldacena:2026jqd}, there are two complementary perspectives on this phenomenon.

The first viewpoint, emphasized in \cite{Maldacena:2026jqd}, considers classical wormholes with non-trivial imaginary axion profiles obeying the critical imaginary boundary conditions. We will refer to these solutions as `imaginary wormholes', as in \cite{Licciardello:2026roi}.\footnote{See also \cite{Mallik:2026man,Lin:2026ztf,Kehagias:2026hca,Delgado:2026dsi,Hallsten:2026ptj,Chandra:2026ynq,DiUbaldo:2026lcl} for a sample of further related work.} These wormholes have arbitrary radius $L$ and their semiclassical contribution diverges directly, thereby signaling the pathology associated with the IDB. In the complementary viewpoint emphasized in \cite{DiUbaldo:2026rly},  the contribution of an imaginary wormhole is decomposed into an infinite sum over wormholes of fixed axion charges, which in turn fix  the radius $L$. Although this sum converges (and is typically exponentially suppressed) for real axion asymptotics, it diverges when these values are analytically continued and saturate the IDB. Both viewpoints will be useful for our purposes, and in the following we will revisit them in some detail and adapt them to our framework. See also \cite{DiUbaldo:2026tkx} for related relevant comments on the gravitational path integral. 

We start with some preliminary remarks on the fixed-charge wormholes.  As  for instance emphasized in \cite{Coleman:1989zu}, the axion charge plays a key role in supporting the wormhole throat and preventing it from pinching off, which would leave two disconnected manifolds. In most of the literature on axion wormholes -- see e.g.\  \cite{Hebecker:2018ofv} for a review -- the axions do not couple to a gauge sector, and the wormholes are more naturally described in a formulation in which the axions are dualized to two-form potentials. Our framework differs from those settings in two respects: 1) the axion shift symmetry is generically realized non-invertibly, and  2) the Chern--Simons couplings $\Re\caln_{IJ}\,F^I\wedge F^J$ in \eqref{U(1)kin}, which  generically depend non-linearly on the axions, apparently obstruct their dualization.

This first feature was already encountered in \cite{Licciardello:2026roi} and can be treated similarly. In our framework, axion wormholes are classified by charges $q_i\in\mathbb{Z}$, determined by the expectation values of the non-invertible operator \eqref{topdef}. To make this statement more precise, we first note that the integral vector ${\bf q}=\{q_i\}\in\mathbb{Z}^n$ takes values in the dual vector space to that in which the saxion and axion vectors ${\bm s}=\{s^i\}$ and ${\bm a}=\{a^i\}$ take values. For later use, and to unclutter the formulae, it will be convenient to make this distinction explicit by introducing basis-independent notation. We denote the latter vector space by $V_{\mathbb{R}}$, and its rational and integral subsets  by $V_{\mathbb{Q}}\subset V_{\mathbb{R}}$ and $V_{\mathbb{Z}}\subset V_{\mathbb{R}}$, respectively. The corresponding dual spaces are denoted by $V^*_{\mathbb{R}}$, $V^*_{\mathbb{Q}}$, and $V^*_{\mathbb{Z}}$, respectively. Thus, the saxion domain is a subset of $V_{\mathbb{R}}$, the periodic axion vectors ${\bm a}$ parametrize the $n$-dimensional torus $V_{\mathbb{R}}/V_{\mathbb{Z}}$, the rational shift ${\bm\alpha}$ associated with the topological operator \eqref{topdef} belongs to $V_{\mathbb{Q}}$, and the wormhole axion charges are encoded in an integral vector ${\bf q}\in V^*_{\mathbb{Z}}$. Furthermore, we denote by $\langle\cdot,\cdot\rangle$ the canonical pairing between $V^*_{\mathbb{R}}$ and $V_{\mathbb{R}}$, and likewise between their rational and integral subsets. For instance,
\be
\langle {\bf q},{\bm\alpha}\rangle\equiv q_i\alpha^i\,.
\ee

In this notation, a wormhole carrying charge vector ${\bf q}\in V^*_{\mathbb{Z}}$ is characterized by the condition
\be
\big\langle\cald_{\bm\alpha}(S^3)\big\rangle_{\text{\tiny WH}}
=d_{\bm\alpha}\,e^{2\pi\ii\langle {\bf q},{\bm\alpha}\rangle}\,,
\qquad \forall{\bm\alpha}\in V_{\mathbb{Q}}\,,
\ee
where  $\big\langle\cald_{\bm\alpha}(S^3)\big\rangle_{\text{\tiny WH}}$ denotes the expectation value of \eqref{topdef} on any $S^3$ obtained as a horizontal slice of the wormhole in Figure~\ref{fig:WH}, while 
\be\label{quantumdim} 
d_{\bm\alpha}\equiv \big\langle\cald_{\bm\alpha}(S^3)\big\rangle_{\mathbb{R}^4}
\ee denotes its expectation value on a contractible three-sphere in $\mathbb{R}^4$. Following standard terminology, the latter quantity is the `quantum dimension' of $\cald_{\bm\alpha}$ and, for non-invertible operators, it generically differs from unity -- see, for instance, \cite{Cordova:2022ieu} for a discussion in a related context.

Returning to the second feature outlined above, we must face the  generic obstruction to dualizing (at least, straightforwardly) the axions into two-form potentials. As emphasized in several papers, including in particular \cite{Coleman:1989zu,Arkani-Hamed:2007cpn,Witten:2026twr}, for simpler axion models that do not exhibit such an obstruction, the axion and two-form formulations are equally legitimate and equivalent, provided that they are related in the right way. In our case, working just at the level of saddle equations and on-shell actions, we could ignore the obstruction, setting all gauge fields equal to zero and performing the axion dualization of the resulting truncated theory. On the other hand, we find it instructive, and conceptually cleaner, to work directly in the axion formulation, adapting  to our framework the remarks made in \cite{Coleman:1989zu,Arkani-Hamed:2007cpn,Witten:2026twr}.  For imaginary asymptotic axion values, this will also elucidate the origin of the spectral decomposition of the imaginary wormholes in fixed charge contributions.  In this respect, though morally equivalent, our discussion will differ from that in \cite{Martucci:2024trp,Licciardello:2026roi}.

\subsection{Wormhole spectral decomposition and saddle equations}

Let us consider more general Euclidean wormholes  with the same topology and asymptotically flat boundary conditions as in Figure \ref{fig:WH}. These spaces are therefore diffeomorphic to   $\mathbb{R}\times S^3$, with  $\mathbb{R}$ parametrized by a global coordinate $\tau\in(\tau_-,\tau_+)$, analogous to the $y$ coordinate appearing in \eqref{ymetric}. We can  regard $\tau$ as Euclidean `time' and the wormhole as describing  a Euclidean transition amplitude
from an initial to a final state, associated with the asymptotic initial and final  times $\tau_-$ and $\tau_+$, respectively. Since our models have a moduli space of vacua parametrized by the VEVs of $s^i$ and $a^i$,  we can fix  Dirichlet boundary conditions corresponding to asymptotic vacua $|{\bm s}_-,{\bm a}_-\rangle$ and $|{\bm s}_+,{\bm a}_+\rangle$, respectively. The wormhole  should therefore contribute to the amplitude 
\be\label{WHampl} 
\langle{\bm s}_+,{\bm a}_+;\tau_+|{\bm s}_-,{\bm a}_-;\tau_-\rangle|_{\text{\tiny WH}}=\int_{{\bm a}(\tau_\pm)={\bm a}_\pm}\cald\Phi\cald{\bm a}\, e^{-S_{\tE}}\,.
\ee
where we have kept implicit the boundary conditions ${\bm s}(\tau_\pm)={\bm s}_\pm$, $\Phi$ collectively denotes all the non-axion fields (saxion included), and $S_\tE$ denotes the Euclidean action.\footnote{\label{foot:ins} In \eqref{WHampl} and the related expressions below, we leave implicit the 
insertion of possible operators at intermediate Euclidean times. For simplicity, we 
assume that these operators are neutral under the topological operators 
$\cald_{\bm{\alpha}}$. Otherwise, the arguments based on charge conservation 
must be modified accordingly.}

We would like to decompose the amplitude \eqref{WHampl} into fixed-charge wormhole contributions, basically following \cite{Coleman:1989zu,Arkani-Hamed:2007cpn}.  As a preliminary step,  consider the tautological operatorial identity
\be\label{tautid}
\sum_{{\bf q}\in V^*_\mathbb{Z}}\calp^\pm_{{\bf q}}
= \sum_{{\bf q}\in V^*_\mathbb{Z}}\int \d^n\alpha_\pm \exp\left[\mp 2\pi\ii \alpha_\pm^i\left( Q^\pm_i-q_i\right)\right]  = 1
\ee
where 
\be 
Q^\pm_i\equiv \frac1{2\pi} \oint_{S^3_\pm}\calj_{i}
\ee
is the  charge operator associated with the (generically non-conserved) current \eqref{current} measured at the asymptotic times $\tau_\pm$, and  $\calp^\pm_{{\bf q}}$ (where ${\bf q}=\{q_i\}$) is the projector on the eigenspaces corresponding to the eigenvalues $q_i$. Note that  
\be\label{Qaction} 
e^{-2\pi\ii \alpha^i_\pm Q^\pm_i}|{\bm s}_\pm,{\bm a}_\pm;\tau_\pm\rangle=|{\bm s}_\pm,{\bm a}_\pm+{\bm\alpha}_\pm;\tau_\pm\rangle\,.
\ee
Furthermore, since  the ground states do not contain gauge field excitations, even if the currents $\calj_{i}$ are not conserved -- see \eqref{Jviol} -- for rational shifts $\alpha^i_\pm\in\mathbb{Q}$ the action \eqref{Qaction} coincides with the action of the topological operators $d^{-1}_{{\bm\alpha}_\pm}\cald_{-{\bm\alpha}_\pm}$ -- see \eqref{topdef} and \eqref{quantumdim}. Therefore,  the charge ${\bf q}$ selected by the asymptotic projectors $\calp^\pm_{\bf q}$ is conserved along a wormhole, and $\langle{\bm s}_+,{\bm a}_+;\tau_+|\calp^+_{{\bf q}}\calp^-_{{\bf q}'}|{\bm s}_-,{\bm a}_-;\tau_-\rangle|_{\text{\tiny WH}}=0$  if ${\bf q}\neq {\bf q}'$. Inserting the identities \eqref{tautid} inside  \eqref{WHampl}, we can then  rewrite the amplitude \eqref{WHampl} as follows 
\be 
\begin{aligned}
&\sum_{{\bf q}}\int\d^n\alpha_+\d^n\alpha_-\int_{{\bm a}(\tau_\pm)={\bm a}_\pm+{\bm\alpha}_\pm}\!\!\!\!\!\!\!\!\!\!\!\!\!\!\!\!\cald\Phi\cald{\bm a}\, e^{-S_{\tE}}e^{-2\pi\ii q_i(\alpha_+^i-\alpha_-^i)}
\end{aligned}
\ee
By redefining $\alpha^i_\pm \rightarrow a^i(\tau_\pm) -a_\pm^i$, where $a^i(\tau_\pm)$ are constant along the asymptotic three spheres $S^3_\pm$, we therefore arrive at the following formula 
\be\label{pathintdec} 
\begin{aligned}
\langle{\bm s}_+,{\bm a}_+;\tau_+|{\bm s}_-,{\bm a}_-;\tau_-\rangle|_{\text{\tiny WH}}=\sum_{{\bf q}}e^{2\pi\ii  q_i(a_+^i- a_-^i)}\int_{\text{const.}\  {\bm a}(\tau_\pm)}\!\!\!\!\!\!\!\!\!\!\!\!\!\!\!\!\cald\Phi\cald{\bm a}\, \exp\left(- S^{\bf q}_{\tE}\right)\,,
\end{aligned}
\ee
where we have introduced the modified action
\be\label{Sqaction} 
S^{\bf q}_{\tE}\equiv S_{\tE} +2\pi\ii q_i \left[a^i(\tau_+)- a^i(\tau_-)\right]\,.
\ee 

Equation \eqref{pathintdec} provides the decomposition of the wormhole amplitude with fixed asymptotic axion values $a^i_\pm$ into fixed charge contributions. The key point is that we have obtained it within the axion formulation, without requiring the existence of a dual two-form formulation.  We emphasize that in   \eqref{pathintdec} one should integrate over the constant  asymptotic axion values $a^i(\tau_\pm)$.\footnote{As in \cite{Coleman:1989zu}, one could relax the requirement that the integrated asymptotic axion values be constant by introducing an appropriate Lagrange multiplier. This refinement is not necessary for our purposes.} Notice that these  have nothing to do with the  asymptotic axion values $a^i_\pm$ identifying the amplitude, which instead appear only through the universal exponential prefactors $\exp[2\pi\ii  q_i(a_+^i- a_-^i)]$. 

\subsection{Wormhole saddles}

 We would now like to isolate the saddle contributions to \eqref{pathintdec}.  Since  we are interested in the saddles with vanishing gauge fields and fermions, and the associated on-shell action, we can focus on the following terms in the Euclidean action\footnote{\label{foot:GHY} The Gibbons-Hawking-York boundary counterterm \cite{York:1972sj,Gibbons:1976ue} can be ignored since it vanishes for asymptotically flat wormholes. It must instead be included when the boundaries are placed at a finite radius, as in the regularization introduced in Section \ref{sec:WH}.}
\be\label{SEshort}
S_{\tE}=-\frac12M^2_\tP \int R*1 +\frac12M^2_\tP\int \calg_{ij}(\d s^i\wedge *\d s^j+\d a^i\wedge *\d a^j)\,.
\ee
(Of course, for computing quantum corrections one should  consider the full spectrum of local fields.) In addition to the bulk equations of motion obtained from $S_\tE$, the extremization of  \eqref{Sqaction} with respect to  asymptotic axion zero modes gives the following boundary conditions 
\be\label{asymptcon} 
\oint_{S^3_\pm}\calj_{i}= 2\pi \ii q_i
\ee
where $\calj_{i}$ is defined as in \eqref{current}. The boundary conditions \eqref{asymptcon} are compatible with the classical axion equations of motion. Indeed, for vanishing gauge fields, these can be written as
\be\label{axioneom}
\d\calj_i|_{\text{\tiny WH}}=0\,,
\ee 
and therefore imply  that  the classical flux of $\calj_{i}$  along any  constant-$\tau$ section  remains constant. 

Let us now assume a general SO(4) symmetric  wormhole geometry: axions and saxions can depend only on $\tau$ and the metric can be written in the form
\be 
\d s^2=M^{-2}_\tP \left[e^{2A(\tau)}\d\tau^2+ e^{2B(\tau)}\d\Omega^2\right]\,,
\ee
where $\d\Omega^2$ is the volume form of unit radius three-sphere and this metric includes  \eqref{ymetric} and \eqref{WHmetric} as particular subcases.

Taking into account the boundary conditions \eqref{asymptcon}, the axion equations of motion \eqref{axioneom} imply that 
\be\label{aidiff} 
\dot a^i\equiv \frac{\d a^i}{\d \tau}=-\frac{\ii}{\pi} e^{A-3B}\calg^{ij}({\bm s})q_j\,.
\ee
Therefore, the saddles of the fixed-charge contributions are described by non-trivial imaginary axion profiles, determined by \eqref{aidiff}. We can make this explicit by setting 
\be\label{aidef} 
a^i=a^i_0-\ii\varphi^i\,,
\ee 
and working directly with the real fields $\varphi^i$. This  more directly relates our framework to that considered in \cite{Arkani-Hamed:2007cpn}.  

The remaining equations of motion and the on-shell action can be determined by using the truncated one-dimensional action obtained by restricting the action \eqref{Sqaction} to the above ${\rm SO}(4)$-symmetric configurations and integrating over the $S^3$ directions.  One can `integrate out' the axions by imposing \eqref{aidiff} and taking into account the boundary terms in \eqref{Sqaction}, so that
\be 
\frac12M^2_\tP\int \calg_{ij}({\bm s})\d a^i\wedge *\d a^j+2\pi\ii q_i \left[a^i(\tau_+)- a^i(\tau_-)\right]=\int\d\tau\, e^{A-3B}\calg^{ij}({\bm s})q_iq_j\,,
\ee
where $\calg^{ij}$ is the inverse of $\calg_{ij}$. This allows us to rewrite the truncated one-dimensional action in the same form as that appearing in \cite{Martucci:2024trp}. In particular, by picking a `proper' time $\tau$ such that 
\be\label{propergauge} 
e^A=\pi e^{3B}\,,
\ee
one gets the saxion effective action 
\be\label{seffact} 
2\pi\int\d\tau \Big[\frac12 \calg_{ij}({\bm s})\dot s^i\dot s^j-V_{\bf q}({\bm s})\Big]\,,\qquad V_{\bf q}({\bm s})\equiv -\frac12\calg^{ij}({\bm s})q_iq_j\,.
\ee

This determines the saxion trajectories along the wormhole, along which the  `energy' 
\be\label{constE} 
E\equiv \frac12 \calg_{ij}({\bm s})\dot s^i\dot s^j+V_{\bf q}({\bm s})
\ee
is conserved. Furthermore, if $E<0$, one can solve the Einstein equations of motion and get the  wormhole metric \eqref{ymetric} with 
\be\label{Lcharged} 
L^4=\frac{|E|}{3\pi^2M^4_{\text{\tiny P}}}\,,
\ee
and 
\be\label{ycoord} 
y\equiv 2\pi M^2_\tP L^2\tau\,,
\ee 
see \cite{Martucci:2024trp} for more details. Note, in particular, that
\be\label{taupm} 
\tau_\pm=\pm \frac1{4M^2_\tP L^2}\,.
\ee

The non-trivial step is to find a sensible solution $s^i(\tau)$  that extremizes the one-dimensional action \eqref{seffact} and interpolates between the boundary values $s_-^i$ and $s_+^i$. This point will be addressed in the following subsection. Assuming such a solution has been found, the imaginary axion profile can be obtained by integrating \eqref{aidiff}. In the proper time gauge \eqref{propergauge} and in terms of the real fields $\varphi^i$ introduced in \eqref{aidef}, these equations read
\be\label{varphieq} 
\frac{\d \varphi^i}{\d \tau}=\calg^{ij}q_j\,.
\ee
These uniquely determine $\varphi^i(\tau)$ up to an integration constant, which can be reabsorbed in $a^i_0$. 
On the other hand, the $a^i_0$ are constant `zero modes', which one should integrate over in \eqref{pathintdec} and can therefore be safely ignored. 

Note also that the reduced action \eqref{seffact} scales homogeneously under the simultaneous  rescalings $\tau\rightarrow \lambda^{-1}\tau$ and  ${\bf q}\rightarrow \lambda{\bf q}$. This implies that, if $s^i(\tau)$ extremizes \eqref{seffact} and interpolates between $s^i_-$ and $s^i_+$ for a charge vector ${\bf q}$, then $s^i(\lambda^{-1}\tau)$ extremizes \eqref{seffact} and interpolates between the same boundary values $s^i_-$ and $s^i_+$  for rescaled  charge vector $\lambda{\bf q}$. Therefore, whenever there exists a sensible saxionic saddle for a primitive charge vector  ${\bf q}\in V^*_\mathbb{Z}$, the same saxionic profile describes a solution for any other rescaled charge vector $n{\bf q}$, for any $n\in \mathbb{Z}_{\geq 2}$ \cite{Licciardello:2026roi}.


\subsection{The Imaginary Distance Bound}

It is also interesting to use \eqref{varphieq} to rewrite the constraint \eqref{constE} as 
\be\label{timelikecond} 
\calg_{ij}({\bm s})\left(\dot s^i\dot s^j-\dot \varphi^i\dot\varphi^j\right)=2E\,.
\ee
Recalling \eqref{taupm}, \eqref{Lcharged} and the condition $E<0$, \eqref{timelikecond} implies  that the saxions and the imaginary axions describe a time-like trajectory of fixed length 
\be 
\int^{\tau_+}_{\tau_-}\sqrt{-\d s^2_\calm|_{\text{\tiny WH}}}=2D_{\text{\tiny IDB}}\,,
\ee
with 
\be\label{DIDB} 
D_{\text{\tiny IDB}}\equiv \frac\pi2\sqrt{\frac32}\,,
\ee
as measured by the line element 
\be 
\d s^2_\calm=\calg_{ij}\d s^i\d s^j-\calg_{ij}\d\varphi^i\d\varphi^j\,.
\ee

Another key point is that, once the solution $\varphi^i(\tau)$ of \eqref{varphieq} has been obtained, the on-shell value of the action \eqref{Sqaction} depends only on the asymptotic values of $\varphi^i$ through the universal formula
\be\label{onshellWH} 
S^{\bf q}_{\tE}|_{\text{\tiny WH}}=2\pi q_i \left[\varphi^i(\tau_+)-\varphi^i(\tau_-)\right]\equiv 2\pi \langle{\bf q},{\bm\varphi}(\tau_+)\rangle-2\pi \langle{\bf q},{\bm\varphi}(\tau_-)\rangle\,.
\ee
Indeed, the on-shell value of the action \eqref{SEshort} always vanishes, as one can realize by a simple scaling argument \cite{Witten:2026twr}, or more directly by using the traced Einstein equations. Notice that \eqref{onshellWH} does not depend on the integration constants of \eqref{varphieq}, consistently with the above observations. By using \eqref{onshellWH} we see that the amplitude formula \eqref{pathintdec} becomes
\be\label{pathintdec2} 
\begin{aligned}
\langle{\bm s}_+,{\bm a}_+;\tau_+|{\bm s}_-,{\bm a}_-;\tau_-\rangle|_{\text{\tiny WH}}&=\sum_{{\bf q}} \cala_{\bf q}\,e^{2\pi\ii  q_i(a_+^i- a_-^i)}e^{-S^{\bf q}_{\tE}|_{\text{\tiny WH}}}\\
&=\sum_{{\bf q}}\cala_{\bf q}\exp\left[-2\pi\langle {\bf q},{\bm\varphi}(\tau_+)-\ii {\bm a}_+\rangle+2\pi\langle {\bf q},{\bm\varphi}(\tau_-)-\ii {\bm a}_-\rangle\right]\,,
\end{aligned}
\ee
where the coefficients $\cala_{\bf q}\sim\calo(1)$, $\forall \bf q$, incorporate the quantum corrections coming from the path integral fluctuations around the classical saddles, as well as the effect of possible operator insertions -- see Footnote \ref{foot:ins}. The sum in \eqref{pathintdec2} actually includes only the charge vectors for which there exists a sensible saxionic profile $s^i(\tau)$ interpolating between $s^i_-$ and $s^i_+$. As argued above, if this condition is satisfied by a primitive ${\bf q}\in V^*_\mathbb{Z}$, then it is satisfied by its infinitely many multiples $n{\bf q}$. Assuming that this is indeed the case,  by taking the analytic continuation
\be\label{ancont} 
{\bm a}_\pm\rightarrow {\bm a}_\pm -\ii {\bm\varphi}(\tau_\pm)
\ee
of the amplitude \eqref{pathintdec2}, one gets an infinite sum of $\calo(1)$ contributions, which leads to a divergence. 

A similar divergence is obtained by directly evaluating \eqref{WHampl} on the 
wormhole saddle with the imaginary axion profile \eqref{aidef}, as in 
\cite{Maldacena:2026jqd}. 
This solution obeys the complex Dirichlet boundary conditions $a^i(\tau_\pm)=a^i_\pm-\ii \varphi^i(\tau_\pm)$ and has arbitrary radius $L$. Since  $S_\tE|_{\text{\tiny WH}}=0$ on these saddles, by integrating over $L$ one gets a divergence. However, precisely because  $S_\tE|_{\text{\tiny WH}}=0$, the semiclassical approximation appears unreliable  and quantum corrections should become important \cite{Arkani-Hamed:2007cpn,Witten:2026twr} in the first place. On the other hand, as already emphasized in \cite{DiUbaldo:2026rly} and as we will more explicitly verify in the following subsections, the semiclassical conditions are easily realized for the fixed-charge wormholes, and therefore the semiclassical expression \eqref{pathintdec2} of \eqref{pathintdec} should be fully reliable. The approach followed in this subsection explicitly shows how the imaginary axion trajectories considered in \cite{Maldacena:2026jqd} are nevertheless relevant also in the semi-classically controlled  fixed-charge description.

In \cite{DiUbaldo:2026rly,Maldacena:2026jqd} these types of divergences are interpreted as detecting an intrinsic inconsistency of the EFT we started from, and therefore signal the necessity of a modification thereof. The axion formulation of the fixed-charge decomposition exploited above  allows us to directly relate this requirement to the timelike universal half-distance \eqref{DIDB}, and to  formulate more precisely the Imaginary Distance Bound (IDB) in our context. Given the symmetries of the wormhole geometry under $\tau\rightarrow -\tau$, one can focus on symmetric saxion profiles $s^i(\tau)=s^i(-\tau)$ and antisymmetric imaginary axion profiles $\varphi^i(-\tau)=-\varphi^i(\tau)$. So, at the minimal wormhole radius $\varphi^i(\tau=0)=0$,  and moving towards any  of the two asymptotic boundaries, the scalars $s^i(\tau),\varphi^i(\tau)$ traverse a universal timelike (or, loosely speaking, imaginary) distance given by \eqref{DIDB}. The IDB therefore requires that the EFT we started from should break down at some point along this time-like field space trajectory, namely at or before the limiting distance $D_{\text{\tiny IDB}}$ is reached.   

We postpone a detailed discussion of how the IDB can be concretely realized until Section \ref{sec:IDBrealization}. Here, we simply emphasize that the above formulation of the IDB highlights its strong dependence on the existence of sensible saxion profiles, which in turn determine the charge vectors ${\bf q}$ that contribute to the amplitude \eqref{pathintdec2}. To address this issue, we must specify the saxion domains more explicitly and solve the saxion equations. We do so in the following subsection.

\subsection{A universal class of wormhole solutions}
\label{sec:homsol}

We start by discussing some aspects regarding the saxion domain, which has so far been left unspecified. As obvious consistency conditions, on the saxion domain the K\"ahler potential \eqref{CYK} should be well defined and the kinetic matrices $\calg_{ij}$ and $-\Im\caln_{IJ}$ appearing in \eqref{kinetict} and \eqref{U(1)kin} should be  positive definite. These requirements are 
discussed in some detail in the Appendix \ref{app:constr} and boil down to the constraints \eqref{Prhocond}. 

Suppose  first that $\rho=0$. In this case we have just to impose that $P({\bm s})>0$ and that the matrix $P_{ij}({\bm s})$ is negative  definite along the directions tangent to the constant-$P$ hypersurfaces.\footnote{We emphasize once again that, while these conditions are automatically satisfied in various string theory constructions, we keep avoiding any reference to such models. }  These constraints are invariant under a simultaneous rescaling of all the saxions $s^i\rightarrow \lambda s^i$, with $\lambda\in\mathbb{R}_{>0}$, and so for $\rho=0$ the maximal possible saxionic domain, defined just by these conditions, has a conical structure. We will therefore assume that, for $\rho=0$, the actual saxionic  domain is a convex subcone of this maximal conical domain, and we will refer it as {\em saxionic cone}, and denote it as $\Delta$.\footnote{We allow $\Delta$ to be a strict subcone of the maximal possible saxionic domain (for $\rho=0$) for the sake of generality. For instance, the EFT may admit a UV completion that forces the domain to stop at apparently regular point. This can indeed happen in the string theory models discussed in  Section \ref{sec:IDBrealization}.}

A non-vanishing  $\rho\neq 0$ just modifies the condition  $P({\bm s})>0$ into $P({\bm s})>\frac14\rho$ or $P({\bm s})>-\frac12\rho$, for $\rho>0$ or $\rho<0$ respectively. Hence, for $\rho\neq 0$, the saxionic domain can be regarded as a strict subset of the saxionic cone $\Delta$, which however significantly differs from $\Delta$ only for  `small' saxions. Indeed, since $P(\lambda{\bm s})=\lambda^3P({\bm s})$, by going sufficiently far away along  a given saxionic ray  inside $\Delta$, we can make $P({\bm s})$  arbitrarily larger than $|\rho|$, and consider $|\rho|/P({\bm s})$ as a small perturbation. We will therefore first discuss the case $\rho=0$, and subsequently examine whether and how the corresponding results are modified when $\rho$ is non-vanishing.

So, let us start by assuming that $\rho=0$, and therefore that 
\be\label{rho0K} 
K=-\log P({\bm s})
\ee
and the theory is defined on a saxionic cone  $\Delta$. In this case one can adapt to the present setting the results of \cite{Martucci:2024trp,Licciardello:2026roi}. As in those papers, in order to study the saxion saddle equations, it is convenient to parametrize the saxion domain by alternative coordinates, the {\em dual saxions} $\ell_i$ defined as follows
\be\label{dualsax} 
\ell_i=-\frac12\frac{\del K}{\del s^i}\,.
\ee
These coordinates identify the components of a vector  ${\bm\ell}\in V^*_\mathbb{R}$, and so we can regard  \eqref{dualsax} as defining an invertible map
\be\label{sellmap} 
\mathscr{F}:\ {\bm s}\in\Delta \ \mapsto \  {\bm\ell}= -\frac12\frac{\del K}{\del {\bm s}}\in V^*_\mathbb{R}
\ee
We will denote by $\calp\subset V^*_\mathbb{R}$, the corresponding dual saxion domain, that is, the image of $\Delta$ under \eqref{sellmap}:
\be\label{dualsaxdom} 
\calp\equiv \mathscr{F}(\Delta)\,.
\ee
By using \eqref{rho0K} and the homogeneity of $P({\bm s})$, it is easy to see that $\calp$ is also a cone, in the sense that if ${\bm\ell}\in \calp$, then $\lambda{\bm\ell}\in \calp$ for any $\lambda\in \mathbb{R}_{>0}$. For this reason we will refer to $\calp$ as the {\em dual saxionic cone}.

It is also convenient to introduce a corresponding kinetic potential
\be\label{tildeK}
\widetilde K({\bm\ell})\equiv \log H({\bm\ell})\,,\qquad \text{with}\quad H({\bm\ell})=P^{-1}({\bm s}({\bm\ell}))\,,
\ee
which, for example, provides the inverse of \eqref{dualsax} and the inverse of the metric \eqref{defcalg}:
\be\label{saxfromell} 
s^i=\frac12\frac{\del\widetilde K}{\del\ell_i}\,,\qquad \calg^{ij}=-\frac12\frac{\del^2\widetilde K}{\del\ell_i\del\ell_j}
\ee
One can then rewrite the truncated one-dimensional action \eqref{seffact} as
\be\label{seffact2} 
2\pi\int\d\tau \Big[\frac12 \calg^{ij}({\bm \ell})\dot \ell_i\dot\ell_j-V_{\bf q}({\bm \ell})\Big]\,,\qquad V_{\bf q}({\bm \ell})\equiv -\frac12\calg^{ij}({\bm\ell})q_iq_j\,.
\ee
Notice that the homogeneity  $P(\lambda{\bm s})=\lambda^3P({\bm s})$ translates into the homogeneity 
\be\label{tildePhom} 
H(\lambda{\bm \ell})=\lambda^3 H({\bm\ell})\,,
\ee 
and therefore, for instance, $\calg^{ij}(\lambda{\bm\ell})=\lambda^{-2}\calg^{ij}({\bm\ell})$. Let us now observe that the charge lattice $V^*_\mathbb{Z}$ and the dual saxionic domain \eqref{dualsaxdom} are both subsets of $V^*_\mathbb{R}$. We denote the common subset as follows
\be\label{WHsubsector} 
\calc_{\text{\tiny WH}}\equiv \calp\cap V^*_\mathbb{Z}\,. 
\ee
By exploiting the homogeneity \eqref{tildePhom}, one can then easily verify  \cite{Martucci:2024trp,Licciardello:2026roi} that, for {\em any} ${\bf q}\in \calc_{\text{\tiny WH}}$ there always exist sensible saddles of \eqref{seffact2}, describing straight radial trajectories in $\calp$, in the direction identified by ${\bf q}$. More explicitly, in terms of the Euclidean time $y\in\left(-\frac\pi2,\frac\pi2\right)$ -- see \eqref{ycoord} -- this dual saxion trajectory is given by    
\be\label{ellsol} 
{\bm\ell}(y)={\bm\ell}_*\cos y\,,
\ee
where ${\bm\ell}_*$ is an {\em arbitrary} element of the ray in $\calp$ identified by ${\bf q}\in \calc_{\text{\tiny WH}}$:
\be\label{ellstarray} 
{\bm\ell}_*\in\{\,\lambda {\bf q}\,|\,\lambda\in\mathbb{R}_{>0}\}\,.
\ee 
Notice that, by homogeneity, \eqref{ellsol} implies that
\be\label{sprof} 
{\bm s}(y)=\frac{{\bm s}_*}{\cos y}\,.
\ee

The solution \eqref{ellsol} therefore describes an overall homogeneous rescaling of all the dual saxions, along the direction selected by ${\bf q}$. For this reason, configurations of this kind were dubbed ``homogeneous'' wormhole solutions in \cite{Martucci:2024trp}.
Clearly ${\bm\ell}_*$ identifies the dual saxions at the wormhole minimal radius $y=0$. Since at this point $\dot{\bm\ell}=0$, it also determines the  energy \eqref{constE}, and therefore the wormhole radius \eqref{Lcharged}:
\be\label{Lcharged2} 
L^4=\frac{\calg^{ij}({\bm\ell}_*)q_iq_j}{6\pi^2M^4_{\text{\tiny P}}}\,.
\ee

Using \eqref{ellsol}, and exploiting again the homogeneity \eqref{tildePhom}, one can easily integrate \eqref{varphieq} too:
\be\label{varphisol} 
{\bm\varphi}(y)={\bm s}_*\tan y\,,
\ee
where ${\bm s}_*\in\Delta$ is the image of ${\bm\ell}_*$ under the first of \eqref{saxfromell}, and we imposed ${\bm\varphi}(y=0)=0$. In deriving \eqref{varphisol}, one has to use \eqref{ycoord} and  the identity $\calg^{ij}\ell_j=s^i$, which again follows from homogeneity. Recalling \eqref{aidef}, we can combine \eqref{sprof} and \eqref{varphisol} into
\be\label{imtprof} 
{\bm t}(y)={\bm a}_0+\ii{\bm s}_*\frac{1-\sin y}{\cos y}\quad,\quad \overline{\bm t}(y)={\bm a}_0-\ii{\bm s}_*\frac{1+\sin y}{\cos y}\,.
\ee
Note that $\overline{\bm t}(y)\neq \overline{{\bm t}(y)}$, since we have analytically extended the axion.

Equations \eqref{ellsol} and \eqref{varphisol} explicitly show that these profiles are invariant under an arbitrary positive rescaling of the charge vector ${\bf q}$, in agreement with the general considerations above. (By contrast, the wormhole radius \eqref{Lcharged2} does change under such a rescaling.) Moreover, by flipping the sign of the charge vector, and therefore assuming  $-{\bf q}\in\calc_{\text{\tiny WH}}$, one gets a corresponding {\em anti}-wormhole solution. In this case, \eqref{ellsol} is unchanged (with ${\bm\ell}_*\propto-{\bf q}$), whereas \eqref{varphisol} becomes
$
{\bm\varphi}(y)=-{\bm s}_*\tan y$.

Notice that the dual saxions in \eqref{ellsol} vanish asymptotically, while the imaginary axions in \eqref{varphisol} diverge, as either spacetime boundary $y\to\pm\frac{\pi}{2}$ is approached. We will discuss these asymptotic degenerations further in the next subsection, but anticipate that they do not compromise the reliability of these wormhole solutions.

We also emphasize that the homogeneous wormhole solutions described in this subsection are by no means the only ones associated with a given charge vector ${\bf q}$. Indeed, additional solutions may exist, corresponding to initial values ${\bm\ell}_*$ that are not aligned with ${\bf q}$. On the other hand, our aim is to investigate the implications of the IDB and the IWSP for the $\caln=2$ axiverse models under consideration, and as we will see the mere existence of these homogeneous wormholes already provides substantial information. 

Let us finally return to the case $\rho\neq 0$. As already mentioned, a nonzero $\rho$ can be treated perturbatively, provided that $|\rho|/P({\bm s})\ll 1$. In terms of the homogeneous function $H({\bm\ell})$ introduced in \eqref{tildeK}, this requires that $|\rho|H({\bm\ell})\ll 1$ along the entire wormhole solution. For the homogeneous wormhole solutions \eqref{ellsol}, it suffices to impose
\be\label{Hrhocond}
\varepsilon_*\equiv |\rho|H({\bm\ell}_*)\ll 1\,.
\ee
For any fixed charge ${\bf q}\in\calc_{\text{\tiny WH}}$ and any value of $\rho$, the homogeneity of $H({\bm\ell})$ allows us to make $\varepsilon_*$ arbitrarily small by choosing ${\bm\ell}_*$ sufficiently small along the ray \eqref{ellstarray}, thereby rendering the corrections negligible. We observe that $\rho=0$ is a marginal case, and even an arbitrarily small $\rho$ may change the way in which the solution ends. For instance, the saxions can stop at large but finite values, so that the wormholes connect two asymptotically flat vacua at finite distance in field space. However, the effect vanishes for $\varepsilon_*\rightarrow 0$ and it would not alter our conclusions regarding the IDB and the IWSP. Furthermore, the wormhole radius $L$ determined by \eqref{Lcharged2} is homogeneous of degree $-1/2$ in ${\bm\ell}_*$. Hence, rescaling ${\bm\ell}_*$ to smaller values increases $L$, further justifying the neglect of possible higher-curvature corrections to the equations of motion.


\subsection{Long distance information}

As stated in the introduction, the IWSP implies that the fixed-charge spectral decomposition of imaginary wormholes encodes coarse-grained information about the types of fundamental instanton corrections that should realize the IDB. In \cite{Licciardello:2026roi}, it was proposed that one possible strategy for extracting this information is to exploit the bilocal long-wavelength EFT describing the long-distance effects of two-sided wormholes of the type depicted in Figure~\ref{fig:WH}. In the present context, at distances much larger than the wormhole radius $L$, the wormhole contributions in \eqref{pathintdec2} should be represented by insertions of effective local operators in a bilocal EFT on $\mathbb{R}^4_+ \times \mathbb{R}^4_-$, of the type recently discussed in \cite{Witten:2026twr}.\footnote{Previous investigations of long-wavelength wormhole effects -- see \cite{Hebecker:2018ofv} for a review and a complete list of references -- typically focused on the low-energy EFT associated with a \emph{single} connected universe.}

First of all, the wormhole solution breaks the asymptotic $\mathbb{R}^4_+ \times \mathbb{R}^4_-$ translational symmetries. Therefore, it carries $4+4$ bosonic Goldstone zero modes, $(x^\mu_+,x^\mu_-)\in\mathbb{R}^4_+ \times \mathbb{R}^4_-$. At distances much larger than $L$, the wormhole throat appears pointlike to the asymptotic observers living on the two sides of the wormhole. So $(x^\mu_+,x^\mu_-)\in\mathbb{R}^4_+ \times \mathbb{R}^4_-$  represents the wormhole position on the two asymptotically flat spacetimes. Integrating over these zero modes produces an overall factor 
\be\label{dxfactor} 
\int_{\mathbb{R}^4_+ \times \mathbb{R}^4_-}\d^4 x_+\d^4 x_-
\ee
which should appear on the r.h.s.\ of  \eqref{pathintdec2}, giving it the structure of a bilocal effective interaction.    

Furthermore, the homogeneous wormhole solutions discussed in Section \ref{sec:homsol} have the important property of being asymptotically one-half BPS. One way to see it is to recall that, in our context, there also exist singular BPS extremal saddles carrying some zero-form charge vector ${\bf q}$, and preserving four global supersymmetries.
These  do not deform the Euclidean spacetime and have a singularity in the dual saxion profile, which  in spherical coordinates around the singularity is given by
\cite{Lanza:2021udy,Martucci:2024trp} \be\label{extrdualsax} 
{\bm\ell}(r)={\bm\ell}_\infty+\frac{{\bf q}}{2\pi M^2_\tP r^2}\,.
\ee
The singularity at $r=0$  
may be interpreted as representing the insertion of some fundamental BPS instanton, whose backreaction precisely produces the BPS extremal  solutions.

We can now compare the BPS extremal profile  \eqref{extrdualsax} with the wormhole solution \eqref{ellsol}. In order to do that, let us express  \eqref{ellsol} in the radial coordinates $r_\pm$ appearing in \eqref{WHmetric}, which are related to the coordinate $y$ as in  \eqref{ytaur}. By using the fact that ${\bm\ell}_*=\lambda {\bf q}$ for some $\lambda>0$, the equations  \eqref{Lcharged2} and \eqref{saxfromell}, together with the  homogeneity of $H({\bm\ell})$, imply the relation $\lambda=(2\pi M^2_\tP L^2)^{-1}$. Combining this result with \eqref{ytaur}, we see that the dual saxion profile \eqref{ellsol}
splits into the two branches
\be 
{\bm\ell}(r_\pm)=\frac{\bf q}{2\pi M^2_\tP\, r^2_\pm}\,.
\ee
Comparing with \eqref{extrdualsax}, and taking into account that $r_-$ has opposite orientation with respect to the global coordinate $y$, we see that from the viewpoint of two long distance  observers living on the upper and lower sides of the wormhole, the two profiles \eqref{ellsol} look like extremal BPS and anti-BPS solutions with ${\bm\ell}_\infty=0$ and carrying charge vectors $\pm {\bf q}$, respectively.

Relatedly, there appear only two quartets of Goldstino zero modes $\theta^{\alpha}_{(1)+},\theta^\alpha_{(2)+}$ and $\bar\theta^{\dot\alpha}_{(1)-},\bar\theta^{\dot\alpha}_{(2)-}$, characterizing the long-distance behavior of the homogeneous wormhole solutions. These  contribute a further integration factor 
\be\label{dthetafactor}  
\int \d^4\theta_+\d^4\bar\theta_-
\ee
which, together with \eqref{dxfactor}, seems to give the homogeneous wormhole amplitude the structure of a bilocal F-term. To further support this possibility, we can try to show that the wormhole amplitude depends holomorphically on the  asymptotic chiral moduli $t^i_\pm=a^i_\pm+\ii s^i_\pm $. This is not so straightforward, since both \eqref{ellsol} and \eqref{varphisol} degenerate at the asymptotic values $y_\pm=\pm\frac\pi2$. So, for instance combining \eqref{varphisol} and \eqref{onshellWH} we get a diverging on-shell action $S^{\bf q}_\tE|_{\text{\tiny WH}}=\infty$,\footnote{Using homogeneity, one can easily prove that $\ell_is^i=\frac32$. Therefore, since ${\bm\ell}_*=\lambda{\bf q}$ with $\lambda>0$, $\langle{\bf q},{\bm s}_*\rangle=\lambda^{-1}\langle{\bm\ell}_*,{\bm s}_*\rangle=\frac32\lambda^{-1}>0$, and $S^{\bf q}_\tE|_{\text{\tiny WH}}=4\pi \langle {\bf q},{\bm s}_*\rangle\,\tan y|_{y=\frac\pi2}=\infty$.} 
and  the amplitude \eqref{pathintdec2} appears to be identically vanishing. 

On the other hand, we are actually interested in the contribution \eqref{pathintdec2} after we make the analytic continuation, which in fact cancels the diverging on-shell action by another diverging contribution. In order to extract some useful information, it is therefore convenient to slightly regularize these degenerations, as already done in \cite{Martucci:2024trp,Licciardello:2026roi}, see also \cite{Giddings:1989bq,Park:1990ep}. While one may consider different regularizations, for our purposes it is sufficient to introduce an IR cutoff by placing the boundaries at finite values  $y_\pm=\pm y_{\text{\tiny IR}}\equiv\pm\left(\frac\pi2-\varepsilon\right)$. Notice that this corresponds to placing the asymptotic  boundaries  at some radius $r_\pm= r_{\text{\tiny IR}}\equiv \frac{L}{\sqrt\varepsilon}\gg L$ (which depends on the charge vector ${\bf q}$), see \eqref{ytaur}. With such regularization \eqref{sprof} implies that the saxions have asymptotic values 
\be\label{regspm} 
{\bm s}_+={\bm s}_-=\frac{{\bm s}_*}{\cos y_{\text{\tiny IR}}}= \frac{{\bm s}_*}{\varepsilon}+\calo(\varepsilon)
\ee
while the on-shell action \eqref{onshellWH} becomes
\be 
\begin{aligned}
S^{\bf q}_\tE|_{\text{\tiny WH}}&=4\pi \langle {\bf q},{\bm s}_*\rangle\,\tan y_{\text{\tiny IR}}=\frac{4\pi \langle {\bf q},{\bm s}_*\rangle}{\varepsilon}+\calo(\varepsilon)\\
&=2\pi \big(\langle {\bf q},{\bm s}_+\rangle+ \langle {\bf q},{\bm s}_-\rangle\big)\left[1+\calo(\varepsilon^2)\right]\,.
\end{aligned}
\ee
Since the boundaries are now at a finite radius, the Gibbons--Hawking--York term must be added to this -- see Footnote \ref{foot:GHY}. With the flat-space subtraction it equals $4\pi\langle{\bf q},{\bm s}_*\rangle\tan\frac\varepsilon2$, and the total is exactly 
\be 
S^{\bf q}_\tE|_{\text{\tiny WH}}+S_{\text{\tiny GHY}}|_{\text{\tiny WH}}=2\pi\big(\langle {\bf q},{\bm s}_+\rangle+ \langle {\bf q},{\bm s}_-\rangle\big)\,,
\ee 
with no $\calo(\varepsilon^2)$ correction.

We therefore conclude that, for any fixed primitive charge vector ${\bf q}\in \calc_{\text{\tiny WH}}$, the homogeneous wormhole contribution to the amplitude \eqref{pathintdec2} takes the form
\be\label{homWHcontr}
\sum_{n\in \mathbb{Z}_{\geq 1}} \cala_{n{\bf q}}\,e^{2\pi n\ii \langle {\bf q},{\bm t}_+\rangle } e^{-2\pi n\ii \langle {\bf q},\overline{\bm t}_-\rangle } +\text{c.c.}\,,\qquad (\forall{\bf q}\in \calc_{\text{\tiny WH}})
\ee
where
\be
{\bm t}_\pm={\bm a}_\pm+\ii{\bm s}_\pm\,,
\ee
and the c.c.\ contribution comes from conjugate homogeneous wormholes, carrying charge $-n{\bf q}$.  Notice that, if the throat saxions $s^i_*$ are finite and the asymptotic axions $a^i_\pm$ are real, the terms appearing in \eqref{homWHcontr} are exponentially suppressed for small but finite $\varepsilon$, and vanish in the $\varepsilon\rightarrow 0$ limit, in which the regularization is removed. On the other hand, things drastically change if we perform the analytic continuation \eqref{ancont}.  In the present case -- recalling that ${\bm\varphi}(\tau_\pm)=\pm{\bm s}_*\tan y_{\text{\tiny IR}}=\pm{\bm s}_\pm\,[1+\calo(\varepsilon^2)]$ --  this becomes 
\be\label{homWHimag} 
{\bm a}_\pm\rightarrow {\bm a}_\pm\mp\ii {\bm s}_\pm\,,
\ee 
before taking the $\varepsilon\rightarrow 0$ limit. Therefore ${\bm t}_+\rightarrow {\bm a}_+$ and $\overline{\bm t}_-\rightarrow {\bm a}_-$ become real, and all the terms in the first sum of \eqref{homWHcontr} become of order one, leading to the type of divergence underlying the IDB. (The conjugate terms are instead further suppressed; they become of order one under the opposite continuation ${\bm a}_\pm\rightarrow {\bm a}_\pm\pm\ii {\bm s}_\pm$, which selects the anti-wormholes.)

Taking into account the integration factors \eqref{dxfactor} and \eqref{dthetafactor}, we also see that \eqref{homWHcontr} has the form of a bilocal F-term, or more precisely of a bilocal combination of an F-term on $\mathbb{R}^4_+$ and an anti-F-term on $\mathbb{R}^4_-$. This structure will play a key role in the application of the IWSP, which will be discussed in Section \ref{sec:IDBrealization}. 

We emphasize that \eqref{homWHcontr} does not explicitly take into account further fermionic zero modes, other than the Goldstini of \eqref{dthetafactor}, associated with the complete supersymmetry breaking due to the non-trivial wormhole geometry. These  are necessarily localized around the wormhole neck, precisely as in the $\caln=1$ models considered in \cite{Martucci:2024trp,Licciardello:2026roi}, and should be appropriately accounted for (see for instance \cite{Iliesiu:2021are,Boruch:2026lzg}), together with possible operator insertions, when evaluating the wormhole contribution. Nevertheless, we expect them not to affect the bilocal F-term structure highlighted in \eqref{homWHcontr}, which should characterize the leading long-distance information carried by the wormhole contribution.


\section{IDB and IWSP predictions}

\label{sec:IDBrealization}

Summarizing so far, in Section \ref{sec:WH} we have shown how the $\caln=2$ axiverse models described in Section \ref{sec:4dmodels} are characterized by a universal family of wormhole solutions, carrying charge vectors ${\bf q}\in\calc_{\text{\tiny WH}}$ (and the conjugate $-{\bf q}$). More precisely, after appropriately regularizing these wormholes, each primitive  ${\bf q}\in\calc_{\text{\tiny WH}}$ identifies a corresponding infinite sum of terms of the form \eqref{homWHcontr}. Under the analytic continuation \eqref{homWHimag} the terms in \eqref{homWHcontr} become of order $\calo(1)$ and provide the spectral decomposition of an imaginary wormhole, which signals the onset of an instability. The IDB then predicts the appearance of corresponding instanton corrections to the EFT we started from, while the IWSP implies that coarse-grained information on these corrections is encoded in \eqref{homWHcontr} itself.

First of all, let us check that the IDB can be realized by the presence of BPS fundamental instantons. Such instantons would generate  (either two- or higher-derivative) F-term corrections, which are holomorphic in the chiral fields $t^i=a^i+\ii s^i$, and are therefore proportional to the local operators 
\be\label{caloq} 
\calo_{\bf q}(x)=e^{2\pi\ii \langle {\bf q}, {\bm t}(x)\rangle}=e^{2\pi\ii \langle {\bf q}, {\bm a}(x)\rangle}e^{-2\pi \langle {\bf q}, {\bm s}(x)\rangle}\,.
\ee
 These operators are the simplest ones carrying charges ${\bf q}=\{q_i\}$ under the non-invertible axion shift symmetry discussed in Section \ref{sec:noninv}.  Therefore, BPS instantons break the axion shift symmetry we assumed in the first place. However, it is technically natural \cite{tHooft:1979rat} to require that this breaking is small, and this condition is realized if the Lagrangian is corrected by operators \eqref{caloq}  with charges belonging to the set
 \be\label{calcI} 
\calc_{\rm I}=\{  {\bf q}\in V^*_\mathbb{Z}\,|\, \langle {\bf q}, {\bm s}\rangle>0\,,\ \forall {\bm s}\in\Delta\}\,.
 \ee
 Indeed if ${\bf q}\in\calc_{\rm I}$, for {\em real} axions, $|\calo_{\bf q}(x)|=e^{-2\pi \langle {\bf q}, {\bm s}\rangle}$ can be made exponentially small by rescaling ${\bm s}\rightarrow \lambda{\bm s}$, with $\lambda>1$, inside the saxionic cone $\Delta$. Therefore, as in \cite{Lanza:2020qmt,Lanza:2021udy}, we will identify \eqref{calcI} with the set of possible BPS instanton charges. On the other hand, anti-BPS instantons carry charges $-{\bf q}$, with  ${\bf q}\in\calc_{\rm I}$, and generate corrections proportional to $\overline\calo_{\bf q}$.

 We observe  that, once the set \eqref{calcI} of possible BPS instanton charges has been identified,  it can be used to identify the saxionic cone $\Delta$ as the set of saxion vectors ${\bm s}\in V_\mathbb{R}$ such that $\langle{\bf q},{\bm s}\rangle>0$ for any ${\bf q}\in \calc_{\rm I}$. As discussed at the beginning of Section \ref{sec:homsol} and in Appendix \ref{app:constr}, in the presence of a non-vanishing $\rho\neq 0$ parameter, the actual saxion domain should be contained in $\Delta$. Taking into account the axions, the vector multiplet moduli space of the $\caln=2$ axiverse models of Section \ref{sec:4dmodels} should be given by a U(1)$^n$ fibration over this saxion domain. Let us denote this moduli space as $\calm$.

 So, for sufficiently large saxions, the BPS instanton corrections  are tiny and may be neglected. However, they can become sizable after we  analytically extend the axions to imaginary values, as prescribed by the IDB. In our context, this can be tested by probing the imaginary wormhole profile, along the lines of \cite{Maldacena:2026jqd}  by means of the operators \eqref{caloq}, and their complex conjugates -- see also \cite{Licciardello:2026roi}, and \cite{Lin:2026ztf} for a different argument using probe instantons. Indeed, by using \eqref{imtprof} it is immediate to conclude that $|\calo_{\bf q}(y)|\rightarrow 1$ as $y\rightarrow \frac\pi2$,  and    $|\overline\calo_{\bf q}|\rightarrow 1$ as $y\rightarrow -\frac\pi2$. That is, either BPS or anti-BPS instanton corrections become of order one as one approaches the asymptotic boundaries of the imaginary wormholes, and can therefore realize the IDB.  
 
However, in its minimal form, the IDB can be realized by just a few BPS (and anti-BPS) instantons, with a priori no restriction on the corresponding charges in \eqref{calcI}. 
Additional information can instead be given by the structure \eqref{homWHcontr} of the wormhole amplitude which,  according to the IWSP \eqref{IWSP}, should encode coarse-grained information on the actual corrections coming from the quantum gravitational UV completion. Indeed, not only does the bilocal F-term structure of \eqref{homWHcontr} confirm that the corrections should correspond to BPS instantons, it also clearly indicates that: 1) the corresponding charges should primarily be contained in  $\calc_{\text{\tiny WH}}\subset \calc_{\rm I}$\footnote{This inclusion follows from the convexity of $\Delta$. Indeed, the positivity of $\calg_{ij}$ means that $\log P$ is concave on $\Delta$. Then $P^{1/3}$, being positive, homogeneous of degree one and quasi-concave, is concave, so that $P_i({\bm s})\,s'^i\geq 3P({\bm s})^{2/3}P({\bm s}')^{1/3}$ for any ${\bm s},{\bm s}'\in\Delta$. By \eqref{dualsax}, this gives $\langle{\bm\ell}({\bm s}),{\bm s}'\rangle\geq\frac32\,[P({\bm s}')/P({\bm s})]^{1/3}>0$.}, and 2) they should generically affect the prepotential \eqref{N=2prep} (rather than just higher derivative terms). It is actually natural to slightly extend this prediction to the entire set of charge vectors belonging to 
\be\label{CEFTI} 
\calc_{\rm I}^{\text{\tiny EFT}}\equiv \big(\overline\calp\cap V^*_\mathbb{Z}\big)\setminus\{0\}\,.
\ee
Clearly $\calc_{\text{\tiny WH}}\subset \calc_{\rm I}^{\text{\tiny EFT}}$ -- see \eqref{WHsubsector}  --  and  $\calc_{\rm I}^{\text{\tiny EFT}}$  in general differs from $\calc_{\text{\tiny WH}}$ by charges belonging to the boundary (of the closure) of the dual saxionic cone $\calp$. 
The inclusion of these boundary charges is motivated by the fact that the properties of the homogeneous imaginary wormhole depend only on the direction of the charges ${\bf q}\in\calc_{\text{\tiny WH}}$, and that this direction  can be arbitrarily close to the boundary of $\overline\calp$. 

The notation used in  \eqref{CEFTI} was introduced in \cite{Lanza:2021udy,Martucci:2024trp} in the similar context of $\caln=1$ models, and refers to the fact that the set $\calc_{\rm I}^{\text{\tiny EFT}}$ identifies a special class of fundamental instanton charges, the so-called {\em EFT instanton} charges, which are basically selected by the requirement that the corresponding BPS profile \eqref{extrdualsax} is well behaved. 

So, in our framework,  we propose that  
the axion IDB \eqref{IDB} and  the IWSP \eqref{IWSP} are realized as follows:

\begin{tcolorbox}
Any  $\caln=2$ axiverse model of the type described in Section \ref{sec:4dmodels} and admitting a UV completion consistent with quantum gravity can be valid only as a perturbative description in the large-saxion regime. More precisely, its prepotential \eqref{N=2prep} must be corrected by an infinite sum of terms of the form
\be\label{DeltaF}
\Delta \calf_{\text{\tiny IWSP}}=(X^0)^2\sum_{{\bf q}\in \calc_{\rm I}^{\text{\tiny EFT}}} c_{\bf q}\, \exp\left(2\pi\ii \langle{\bf q}, {\bm t}\rangle \right)\,,
\ee
with ${\bm t}=\{t^i\equiv X^i/X^0\}$. Moreover, for any primitive ${\bf q}\in \calc_{\rm I}^{\text{\tiny EFT}}$, there should exist infinitely many multiples $n{\bf q}\in \calc_{\rm I}^{\text{\tiny EFT}}$, $n\geq 1$, such that  $c_{n{\bf q}}\neq 0$. 
\end{tcolorbox}

We emphasize that a priori, other non-perturbative corrections to the prepotential \eqref{N=2prep} may be present. However, we propose that those predicted by the IWSP as in \eqref{DeltaF} should be the ones which are genuinely quantum gravitational, while other corrections may survive under appropriate gravitational decoupling limits, for instance of the type discussed in detail in \cite{Marchesano:2023thx,Marchesano:2024tod,Castellano:2024gwi,Castellano:2026bnx}. In this sense, \eqref{DeltaF} identifies a specific pattern in which the ``Supersymmetric Genericity Conjecture" discussed in \cite{Palti:2020qlc} should be realized in  $\caln=2$ axiverse models.

In general, non-perturbative corrections \eqref{DeltaF} deform the moduli space   $\calm$ of the uncorrected theory. Moreover,  such a deformation  may be  analytically extended beyond
the original radius of convergence of the infinite sum in \eqref{DeltaF}. These extension may either preserve or change the massless spectrum.\footnote{For instance, in the case of a transition from a Coulomb to a Higgs phase.}  
Let us denote  as $\widetilde\calm$ the  maximally extended moduli space that does {\em not} include changes of the massless spectrum. We will refer to $\widetilde\calm$ as the {\em enlarged} moduli space. Even if the coordinates $t^i$ provide an unambiguous parametrization of the initial moduli space $\calm$, after considering the quantum corrections and analytical continuation to $\widetilde\calm$, the they may fail to be single-valued. In other words, if we introduce coordinates $z_i$ on $\widetilde\calm$, the functions $t^i(z)$ are generically multi-valued. In the following, we will always assume that a branch of these functions has been chosen according to the following criterion: for $z_i$ in a {\em perturbative} subregion $\calm_{\rm pert}$ in which the corrections \eqref{DeltaF} are negligible, the chosen branch of $t^i(z)$ should reproduce precisely the initial parametrization of $\calm$. In what follows, we will refer to this as the {\em perturbative criterion}; explicit applications in concrete examples will be discussed in Section~\ref{sec:explCYtests}. The perturbative criterion then selects a fundamental domain of ${\bm t}$ for parametrising $\widetilde{\mathcal{M}}$. 

The question is now whether we can say anything about the enlarged moduli space, without explicitly know the UV completion of our EFT?
In order to address this question, we first observe that, in the present framework, the axion IDB \eqref{IDB} predicts that the EFT should stop making sense at some point, or asymptotically, along the path identified by \eqref{imtprof}. Since the structure of $\widetilde\calm$ is encoded in the prepotential, this in particular means that  \eqref{DeltaF} should stop making sense at the boundary predicted by the  IDB.  

Now,  we propose that the operators $\calo_{\bf q}$ introduced in 
\eqref{caloq} with ${\bf q}\in \calc^{\text{\tiny EFT}}_{\rm I}$, and their complex conjugate $\overline\calo_{\bf q}=\exp(-2\pi\ii \langle {\bf q},\overline{\bm t}\rangle)$,  do provide a set of good observables to probe the axion IDB,  and that precisely \eqref{DeltaF} should be responsible for the realization of the IDB. 
Recalling \eqref{imtprof},  the profiles of these observables along the homogeneous imaginary wormholes are determined by
\be\label{qtprofile} 
\langle{\bf q},{\bm t}(y)\rangle=\langle{\bf q},{\bm a}_0\rangle+\ii\langle{\bf q} ,{\bm s}_*\rangle \frac{1-\sin y}{\cos y}\,,\qquad  \langle{\bf q},\overline{\bm t}(y)\rangle=\langle{\bf q},{\bm a}_0\rangle-\ii\langle{\bf q} ,{\bm s}_*\rangle \frac{1+\sin y}{\cos y}\,.
\ee
We emphasize that, in \eqref{qtprofile}, $\overline{\langle{\bf q},{\bm t}(y)\rangle}\neq \langle{\bf q},\overline{\bm t}(y)\rangle$ and, indeed,
\be 
\left|\calo_{\bf q}(y)\right|=e^{-2\pi\Im\langle{\bf q},{\bm t}(y)\rangle}\rightarrow \left\{\begin{array}{ll} 1 & \text{for $y\rightarrow \frac\pi2$} \\
0 & \text{for $y\rightarrow -\frac\pi2$} 
\end{array}\right.\,,
\ee
while 
\be 
\left|\overline\calo_{\bf q}(y)\right|=e^{2\pi\Im\langle{\bf q},\overline{\bm t}(y)\rangle}\rightarrow \left\{\begin{array}{ll} 0 & \text{for $y\rightarrow \frac\pi2$} \\
1 & \text{for $y\rightarrow -\frac\pi2$} 
\end{array}\right.\,.
\ee
So, the axion IDB \eqref{IDB} implies that, as we analytically extend the axions to imaginary values, the EFT should stop making sense before either $|\calo_{\bf q}|$ or $|\overline\calo_{\bf q}|$ becomes equal to one, for some  ${\bf q}\in \calc^{\text{\tiny EFT}}_{\rm I}$. Furthermore, this breakdown should be captured already by \eqref{DeltaF}. Given the (anti-)holomorphy of these observables and \eqref{DeltaF}, we can summarize this conclusion in the following claim:
\begin{tcolorbox}
Given any $\caln=2$ axiverse model  admitting a UV completion compatible with quantum gravity, its  enlarged  moduli space $\widetilde\calm$ must be contained in the field space region delimited by the bounds 
\be\label{posCEFT0}  
\big|\calo_{\bf q}\big|=\big|e^{2\pi\ii\langle{\bf q},{\bm t}\rangle}\big|=e^{-2\pi\Im\langle{\bf q},{\bm t}\rangle}\leq 1\,, \qquad \forall {\bf q}\in \calc^{\text{\tiny EFT}}_{\rm I}\,,
\ee
or, equivalently,
\be\label{posCEFT} 
\Im\langle{\bf q},{\bm t}\rangle\geq 0\,, \qquad \forall {\bf q}\in \calc^{\text{\tiny EFT}}_{\rm I}\,,
\ee
where  ${\bm t}$ should be regarded as taking values in a fundamental domain selected by the perturbative criterion.
\end{tcolorbox}

Since in order to move from $\calm$ to $\widetilde\calm$ analytic continuation is essential, we preferred to express conditions \eqref{posCEFT0} in terms of the complex vector ${\bm t}$, rather than directly in terms of the saxion vector ${\bm s}\equiv \Im {\bm t}$.

Note that in the initial moduli space $\calm$, the condition $\big|\calo_{\bf q}\big|\leq 1$ is in fact satisfied for any ${\bf q}$ that belongs to the larger set of BPS instanton charges $\calc_{\rm I}$. The claim implicit in \eqref{posCEFT0} is that  this does not necessarily remain true  once one considers the  enlarged  moduli space $\widetilde\calm$ for ${\bf q}\in \calc^{\text{\tiny EFT}}_{\rm I}$. We emphasize that holomorphy of the composite operators $\calo_{\bf q}(x)$  has played a key role in extracting this implication from the IDB and the IWSP, basically allowing us to translate the effect of the analytic continuation of axions to imaginary values in terms of bounds on holomorphic functions.

As will be clear from the UV-complete models discussed in the following sections, the enlarged moduli space $\widetilde\calm$ may smoothly interpolate -- away from complex codimension $\geq 1$ singularities -- between different axiverse models of the type introduced in Section \ref{sec:4dmodels}. Let us denote by $\Delta_a$ and $\calp_a$ the corresponding saxionic cones and dual saxionic cones, and by $\calc^{\text{\tiny EFT}}_{{\rm I},a}$ the corresponding set of EFT instanton charges. 
Assuming that we can use the same special coordinates $t^i=a^i+\ii s^i$ on all these `chambers', in \eqref{DeltaF} and 
\eqref{posCEFT} $\calc^{\text{\tiny EFT}}_{{\rm I}}$ should be replaced by 
\be\label{extCI}
\calc^{\text{\tiny EFT}}_{{\rm I},{\rm ext}}\equiv \bigcup_{a}\calc^{\text{\tiny EFT}}_{{\rm I},a}
\ee 

Before concluding this section, we remark that the extension of the EFT to $\widetilde\calm$ can in general require some non-gravitational non-perturbative physics.
The complete prepotential could therefore be written as follows
\be 
\calf_{\rm tot}=\calf+\Delta\calf_{\text{\tiny IWSP}}+\Delta\calf_{\text{other}}\,.
\ee
The last term would also contribute to the breaking of the axion shift symmetries, but is apparently  not captured by the coarse-grained information encoded in our wormhole solutions. It would be interesting to investigate if and how it affects the above analysis.


\section{Bottom-up implications in string theory}
\label{sec:tests}

In this section we discuss the implications of the predictions of Section~\ref{sec:IDBrealization} on type IIA compactifications on Calabi--Yau threefolds. In these compactifications the complete vector-multiplet prepotential, including all the non-perturbative corrections, can be computed exactly. We first show that these compactifications are $\caln=2$ axiverse models in the sense of Section~\ref{sec:4dmodels}, and we identify the EFT instantons of \eqref{CEFTI} with Euclidean strings wrapping a special type of holomorphic curves. We then consider in detail several examples. 

\subsection{ $\caln=2$ axiverse models from Calabi-Yau compactifications}
\label{sec:IIAdictionary}

Consider type IIA string theory compactified on a Calabi--Yau threefold $Y$. The $\caln=2$ effective theory contains  $n=h^{1,1}(Y)$ vector multiplets and $h^{2,1}(Y)+1$ hypermultiplets. At the two-derivative level, these sectors are completely decoupled and so we can focus on the $n$ vector multiplets. These include the K\"ahler moduli, which measure the sizes of the holomorphic curves of $Y$, and the axions coming from the $B$-field. 

More precisely, let $\omega_i$, $i=1,\ldots,n$, be a basis of harmonic $(1,1)$-forms with integral periods, and let $D_i$ be the Poincar\'e dual basis of four-cycles. Expanding $B+\ii J=t^i\omega_i$, where $J$ is the K\"ahler form in string units, provides the special coordinates \eqref{specialcoord}: the axions $a^i$ are the periods of the $B$-field, whose integrality fixes the periodicity \eqref{aperiod}, and the saxions $s^i$ are the K\"ahler moduli. The vector-multiplet prepotential does not receive string-loop corrections, and its $\alpha'$ expansion terminates.  The only non-perturbative corrections are due to Euclidean fundamental strings wrapping holomorphic curves, the so-called world-sheet instantons \cite{Dine:1986zy,Dine:1987bq,Candelas:1990rm}. Since we want to test the predictions of Section \ref{sec:IDBrealization}, let us first {\em   pretend} that the world-sheet instanton corrections are absent.  Under this assumption, the vector multiplet sector of the resulting EFT would be described by a prepotential precisely of the form \eqref{N=2prep}, with  
\be\label{IIAdictionary}
\begin{aligned}
&\kappa_{ijk}=D_i\cdot D_j\cdot D_k\,,\qquad
y_{ij}=y_{ji}=\frac12\kappa_{ijj}\quad \text{for $i\leq j$} \,,\\
&y_{0i}=y_{i0}=\frac{1}{24}\int_{D_i}c_2(Y)\,,\qquad
y_{00}=0\,,\qquad
\rho=\frac{\zeta(3)\,\chi(Y)}{(2\pi)^3}\,.
\end{aligned}
\ee
Here $\kappa_{ijk}$ are the triple intersection numbers of the four-cycles, $c_2(Y)$ is the second Chern class of $Y$, $\chi(Y)=2[h^{1,1}(Y)-h^{2,1}(Y)]$ is its Euler characteristic, and the constants $y_{IJ}$ are defined up to arbitrary integers which, as discussed below \eqref{ycond}, do not affect the physics. The integrality conditions \eqref{yCcond} of Section~\ref{sec:4dmodels} are then  satisfied.\footnote{The condition \eqref{yCconda} is obviously satisfied.  Taking a generic integral divisor $D=m^iD_i$, by the Hirzebruch–Riemann–Roch theorem the holomorphic Euler characteristic of the line bundle $\calo_Y(D)$ is  $\chi_Y(D)=\frac16{D^3}+\frac1{12}\int_Dc_2(Y)=\frac16\kappa_{ijk}m^im^jm^k+2y_{0i}m^i$. The condition \eqref{yCcondc} therefore follows from $\chi_Y(D)\in\mathbb{Z}$. Applying the Riemann-Roch theorem to $\chi_Y(D_i-D_j)-\chi_Y(D_i)+\chi_Y(D_j)$ one also deduces that $\kappa_{ijj}-\kappa_{iij}\in 2\mathbb{Z}$. Therefore $y_{ij}m^j=\frac{1}{2}\sum_{j}\kappa_{ijj}m^j\ ({\rm mod\ 1})=\frac{1}{2}\kappa_{ijk}m^jm^k\ ({\rm mod\ 1})$, and \eqref{yCcondb} is satisfied as well.} The gauged integral axion shifts discussed in Section~\ref{sec:noninv} correspond to the $B$-field shifts $B\rightarrow B+m^i\omega_i$, and the integral symplectic matrices \eqref{pertsympl0} are the standard large-volume monodromy matrices of \cite{Candelas:1990rm,Hosono:1993qy}.

We now identify the various cones introduced in the previous sections with their geometric counterparts characterizing the compactification space. Useful references discussing these conical structures in a closely related context are \cite{Alim:2021vhs,Gendler:2022ztv}. 
The saxions $s^i=\Im(X^i/X^0)$ can be identified with the K\"ahler moduli of $Y$, which identify 
the K\"ahler form
\be 
J=s^i\omega_i\,.
\ee
We can match our general notation by identifying the saxionic vector ${\bm s} \in V_{\mathbb{R}}$ with the cohomology class $[J]\in H^2(Y,\mathbb{R})$, therefore identifying the abstract vector space $V_{\mathbb{R}}$ with $H^2(Y,\mathbb{R})$, and the saxionic cone $\Delta$   with the  {\em K\"ahler cone} of $Y$. Furthermore, $V^*_{\mathbb{Z}}$ can be identified with the torsion free part of $ H_2(Y,\mathbb{Z})$, and  the set \eqref{calcI} of BPS instanton charges can  be identified with the integral Mori cone generated by effective curve classes of $Y$:
\be\label{curvecone} 
\calc_{{\rm I}}={\rm Eff}_1(Y)_{\mathbb{Z}}\subset H_2(Y,\mathbb{Z})\,.
\ee
In particular, any ${\bf q}\in \calc_{{\rm I}}$ identifies a homology class $[C]\in {\rm Eff}_1(Y)_{\mathbb{Z}}$ such that 
\be
\int_{C}J=\langle{\bf q},{\bm s}\rangle >0\,. 
\ee
More explicitly, the components of ${\bf q}\in \calc_{{\rm I}}$ are given by $q_i=C\cdot D_i$. Equivalently, $[C]=q_i\Sigma^i$, where  $\Sigma^i$ give a basis of  homology classes of two-cycles such that $D_i\cdot \Sigma^j=\delta_i^j$. 

Another important cone is the {\em effective} cone, which is generated by effective divisors, and will be denoted as follows: 
\be\label{effcone} 
\cale_\mathbb{Z}\equiv {\rm Eff}^1(Y)_{\mathbb{Z}}\subset H_4(Y,\mathbb{Z})\,.
\ee
By Poincar\'e duality $H_4(Y,\mathbb{Z})\simeq H^2(Y,\mathbb{Z})$, we can regard $\cale_\mathbb{Z}$ as a subset of the lattice $V_\mathbb{Z}$. By wrapping NS5-branes on effective divisors one gets BPS strings in four dimensions. Therefore, one can interpret $\cale_\mathbb{Z}$ as a set of possible BPS string charges in four dimensions. 
 
In order to describe 
the  dual saxionic cone $\calp$, as defined by \eqref{dualsaxdom}, let us first introduce the basis of integrally quantized $(2,2)$ harmonic forms $\tilde\omega^i$ whose cohomology classes are Poincar\'e dual to the homology classes $\Sigma^i$ introduced above. 
By Poincar\'e duality we can make the identification $V^*_{\mathbb{R}}=H^4(Y,\mathbb{R})$ and the map 
\eqref{sellmap} is more explicitly given by
\be\label{CYmap} 
\mathscr{F}:\quad {\bm s}=J\in \Delta\quad \mapsto\quad {\bm\ell}=\ell_i\tilde\omega^{i}=\frac{3J\wedge J}{2\int_Y J\wedge J\wedge J}\in H^4(Y,\mathbb{R})\,,
\ee
where the identification between harmonic forms and cohomology classes is implicit. Now observe that any effective divisor $D\in\cale_\mathbb{Z}$ in a smooth Calabi-Yau has positive volume $\frac12\int_D J\wedge J>0$. This means that
\be 
 \int_D{\bm\ell}>0\,,\qquad \forall{\bm\ell}\in\calp\equiv\mathscr{F}(\Delta)\,.
\ee
In other words, $\calp$ lies in the (interior of)  the    cone dual to real span $\cale_\mathbb{R}$ of the effective cone:
\be\label{PsubMov} 
\calp\subset {\rm Mov}_{\mathbb{R}}= \cale^\vee_\mathbb{R}\,.
\ee
We could regard ${\rm Mov}_{\mathbb{R}}$ as the subcone of $H^4(Y,\mathbb{R})\simeq H_2(Y,\mathbb{R})$  generated by {\em movable} curves \cite{boucksom2013pseudoeff}, that is, non-rigid effective curves that sweep out a dense open subset of $Y$. Its discretization   ${\rm Mov}_{\mathbb{Z}}={\rm Mov}_{\mathbb{R}}\cap H_2(Y,\mathbb{Z})$, with the origin removed, can be regarded as a subset of $V^*_{\mathbb{Z}}$, and more precisely as a subcone of the Mori cone $\calc_{\rm I}={\rm Eff}_1(Y)_\mathbb{Z}$.

\subsection{Predictions of the IDB and the IWSP}
\label{sec:predIDB}

Recalling our general definition \eqref{CEFTI}, \eqref{PsubMov} implies  a chain of (not necessarily strict) inclusions 
\be\label{incCeft} 
 \calc^{\text{\tiny EFT}}_{\rm I}\subset {\rm Mov}_{\mathbb{Z}} \subset \calc_{\rm I}\,.
\ee
In other words, the EFT instanton charges  appearing in \eqref{DeltaF} correspond to world-sheet instantons wrapping {\em movable} curve classes.\footnote{We remark that this does not mean that the effective curve wrapped by these world-sheet instantons is necessarily movable. For instance, the instanton corrections computed for the quintic in \cite{Candelas:1990rm} are generated by world-sheet instantons wrapping isolated rational curves -- see for instance \cite{Katz:1992vx}. However, a finite positive multiple of each of these isolated curves is homologous to a movable curve.} We therefore conclude that, in these purely geometric type IIA compactifications, the IDB and the IWSP predict that an infinite tower of world-sheet instantons wrapping movable curve classes generate non-vanishing corrections of the form \eqref{DeltaF} to the original prepotential \eqref{N=2prep}. We emphasize that this  bottom-up prediction does not exclude additional non-perturbative corrections generated  by world-sheet instantons wrapping other effective, and possibly movable, curve classes, not contained in $\calc^{\text{\tiny EFT}}_{\rm I}$. 

In fact, the IDB and the IWSP can say something more about these additional world-sheet instanton corrections by considering possible extensions of the EFT outside the saxionic/K\"ahler cone $\Delta$. At the boundary of $\Delta$, either effective curves, or effective divisors, or the entire Calabi-Yau collapse to zero volume \cite{Witten:1996qb}. At such boundaries, the low-energy effective description based solely on the prepotential \eqref{N=2prep} breaks down. Indeed, world-sheet instantons and light wrapped D-branes become crucial for smoothing out these transitions, as well as for accessing non-geometric phases \cite{Aspinwall:1993nu,Witten:1993yc,Strominger:1995cz,Greene:1995hu}. So, the enlarged moduli space of these models is quite rich and combines different geometric and non-geometric phases.  Nevertheless, in order to pursue our ``gedanken experiment" on the IDB and the IWSP, we will, for the moment, continue to ignore these corrections, and focus on the so called {\em flop} transitions that relate different geometric phases represented by birationally equivalent Calabi-Yau three-folds.

More in detail, the boundary of $\Delta$ can contain some facets at which only curves shrink to zero volume. This can happen only if these curves are isolated $\mathbb{P}^1$'s (or, more generally, isolated chains of rational curves), identifying a given homology class $[C]\in {\rm Eff}_1(Y)_{\mathbb{Z}}$.  One can then `flop' $Y$ to a different, but birationally equivalent Calabi-Yau $Y'$, in which $[C']=-[C]$ is effective. Therefore the Mori cone changes under the flop. Recalling \eqref{curvecone}, this means that 
 $\calc_{\rm I}\neq \calc'_{\rm I}$. Note also that the K\"ahler/saxionic cones $\Delta$ and $\Delta'$ related by a flop transition can be glued along the common facet, at which $\int_CJ=0$ and $\int_{C'}J'=0$, respectively.\footnote{ In passing through the common facet of $\Delta$ and $\Delta'$, the Calabi-Yau data, and therefore the EFT data \eqref{IIAdictionary}, change as follows:
\be\label{intjump} 
\kappa'_{ijk}=\kappa_{ijk}-n_{\bf q}\,q_iq_j q_k\quad,\quad y'_{0i}=y_{0i}+\frac{1}{12}n_{\bf q}\,q_i\,,
\ee
where $q_i$  are the components of the instanton charge vector 
 ${\bf q}\in \calc_{{\rm I}}$ identified by the decomposition  $[C]=q_i\Sigma^i$, and $n_{\bf q}$ is the number of curves in the class $[C]$ which shrink at the facet. If also multiples $k[C]$ contain such curves, $n_{\bf q}$ is replaced by $\sum_k k^3n_{k{\bf q}}$ in the first formula and by $\sum_k k\,n_{k{\bf q}}$ in the second. }

 We also expect that the dual saxionic cone changes, $\calp\neq\calp'$, and therefore  $\calc^{\text{\tiny EFT}\prime}_{\rm I}\neq \calc^{\text{\tiny EFT}}_{\rm I}$. On the other hand, the effective cone \eqref{effcone} is invariant  under the flop,  $\cale_\mathbb{Z}= \cale'_\mathbb{Z}$, which induces  a canonical identification of  divisors in $Y$ with divisors in $Y'$. This property also extends to the dual cone of movable curve classes, ${\rm Mov}_{\mathbb{Z}}={\rm Mov}'_{\mathbb{Z}}$.

Of course, these conclusions can be extended to sequences of flop transitions. Let us introduce an index to label all the Calabi-Yau's $Y_a$ obtained in this way. One can then identify the {\em extended} K\"ahler/saxionic  cone 
\be 
\Delta_{\rm ext}\equiv\bigcup_{a}\Delta_a\,.
\ee
Correspondingly, the union of the dual saxionic cones $\calp_a\equiv\mathscr{F}_a(\Delta_a)$ defines the  extended dual saxionic cone
\be 
\calp_{\rm ext}\equiv\bigcup_{a}\calp_a\,.
\ee
Notice that, applying \eqref{PsubMov} to each $\calp_a$ and recalling that ${\rm Mov}_{\mathbb{Z}}$, and therefore ${\rm Mov}_{\mathbb{R}}$, does not change under flops, we can conclude that $\calp_{\rm ext}\subset {\rm Mov}_{\mathbb{R}}$. In fact, in  \cite{Alim:2021vhs} it was argued, in the strictly related context of M-theory compactifications to five dimensions, that the closure of $\calp_{\rm ext}$ actually {\em coincides} with ${\rm Mov}_{\mathbb{R}}$, that is
\be 
\overline\calp_{\rm ext}={\rm Mov}_{\mathbb{R}}\,.
\ee
Recalling again \eqref{CEFTI} and \eqref{extCI}, we therefore arrive at the following key result:
\be\label{calcmov} 
\calc^{\text{\tiny EFT}}_{{\rm I},{\rm ext}}\equiv \bigcup_{a}\calc^{\text{\tiny EFT}}_{{\rm I},a}={\rm Mov}_{\mathbb{Z}}\,.
\ee
That is, the full set of EFT instanton charges are in one-to-one correspondence with movable curve classes of the Calabi-Yau. From now on, to improve notation, we will use ${\rm Mov}_{\mathbb{Z}}$ instead of $\calc^{\text{\tiny EFT}}_{{\rm I},{\rm ext}}$, and we will sometimes write ${\bf q}\in {\rm Mov}_{\mathbb{Z}}$ to denote a movable curve class $[C]=q_i\Sigma^i$.  

So, ignoring what happens at the walls separating the different K\"ahler/saxionic cones $\Delta_a$, we can now draw our  important bottom-up predictions of IDB and the IWSP. Namely, summing up the contributions \eqref{DeltaF} of each geometric phase, we conclude that
\begin{tcolorbox}
\predtitle{pred:charges}
\smallskip 
For each primitive charge vector ${\bf q}\in {\rm Mov}_{\mathbb{Z}}$, corresponding to a movable curve class $[C]=q_i\Sigma^i$,  there should exist infinitely many world-sheet instantons wrapping positive multiples of ${\bf q}$ and contributing to \be\label{DeltaFmov}
\Delta \calf_{\text{\tiny IWSP}}=(X^0)^2\sum_{{\bf q}\in  {\rm Mov}_{\mathbb{Z}}} c_{\bf q}\, \exp\left(2\pi\ii \langle{\bf q}, {\bm t}\rangle \right)\,,
\ee
with ${\bm t}=\{t^i\equiv X^i/X^0\}$. More precisely, for any primitive ${\bf q}\in  {\rm Mov}_{\mathbb{Z}}$, there should exist infinitely many multiples $n{\bf q}\in {\rm Mov}_{\mathbb{Z}}$, $n\geq 1$, such that  $c_{n{\bf q}}\neq 0$. 
\end{tcolorbox}

Notice the strict analogy with the geometric tower/sublattice weak gravity conjecture 
for holomorphic curves formulated in \cite{Alim:2021vhs}. Indeed, \eqref{DeltaFmov} 
could be uplifted to an M-theory statement about the presence of infinite towers of 
single-particle states corresponding to M2-branes wrapping holomorphic curves, 
providing a tower/sublattice-like BPS generalization of the observation that the IDB implies the weak gravity 
conjecture in one higher dimension \cite{Maldacena:2026jqd}.     

Our second important bottom-up prediction follows immediately by imposing  
\eqref{posCEFT0} (or equivalently \eqref{posCEFT}) to any subset 
$\calc^{\text{\tiny EFT}}_{{\rm I},a}$ appearing in \eqref{calcmov}. This translates in the following more geometric prediction: 
\begin{tcolorbox}
\predtitle{pred:cone}
\smallskip 
The  enlarged moduli space $\widetilde\calm$ must be contained in the field space region delimited by the bounds 
\be\label{posCEFT01}  
\begin{aligned}
&\langle{\bf q},\Im{\bm t}\rangle\equiv \int_C \Im{\bm t}\equiv q_i \Im t^i\geq 0\,,  \qquad \forall [C]=q_i\Sigma^i\in {\rm Mov}_\mathbb{Z}\,,\\
 &\Leftrightarrow\quad \Im{\bm t}\in \overline{\cale}\,,
\end{aligned}
\ee
for any ${\bm t}$ in the fundamental domain selected by the perturbative criterion. 
\end{tcolorbox}

As already remarked,  ${\rm Mov}_\mathbb{Z}$ is contained in the Mori cone of  any Calabi-Yau $Y_a$. So \eqref{posCEFT01} can be independently stated starting from any of the birationally equivalent Calabi-Yau's, without referring to the others. 
It is also clear that, on the other hand, $\langle{\bf q},\Im{\bm t}\rangle\geq 0$ cannot hold for {\em every} effective curve class $[C]$ within each Calabi-Yau. Indeed, across the facet separating two K\"ahler/saxionic cones of  $\Delta_{\rm ext}$ there is a  flopping curve class  $[C]$  that changes from effective to anti-effective or vice versa, so that the corresponding  $\langle{\bf q},\Im{\bm t}\rangle$ changes sign.  

The second line of \eqref{posCEFT01}, in which $\overline{\cale}$ denotes the closure of $\cale_\mathbb{R}$, follows from the identity ${\rm Mov}_{\mathbb{R}}=\cale^\vee_\mathbb{R}$ \cite{boucksom2013pseudoeff}, see \eqref{PsubMov}. Notice that, in general the extended K\"ahler/saxionic cone is contained in the real span of the effective cone:
\be 
\Delta_{\rm ext}\subset \cale_\mathbb{R} \,.
\ee 
Therefore \eqref{posCEFT01} asserts that, even if non-perturbative quantum corrections and analytic continuation may allow the saxionic vector  ${\bm s}\equiv \Im{\bm t}$ to exit the initial extended saxionic domain $\Delta_{\rm ext}$, it should nevertheless remain inside $\overline{\cale}$.  

It is interesting to observe that \Pred{cone} resembles very closely a conjecture 
proposed in \cite{Aspinwall:1993xz} --- see also \cite{Aspinwall:1994zu} for related 
discussions --- about the existence of minimal volumes in the quantum-corrected 
Calabi--Yau moduli space. The proposal of \cite{Aspinwall:1993xz} is illustrated in 
Figure~6 of that paper and has been revisited from the M-theory viewpoint in 
\cite{Witten:1996qb}. In our language, the argument of \cite{Witten:1996qb} implies 
that, up to corrections of order one in string units, the geometric phases occupy the 
extended K\"ahler cone $\Delta_{\rm ext}$, while the non-geometric phases --- the 
Landau--Ginzburg, orbifold and hybrid phases --- are confined to small regions along 
the boundaries of $\Delta_{\rm ext}$. Figure~6 of \cite{Aspinwall:1993xz} suggests 
the even stronger statement that all these phases lie inside $\Delta_{\rm ext}$. 
\Pred{cone} is less restrictive on this point, since it only requires them to lie 
inside the larger cone $\overline{\mathcal{E}}$. The two statements coincide when 
$\overline{\mathcal{E}} = \overline{\Delta}_{\rm ext}$, which happens precisely when 
none of the birationally equivalent Calabi--Yau threefolds providing the geometric 
phases admits shrinkable effective divisors \cite{kawamata1988crepant,wilson1992kahler} --- see 
also \cite{Brodie:2021nit} for a concise account of these properties. Otherwise, the 
inclusion $\overline{\Delta}_{\rm ext} \subset \overline{\mathcal{E}}$ is strict. In 
these cases, collapsing the shrinkable divisors gives access to orbifold or hybrid 
phases, which are therefore the ones potentially lying outside 
$\overline{\Delta}_{\rm ext}$, though still inside $\overline{\mathcal{E}}$.  A concrete model in which this happens will be  discussed in Section~\ref{sec:two-moduli-examples}.

\section{Testing the predictions} \label{sec:explCYtests}

Let us now test the above predictions, starting with a given Calabi-Yau $Y$ among the birationally equivalent ones considered above. The  world-sheet instanton correction to the prepotential \eqref{N=2prep}, with couplings \eqref{IIAdictionary}, can be written as  
\cite{Gopakumar:1998ii,Gopakumar:1998jq}
\be\label{GVexp}
\Delta\calf_{\rm ws}=-\frac{(X^0)^2}{(2\pi\ii)^3}\sum_{{\bf q}\in\calc_{\rm I}} n_{\bf q}\,{\rm Li}_3\big(e^{2\pi\ii\langle{\bf q},{\bm t}\rangle}\big)
\,,
\ee
where again $t^i\equiv X^i/X^0$ and the integers $n_{\bf q}$ are the so-called  genus-zero Gopakumar--Vafa (GV) invariants. We recall that the trilogarithm ${\rm Li}_3(x)\equiv \sum_{k\geq1}x^k/k^3$ accounts for the multiple wrappings of the world-sheet instantons and that, according to \eqref{curvecone}, the charge vectors ${\bf q}\in\calc_{\rm I}$ are in one-to-one correspondence with the effective curve classes $[C]=q_i\Sigma^i$ in $Y$.  

The contribution to \eqref{GVexp} coming from movable world-sheet instantons   corresponds precisely to the correction $\Delta \calf_{\text{\tiny IWSP}}$ as in \eqref{DeltaF},
with
\be\label{cq-GV}
c_{\bf q}=-\frac{1}{(2\pi\ii)^3}\sum_{k|{\bf q}}\frac{n_{{\bf q}/k}}{k^3}\,,\qquad {\bf q}\in   {\rm Mov}_{\mathbb{Z}}\,,
\ee
where  the sum over $k|{\bf q}$ runs over the positive integers $k$ such that ${\bf q}/k$ is an integral movable class. Thus, the realization of Predictions 1 and 2 in Section \ref{sec:predIDB}  directly depends on how many movable curve classes have non-vanishing GV invariants $n_{\bf q}$.  Luckily, precisely this question has already been addressed in \cite{Alim:2021vhs,Gendler:2022ztv} in the strictly related context. These papers investigated large families of Calabi-Yau spaces and found that, in all cases considered, the GV invariants associated with movable curve classes are {\em never} vanishing. Note that, because of the multi-coverings in \eqref{cq-GV} and of the integrality of the GV invariants, \Pred{charges} as stated would hold even if  every movable ray  contains just one class with non-vanishing GV invariant. The existence of infinitely many such classes is a stronger statement.

These results strongly suggest that \Pred{charges} is in fact realized in the following stronger form:

\begin{tcolorbox}
\refpredtitle{refpred:charges}
\smallskip 
For any primitive curve class ${\bf q}\in  {\rm Mov}_{\mathbb{Z}}$, there exist infinitely many movable curve classes $k{\bf q}\in {\rm Mov}_{\mathbb{Z}}$, $k\geq 1$, with non-vanishing GV invariants,  $n_{k{\bf q}}\neq 0$. 
\end{tcolorbox}

Notice that this statement implies  that, for any ${\bf q}\in {\rm Mov}_{\mathbb{Z}}$, the subseries  
\be\label{subseries} 
\sum_{k\geq 1} n_{k{\bf q}}e^{2\pi\ii k\langle{\bf q},{\bm t}\rangle }\,,
\ee
contained in \eqref{GVexp} has an infinite number of non-vanishing integral coefficients. As a power series in  $\xi_{\bf q}=e^{2\pi\ii \langle{\bf q},{\bm t}\rangle }$, its radius of convergence $R$ is at most one, $R\leq 1$, as for the trilogarithms
appearing in \eqref{GVexp}. If \eqref{subseries} had exactly $R=1$, then the P\'olya--Carlson theorem would imply 
that it cannot be analytically continued beyond 
$|\xi_{\bf q}|=1$, unless in the non-generic 
case in which it is a rational function.  Barring cancellations, this would imply the realization of  \Pred{cone}.

However, as the following explicit examples show, in general it is not true that $R=1$ and, to our knowledge, for $R<1$ there is no statement analogous to the P\'olya--Carlson theorem. Therefore  \Pred{cone} is generically independent from \RefPred{charges}, and requires independent tests. Interestingly, we will see that in some simple cases the reverse can be true, in the sense that \Pred{cone} may imply \RefPred{charges}.

In the rest of this section we will discuss the validity of \Pred{cone} for a sample of concrete Calabi--Yau models with $n\leq 2$, which will also provide a more explicit illustration of the validity of \RefPred{charges}. While certainly non-exhaustive, our results will provide a non-trivial check of \Pred{cone}, which also highlights its refined nature compared to the proposal in \cite{Aspinwall:1993xz}. Of course, a more general verification of \Pred{charges} (or \RefPred{charges}) and \Pred{cone} would be desirable, but is beyond the scope of the present paper.

\subsection{One-modulus examples}
\label{sec:one-modulus-examples}

Let us consider the case $h^{1,1}(Y)=1$. We have just two homogeneous coordinates $X^I=(X^0,X^1)$, and a single special coordinate  
\be 
t=a+\ii s=\frac{X^1}{X^0}\,,
\ee 
with $a\simeq a+1$ and $s$ denoting the classical volume of a holomorphic curve identifying a generator $\Sigma$ of  $H_2(Y,\mathbb{Z})$. The saxionic cone is simply given by $\Delta=\mathbb{R}_{>0}$. Let $D$ be the dual divisor, such that $\Sigma\cdot D=1$. The prepotential \eqref{N=2prep} is determined by \eqref{IIAdictionary} 
with $\kappa_{111}=\kappa\equiv D^3>0$.
Therefore, applying \eqref{Palpha}, \eqref{rho0K} and \eqref{dualsax}, we get  $P(s)=\frac16\kappa s^3$ and $\ell=\frac{3}{2s}$, so that the dual saxionic cone \eqref{dualsaxdom} is just   $\calp=\mathbb{R}_{>0}$. 

 The sets of charges  \eqref{WHsubsector}, \eqref{calcI} and \eqref{CEFTI} reduce to
\be\label{one-modulus-cones}
\calc_{\text{\tiny WH}}=\mathbb{Z}_{>0}\,,\qquad \calc_{\rm I}=\calc_{\rm I}^{\text{\tiny EFT}}=\mathbb{Z}_{>0}\,.
\ee
Consequently, the operators \eqref{caloq} appearing in \eqref{DeltaF} can be written as $\calo_q=e^{2\pi\ii q\,t}=\xi^q$, $q\geq 1$, with
\be\label{one-modulus-operators}
\xi\equiv e^{2\pi\ii \,t}=\exp\left({2\pi\ii \,\frac{X^1}{X^0}}\right)\,.
\ee
Notice that in the present cases there is no distinction between $\calc_{\rm I}$ and $\calc_{\rm I}^{\text{\tiny EFT}}$, namely between the Mori cone and the movable cone. 
Every holomorphic curve $C$ determines a movable curve class $[C]=q\Sigma\in H_2(Y,\mathbb{Z})$ identified  by a single charge  $q\in \calc_{\rm I}^{\text{\tiny EFT}}\simeq {\rm Mov}_{\mathbb{Z}}=\mathbb{Z}_{>0}$.   This is a statement about curve classes: the curves wrapped by world-sheet instantons can still be isolated, as emphasized in Section~\ref{sec:predIDB}. 

The two predictions of Section \ref{sec:predIDB} reduce to the following statements. First, according to \Pred{charges}, the prepotential \eqref{N=2prep} must receive an infinite tower of world-sheet instanton  corrections
\be\label{DeltaFmovex1}
\Delta \calf_{\text{\tiny IWSP}}=(X^0)^2\sum_{q\geq 1} c_q\, \exp\left(2\pi\ii q\, t\right)=(X^0)^2\sum_{q\geq 1} c_q\, \xi^q\,,
\ee
with  $c_q\neq0$ for infinitely many charges $q\geq1$. Since $\calc_{\rm I}=\calc_{\rm I}^{\text{\tiny EFT}}$, \eqref{DeltaFmovex1}
 incorporates all possible world-sheet instanton corrections to the prepotential. 
Second, according to \Pred{cone}, the enlarged moduli space $\widetilde\calm$ must be  represented by a fundamental domain in the complex $\xi$ or $t$ planes  which is completely contained  in the region 
\be\label{IDBex1} 
|\xi|\leq 1\quad \Leftrightarrow\quad \Im t\geq 0\,,
\ee 
respectively.
The compactification of this fundamental domain must include the infinite distance  point $\xi=0$, that is $\Im t=\infty$, around which \eqref{DeltaFmovex1} can be regarded as a power series.  

In fact, the condition \eqref{IDBex1} implies  \RefPred{charges}, once one rewrites  \eqref{DeltaFmovex1} in terms of genus-zero GV invariants $n_q$,  as in \eqref{GVexp},
\be\label{GVexpex1}
\Delta\calf_{\rm ws}=-\frac{(X^0)^2}{(2\pi\ii)^3}\sum_{q\geq 1} n_q\,{\rm Li}_3\left(\xi^q\right)
\,.
\ee
 Indeed, the trilogarithm ${\rm Li}_3(x)=\sum_{k\geq 1} x^k/k^3$ can be extended beyond $|x|=1$ to a multi-branched holomorphic function, with branch points $x=1,\infty$. Therefore, in order for \eqref{GVexpex1} to define a function that cannot be analytically continued past $|\xi|=1$, infinitely many GV invariants $n_q$, with $q\geq 1$, must necessarily be non-vanishing, therefore realizing  \RefPred{charges}. So, taking \eqref{GVexp} into account, in the one-modulus case both \mbox{\RefPred{charges}} and \mbox{\Pred{cone}} reduce to  \eqref{IDBex1} in the fundamental domain. Note that, in these models, the minimal volume conjecture of \cite{Aspinwall:1993xz} would correspond to a stronger version of \eqref{IDBex1}, namely $\Im t \geq s_{\rm min}$ for some $s_{\rm min}>0$.

After these preliminary remarks, we proceed by considering the seven concrete examples listed in Table~\ref{table:one-modulus-bounds}: the quintic, three hypersurfaces in weighted projective spaces, and three complete intersections in weighted projective spaces, defined by two equations. These are the seven one-modulus examples for which the differential equation \eqref{one-modulus-period-equation} introduced below has distinct exponents $\nu_j$ \cite{Almkvist:2005qoo}; one of the remaining cases is discussed at the end of Appendix~\ref{app2:one-modulus}.
The genus-zero GV invariants $n_q$ are strictly positive for every $q\geq 1$ for which they have been computed \cite{Candelas:1990rm,Font:1992uk,Klemm:1992tx,Libgober:1993hq,Klemm:1993jj,Almkvist:2005qoo}; for instance, $n_1=2875$, $7884$, $29504$, $231200$, $1944$, $15552$, $678816$, \ldots for the seven models, in the order of Table~\ref{table:one-modulus-bounds}. This is in agreement with \RefPred{charges}, though by itself it is certainly not sufficient to prove it. In the following we focus on the bound \eqref{IDBex1}.

In order to test \eqref{IDBex1}, we need the exact quantum-corrected value of the special coordinate $t$ -- or equivalently of $\xi$ as defined in \eqref{one-modulus-operators} -- on the whole enlarged moduli space. We compute it by mirror symmetry, following \cite{Candelas:1990rm,Font:1992uk,Klemm:1992tx,Libgober:1993hq,Klemm:1993jj, Berglund:1993ax, Hosono:1993qy}: the instanton corrections are encoded in the periods of the mirror Calabi--Yau, which obey a linear differential equation, the Picard--Fuchs equation. Since $h^{1,1}(Y)=1$, the mirror has a single complex-structure modulus $z$, which can be chosen to parametrize $\mathbb{P}^1$.  Therefore the compactification of our enlarged moduli space $\widetilde\calm$ can be identified with $\mathbb{P}^1$. There are however three special points, and we normalize $z$ so that they correspond to $z=0,1,\infty$. More precisely, we choose $z$ so that $z=0$ corresponds to the infinite-volume limit $\Im t=\infty$ (or $\xi=0$), $z=1$ represents a  conifold singularity (in the mirror Calabi-Yau), which we will call the mirror conifold point, and $z=\infty$ is also loosely referred as Landau-Ginzburg (LG) point. In particular, $z$ becomes proportional to $\xi=\exp(2\pi \ii t)$ in the limit $z\rightarrow 0$, so that the integral axion shift $t\rightarrow t+1$ corresponds to encircling anticlockwise the origin $z=0$, $z\rightarrow e^{2\pi\ii}z$. 

The key point is   that the elements of the fully quantum corrected  symplectic vector $(X^0,X^1,\calf_0,\calf_1)$ can be identified, up to a common overall factor, with linear combinations of the periods of the holomorphic $(3,0)$-form of the mirror Calabi-Yau space. One can show that these periods must satisfy the following Picard--Fuchs equation \cite{Morrison:1991cd,Klemm:1992tx,Klemm:1993jj,Greene:2000ci}, 
\be\label{one-modulus-period-equation}
\left[\theta^4-z\prod_{j=1}^4(\theta+\nu_j)\right]\varpi(z)=0\,,
\qquad \theta\equiv z\frac{\d}{\d z}\,.
\ee
The four rational numbers $0<\nu_1<\nu_2<\nu_3<\nu_4<1$ are listed in Table~\ref{table:one-modulus-bounds}. For a complete intersection $Y_{d_1,\ldots,d_r}$ of degrees $d_a$ in a weighted projective space with weights $w_b$, they are the fractions $j/d_a$, $0<j<d_a$, which are not cancelled by the fractions $j/w_b$. In particular, $\nu_1=1/d_{\max}$, with $d_{\max}$ the largest degree. 

By integrating \eqref{one-modulus-period-equation} one can obtain a basis of periods. Let $\varpi_0$ be the solution of \eqref{one-modulus-period-equation} that is regular at $z=0$ and normalized so that $\varpi_0(0)=1$. This admits the following series representation \cite{Klemm:1993jj,Hosono:1994ax}: 
\be\label{one-modulus-varpi0}
\varpi_0(z)=\sum_{n\geq0}\frac{\prod_a(d_an)!}{\prod_b(w_bn)!}\left(\frac z\mu\right)^n\,,\qquad
\mu=\frac{\prod_ad_a^{d_a}}{\prod_bw_b^{w_b}}\,.
\ee
Let us now consider  a second solution  $\varpi_1$   of \eqref{one-modulus-period-equation} which goes like $ \frac{1}{2\pi\ii}\varpi_0\log z$ for $z\rightarrow 0$. This can be written as  
\be\label{varpi1} 
\varpi_1=\frac{1}{2\pi\ii}\varpi_0\log z+\frac{B(z)}{2\pi\ii}\,,\qquad B(0)=0\,,
\ee 
for a certain $B(z)$ that is regular in a neighborhood of $z=0$. By imposing \eqref{one-modulus-period-equation} on \eqref{varpi1}, one gets an equation that can be solved by expressing $B(z)$ as a series around $z=0$ analogous to \eqref{one-modulus-varpi0}.

The form \eqref{varpi1} is fixed by requiring that $\varpi_1\rightarrow \varpi_1+\varpi_0$ under $z\rightarrow e^{2\pi\ii}z$. This property allows us to identify the homogeneous coordinates $(X^0,X^1)$, appearing in the prepotential, with the periods $( \varpi_0,\varpi_1+c\varpi_0)$, for some constant $c$. 
 One can show that  $c=\frac\ii{2\pi}\log\mu$,  where $\mu$ is the constant introduced in \eqref{one-modulus-varpi0}. Indeed, in terms of the standard coordinate $z/\mu$ the mirror map has no additive constant, and the factor $\mu$ only reflects our normalization of $z$, in which the conifold singularity is at $z=1$.  The exact values of $t$ and $\xi$, as functions of $z$,  are therefore given by \cite{Klemm:1993jj,Hosono:1994ax,Font:1992uk}:
\be\label{one-modulus-coordinate}
t(z)=\frac{\varpi_1(z)}{\varpi_0(z)}+\frac\ii{2\pi}\log\mu\,,\qquad
\xi(z)=\frac{z}{\mu}
\exp\left(\frac{B(z)}{\varpi_0(z)}\right)\,.
\ee
In particular,  for $z\rightarrow 0$ one has $\xi=\exp(2\pi\ii t)\simeq z/\mu$.

\begin{table}[tbp]
\centering
\footnotesize
\renewcommand{\arraystretch}{1.5}
\setlength{\tabcolsep}{4.5pt}
\begin{tabular}{@{}lcccccccc@{}}
\toprule
$Y$ & AESZ & $(\nu_1,\nu_2,\nu_3,\nu_4)$ & $\kappa$ & $\int_Dc_2$ & $\chi$ & $s_{\rm min}=\frac12\cot\frac{\pi}{d_{\max}}$ & $s_\rho$ & $s_c$ \\
\midrule
$Y_5\subset\mathbb{P}_{1^5}$
& 1 & $\tfrac15,\tfrac25,\tfrac35,\tfrac45$ & $5$ & $50$ & $-200$
& $\tfrac12\sqrt{1+\tfrac{2}{\sqrt5}}\simeq0.6882$ & $0.835$ & $1.208$ \\
$Y_6\subset\mathbb{P}_{1^4,2}$
& 8 & $\tfrac16,\tfrac13,\tfrac23,\tfrac56$ & $3$ & $42$ & $-204$
& $\tfrac{\sqrt3}{2}\simeq0.8660$ & $0.996$ & $1.421$ \\
$Y_8\subset\mathbb{P}_{1^4,4}$
& 7 & $\tfrac18,\tfrac38,\tfrac58,\tfrac78$ & $2$ & $44$ & $-296$
& $\tfrac{1+\sqrt2}{2}\simeq1.2071$ & $1.291$ & $1.695$ \\
$Y_{10}\subset\mathbb{P}_{1^3,2,5}$
& 2 & $\tfrac1{10},\tfrac3{10},\tfrac7{10},\tfrac9{10}$ & $1$ & $34$ & $-288$
& $\tfrac12\sqrt{5+2\sqrt5}\simeq1.5388$ & $1.612$ & $2.099$ \\
$Y_{3,4}\subset\mathbb{P}_{1^5,2}$
& 11 & $\tfrac14,\tfrac13,\tfrac23,\tfrac34$ & $6$ & $48$ & $-156$
& $\tfrac12$ & $0.723$ & $1.115$ \\
$Y_{4,6}\subset\mathbb{P}_{1^3,2,2,3}$
& 12 & $\tfrac16,\tfrac14,\tfrac34,\tfrac56$ & $2$ & $32$ & $-156$
& $\tfrac{\sqrt3}{2}\simeq0.8660$ & $1.043$ & $1.563$ \\
$Y_{2,12}\subset\mathbb{P}_{1^4,4,6}$
& 9 & $\tfrac1{12},\tfrac5{12},\tfrac7{12},\tfrac{11}{12}$ & $1$ & $46$ & $-484$
& $\tfrac{2+\sqrt3}{2}\simeq1.8660$ & $1.916$ & $2.302$ \\
$Y_{2,2,2,2}\subset\mathbb{P}_{1^8}$
& 3 & $\tfrac12,\tfrac12,\tfrac12,\tfrac12$ & $16$ & $64$ & $-128$
& $0^{\,+}$ & $0.488$ & $0.807$ \\
\bottomrule
\end{tabular}
\caption{The seven one-modulus examples. $Y_{d_1,\ldots,d_r}$ denotes the common zero locus of equations of degrees $d_1,\ldots,d_r$ in the indicated weighted projective space, where $1^k$ denotes $k$ weights equal to one; AESZ is the number of the corresponding differential equation \eqref{one-modulus-period-equation} in the list of \cite{Almkvist:2005qoo}. The integers $\kappa=D^3$, $\int_Dc_2(Y)$ and $\chi(Y)$ fix the perturbative prepotential through \eqref{IIAdictionary}. The exact lower bound $s_{\rm min}$ of \eqref{one-modulus-sharp-bound} holds on the entire domain $\cald$; $s_\rho$ is the boundary of the saxion domain of the perturbative EFT, see \eqref{one-modulus-scales}; $s_c$ is the value of the saxion at the conifold singularity, computed numerically.}
\label{table:one-modulus-bounds}
\end{table}
 
By plugging \eqref{one-modulus-varpi0} and the analogous series for $B(z)$ into \eqref{one-modulus-coordinate}, one gets $t(z)$ and $\xi(z)$ near $z=0$. In order to analytically continue them away from this neighborhood, we must take into account the ambiguity introduced by the conifold monodromy: going around $z=1$ changes the periods by an integral symplectic transformation which is not an axion shift, and after it $t$ is no longer the special coordinate of the large-volume type IIA description. This issue is easily solved by introducing a branch cut from $z=1$ to $z=\infty$ along the real axis, and analytically continuing $t(z)$ and $\xi(z)$ to the resulting domain
\be\label{one-modulus-domain}
\cald=\mathbb{C}\setminus [1,\infty)\,.
\ee
The following results concern this branch of $t(z)$ -- and, therefore, of $\xi(z)=\exp[2\pi\ii t(z)]$ --  as prescribed in Section~\ref{sec:IDBrealization}. This is the sense in which we test \eqref{IDBex1}.

\begin{figure}[h!]
\centering
\includegraphics[width=\textwidth]{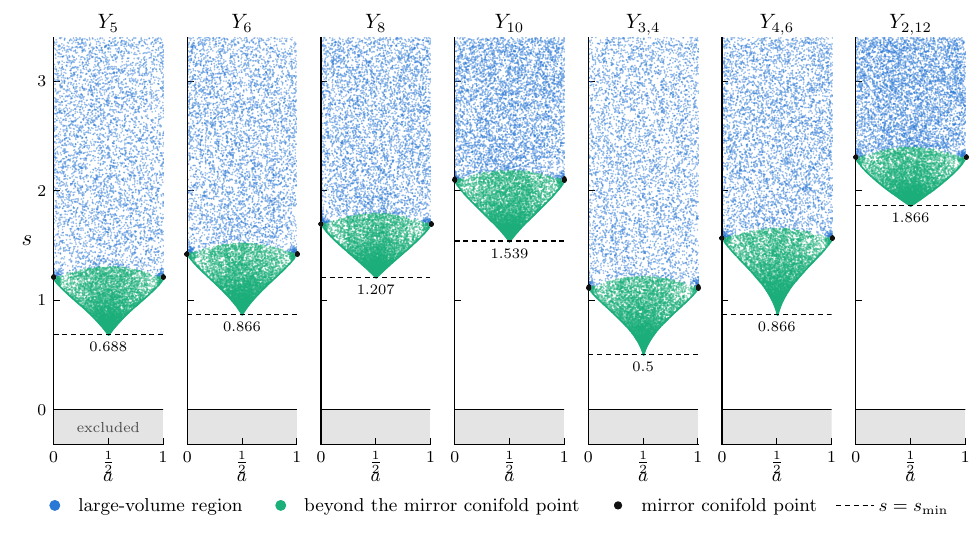}
\caption{The first seven one-modulus models of Table~\ref{table:one-modulus-bounds}:  the allowed points in the plane of $t=a+\ii s$, with the axion $a$ taken in the interval $[0,1]$. Each dot is a point of the domain $\cald$. Blue dots come from the large-volume region $|z|<1$ (all points are in the geometric phase), green dots from the region $|z|>1$ (which contains the non-geometric phase) beyond the mirror conifold point , and the black dots are the mirror conifold point itself, at $a=0\simeq1$ and $s=s_c$. The dashed lines are the exact values $s_{\rm min}=\frac12\cot(\pi/d_{\max})$, which are indicated below them. The gray region $s<0$ is excluded by \Pred{cone}.}
\label{fig:one-modulus-points}
\end{figure}

Various properties of $t(z)$ on $\cald$ can be studied analytically  and,  as discussed in Appendix~\ref{app:cut}, in   this way one can prove that the bound \eqref{IDBex1} is indeed satisfied by all the one-modulus models considered in this paper. However, the most direct and visually clear approach is to test \eqref{IDBex1} by plotting $t(z)$ evaluated numerically on a large number of points of $\cald$. We relegate the details to Appendix~\ref{app2:one-modulus}: for each model we have computed $t(z)$ on $21{,}500$ points of $\cald$, distributed uniformly in $\log|z|$ and in the phase of $z$, up to the radius $|z|=10^{6/(\nu_2-\nu_1)}\geq 10^{18}$. These numerical results agree with the analytical ones to better than $10^{-11}$, and the corresponding plots are shown in Figure~\ref{fig:one-modulus-points}. In all seven models the image of $\cald$ in the $t$-plane is bounded below by the images of the two sides of the branch cut, which run from the two images of the mirror conifold point $z=1$ down to the image of the Landau--Ginzburg point $z=\infty$, where they meet.

The minimum of the saxion thus coincides with the Landau--Ginzburg point $z=\infty$.  
As discussed in Appendix~\ref{app:cut} (see also \cite{KrattenthalerRivoal2012}), the corresponding special coordinate value $t_\infty$ can be computed exactly:
\be\label{one-modulus-endpoint}
t_\infty=\frac12+\frac{\ii}{2}\cot\left(\frac{\pi}{d_{\max}}\right)\,.
\ee
 The numerical results are consistent with this value: at all the points of the samples $\Im t>\Im t_\infty$, and the smallest values, found at the largest $|z|$, exceed it by $2$--$4\times10^{-7}$. We conclude that
\be\label{one-modulus-sharp-bound}
\inf_{\cald}\Im t(z)=s_{\rm min}\equiv 
\frac12\cot\frac{\pi}{d_{\max}}>0\,,\qquad
\sup_{\cald}|\xi(z)|=e^{-2\pi s_{\rm min}}<1\,,
\ee
in agreement with \eqref{IDBex1}, and therefore confirming  \Pred{cone} (and \RefPred{charges}).  The numerical values of $s_{\rm min}$ are listed in Table~\ref{table:one-modulus-bounds}.  In Table \ref{table:one-modulus-bounds} we included also an additional model whose minimum, $s_{\rm min}\rightarrow 0$, lies at the boundary of the region allowed by \Pred{cone}, see Appendix \ref{app2:one-modulus} and figure \ref{fig:one-modulus-Y2222}.\footnote{That  $s_{\rm min}$ is strictly positive is a property of the first seven models of Table~\ref{table:one-modulus-bounds}, in which $z=\infty$ is at finite distance. The value $\frac12\cot(\pi/d_{\max})$ vanishes for $d_{\max}=2$, and this is what happens for $Y_{2,2,2,2}\subset\mathbb{P}^7$, where all the exponents are equal, $\nu_j=\frac12$, and $z=\infty$ is a second point of maximal unipotent monodromy, at infinite distance. There $t\rightarrow\frac12$ with $s\simeq3\pi/(2\log|z|)$, so that $s>0$ on $\cald$ but $\inf_\cald s=0$. In this model \eqref{posCEFT} is saturated, but only asymptotically; see the end of Appendix~\ref{app2:one-modulus} and Figure~\ref{fig:one-modulus-Y2222}.}

It is instructive to compare $s_{\rm min}$ with the two other scales listed in Table~\ref{table:one-modulus-bounds}. The instanton expansion \eqref{GVexpex1} is a power series in $\xi$, which converges only for $|\xi|<e^{-2\pi s_c}$, that is, for $\Im t>s_c$, where $s_c=\Im t(z=1)$ is the value of the saxion at the conifold singularity. This convergence region should be distinguished from the moduli space $\mathcal{M}$ of the uncorrected theory of the type discussed in Section~\ref{sec:4dmodels}. Including the $\rho$-term of \eqref{IIAdictionary}, the latter has a saxion domain bounded by the condition $P(s)>-\frac12\rho$ discussed in Section~\ref{sec:homsol} -- here $\rho<0$, since $\chi<0$. That is, the uncorrected description makes sense only for $\Im t>s_\rho$, with
\be\label{one-modulus-scales}
s_\rho\equiv\left(\frac{3|\rho|}{\kappa}\right)^{1/3}=\left(\frac{3|\chi(Y)|\,\zeta(3)}{\kappa\,(2\pi)^3}\right)^{1/3}\,.
\ee
As shown in Table~\ref{table:one-modulus-bounds}, in all seven examples $s_{\rm min}<s_\rho<s_c$. Therefore, in the enlarged moduli space $\widetilde{\mathcal{M}}$, the resummed instanton corrections allow $\Im t$ to reach a minimum $s_{\rm min}$ which is strictly below the boundary $s_\rho$ of the uncorrected theory. This shows that the bound \eqref{IDBex1} is tested here on a region strictly larger than the domain of validity of the EFT we started from..

\subsection{Two-moduli examples}
\label{sec:two-moduli-examples}

The one-modulus examples test only part of the predictions of Section~\ref{sec:predIDB}. If $h^{1,1}(Y)=1$, every curve class is movable, there are no flops, and the K\"ahler cone, the extended K\"ahler cone $\Delta_{\rm ext}$ and the effective cone all reduce to the half-line $s\geq0$. The distinctive features of Predictions 1 and 2 -- namely, that they involve the movable curve classes ${\rm Mov}_\mathbb{Z}$ rather than all the effective ones, and the effective cone $\overline\cale$ rather than $\Delta_{\rm ext}$ -- become visible only for $h^{1,1}(Y)\geq2$. In this section we therefore consider four Calabi--Yau threefolds with $h^{1,1}(Y)=2$, which we call models A, B, C and D. They are listed in Table~\ref{table:two-moduli-models}, and have been chosen so that the walls of their K\"ahler cones realize all the possibilities discussed in Section~\ref{sec:predIDB}: walls at which a fiber of $Y$, and with it the whole of $Y$, shrinks to zero volume; walls at which a divisor collapses onto a curve or onto a point; and flop walls, leading either to an isomorphic or to a different Calabi--Yau.

We use the following conventions. In each model $D_1,D_2$ are nef divisors Poincar\'e dual to the K\"ahler cone generators $\omega_1,\omega_2$ of  a reference Calabi--Yau $Y$, and $\Sigma^1,\Sigma^2$ are the dual curve classes, as in Section~\ref{sec:IIAdictionary}. Hence $B+\ii J=t^1\omega_1+t^2\omega_2$, and the K\"ahler/saxionic cone of $Y$ is the quadrant $\Delta_Y=\{s^1,s^2>0\}$, with $s^i=\Im t^i$. A curve class is labelled by its charge vector ${\bf q}=(q_1,q_2)$, with $q_i=C\cdot D_i$, and $\langle{\bf q},{\bm s}\rangle=q_1s^1+q_2s^2$ is its classical volume. The Mori cone \eqref{curvecone} is the cone of non-negative charges $\calc_{\rm I}=\{{\bf q}=(q_1,q_2)\,|\, q_1,q_2 > 0\}$. 
With two moduli, all the real cones of Section~\ref{sec:predIDB} are wedges in a plane, bounded by two rays. In particular, the effective cone  $\cale_\mathbb{R}$ is generated by two effective divisors $E_\alpha$, $\alpha=1,2$, while  the cone 
${\rm Mov}_\mathbb{Z}$ is generated by two primitive charge vectors $\hat{\bf q}^\alpha$, corresponding to two curves $\hat C^\alpha=\hat q^\alpha_{i}\Sigma^i$ such that  
\be\label{movcurve} 
\hat C^\alpha\cdot E_\beta=\delta^\alpha_\beta\,. 
\ee 
The bound \eqref{posCEFT01} of \Pred{cone} is therefore equivalent to the two inequalities
\be\label{two-moduli-pred2}
\langle\hat{\bf q}^1,\Im{\bm t}\rangle\geq0\,,\qquad \langle\hat{\bf q}^2,\Im{\bm t}\rangle\geq0\,.
\ee
A key point is that, in general, $\cale_\mathbb{R}$  can be strictly larger than the closure of the K\"ahler/saxionic cone and, equivalently, ${\rm Mov}_\mathbb{Z}$ can be trictly smaller than $\calc_{\rm I}$. Therefore, \eqref{two-moduli-pred2} generically  allows for vectors $\Im{\bm t}$ which are outside the classical K\"ahler/saxionic cones.  

\begin{table}[tbp]
\centering
\footnotesize
\renewcommand{\arraystretch}{1.5}
\setlength{\tabcolsep}{4pt}
\begin{tabular}{@{}clcccccc@{}}
\toprule
 & $Y$ & $h^{2,1}$ & $\kappa_{111},\kappa_{112},\kappa_{122},\kappa_{222}$ & $\int_{D_{1,2}}\!c_2$ & wall $s^2=0$ & $\Delta_{\rm ext}$ & $\hat{\bf q}^1,\ \hat{\bf q}^2$ \\
\midrule
A & $\mathbb{P}_{1^2,2^3}[8]$ & $86$ & $8,\,4,\,0,\,0$ & $56,\,24$ & a divisor collapses & $s^1,s^2\geq0$ & $(1,0),\ (2,1)$ \\
B & $\mathbb{P}^3\!\times\!\mathbb{P}^1[4,2]$ & $86$ & $2,\,4,\,0,\,0$ & $44,\,24$ & a curve class flops & $s^1,\,s^1+4s^2\geq0$ & $(1,0),\ (1,4)$ \\
C & $\mathbb{P}^4\!\times\!\mathbb{P}^1[(4,1),(1,1)]$ & $86$ & $5,\,4,\,0,\,0$ & $50,\,24$ & a curve class flops & $s^1,\,s^1+4s^2\geq0$ & $(1,0),\ (1,1)$ \\
D & $\mathbb{P}^2\!\times\!\mathbb{P}^2[3,3]$ & $83$ & $0,\,3,\,3,\,0$ & $36,\,36$ & a fiber shrinks & $s^1,s^2\geq0$ & $(1,0),\ (0,1)$ \\
\bottomrule
\end{tabular}
\caption{The four two-moduli models, which are described in the text. In all cases $h^{1,1}=2$ and $\chi=2(h^{1,1}-h^{2,1})$; together with $\kappa_{ijk}$ and $\int_{D_i}c_2$, it fixes the perturbative prepotential through \eqref{IIAdictionary}. In all the models the wall $s^1=0$ is a wall at which a fiber of $Y$ shrinks. $\Delta_{\rm ext}$ is the extended K\"ahler cone, and $\hat{\bf q}^1,\hat{\bf q}^2$ generate the cone of movable curves, see \eqref{two-moduli-pred2}.}
\label{table:two-moduli-models}
\end{table}

\subsubsection*{Exact special coordinates and choice of the domain}

As in Section~\ref{sec:one-modulus-examples}, the possible values of the  special coordinates $t^i=X^i/X^0$ on the exact, non-perturbatively corrected, moduli space are obtained by mirror symmetry \cite{Candelas:1993dm,Hosono:1993qy,Hosono:1994ax}. It is also useful to consider the alternative coordinates  
\be 
\xi_{1}\equiv e^{2\pi\ii t^1}=\exp\left(2\pi\ii \frac{X^1}{X^0}\right)\quad,\quad \xi_{2}\equiv e^{2\pi\ii t^2}=\exp\left(2\pi\ii \frac{X^2}{X^0}\right)\,,
\ee
so that the generic operator \eqref{caloq} can be written as $\calo_{\bf q}=\xi_1^{q_1}\xi_2^{q_2}$, where ${\bf q}=(q_1,q_2)$.

The mirror of $Y$ now has two complex-structure parameters $z_1,z_2$, which we choose so that 
\be\label{asympcond} 
t^{i}(z)\simeq \frac1{2\pi\ii}\log z_i\,\,\,\, \text{(mod 1)}\,,\quad \xi_i(z)\simeq z_i\qquad \text{for $|z_1|,|z_2|\ll 1$} \,,
\ee 
 so that the  large-volume limit of $Y$ corresponds to  $z_1,z_2 \rightarrow 0$. The  periods of the mirror Calabi-Yau obey a system of Picard-Fuchs equations in $z_1$ and $z_2$, which in particular have a solution $\varpi_0$ that is regular in a neighborhood of  $z_1=z_2=0$, and two solutions $\varpi_i$ that behave as a  single logarithm as $z_1,z_2\rightarrow 0$. We normalize them  so that $\varpi_0(0)=1$ and 
\be \varpi_i=\frac1{2\pi\ii}\varpi_0\log z_i+\frac{B_i(z)}{2\pi\ii}\,,\qquad B_i(0)=0\,,
\ee  where the two functions $B_i(z)$ are regular around  $z=0$. 
Up to a common overall factor, we can then identify the homogeneous coordinates $(X^0,X^i)$ with the periods $(\varpi_0,\varpi_i)$,  so that 
\be\label{two-moduli-coordinates}
t^i(z)=\frac{\varpi_i(z)}{\varpi_0(z)}\quad,\quad \xi_i(z)=z_i
\exp\left(\frac{B_i(z)}{\varpi_0(z)}\right)
\ee
satisfy the matching condition \eqref{asympcond}.\footnote{Eq.~\eqref{two-moduli-coordinates}
is the direct analogue of \eqref{one-modulus-coordinate}. Note, however, that the asymptotic condition \eqref{asympcond}  fixes also the normalization of $z_i$, while in the one-modulus examples of Section~\ref{sec:one-modulus-examples} the normalization of $z$ was fixed by requiring $z=1$ to correspond to the  mirror conifold point. In order to write \eqref{one-modulus-coordinate} in the form \eqref{two-moduli-coordinates}  one should rescale $z\rightarrow \mu z$.} The differential equations are singular along a curve in the space of $(z_1,z_2)$, that is, in the moduli space; we will call it the {\em mirror conifold locus}. This curve is the counterpart of the mirror conifold point $z=1$ of the one-modulus models.

In order to test the bounds \eqref{two-moduli-pred2}, and therefore \Pred{cone},  we have computed numerically the values of   the special coordinates \eqref{two-moduli-coordinates} for a large number of points $(z_1,z_2)$, as in Section~\ref{sec:one-modulus-examples}. The series expansions of the periods, the samples and the checks are described in Appendix~\ref{app:two-moduli}. There are two differences with respect to the one-modulus case. The first is that we have no analogue of the proof of Appendix~\ref{app:cut}: the results of this section are only numerical, and the lower bounds quoted below are the smallest values found on large samples of points, unless we state explicitly that they are exact.

The second difference is conceptual, and concerns the choice of the branch of ${\bm t}(z)$. As in the one-modulus case, the result of the continuation depends on how the path winds around the mirror conifold locus: two different paths give periods which are related by an integral symplectic transformation. Only the gauged axion shifts $t^i\rightarrow t^i+1$ and the transformations associated with the walls of the K\"ahler cone, which we will meet below, leave $\varpi_0$ invariant and map a large-volume description into another one. In the one-modulus models the other transformations, such as the conifold one, were excluded by removing the branch cut $[1,\infty)$. Here a natural choice of  analogous branch cuts is to some extent less obvious: far from the large-volume limit, there are regions of the moduli space in which two equally natural continuations differ by a transformation that does not preserve $\varpi_0$. We fix this ambiguity by the following rule: {\em between two such descriptions of the same point, we keep the one in which $|\varpi_0|$ is smaller}.

Remember that $X^0$ is proportional to $\varpi_0$, with proportionality factor invariant under symplectic transformations of the periods. We can thus rephrase the above prescription as requiring that, at a given point $(z_1,z_2)$, we pick the value of the periods that minimizes $|X^0|$. Physically, $|X^0|$ is proportional to the mass of a putative BPS particle carrying one unit of electric charge under the gauge field $A^0$ -- in the large volume type IIA language, the mass of a D0-brane. Therefore the prescription selects the period branch in which the mass of such a BPS particle, assuming that it exists, is minimal.\footnote{The rule also reproduces the domain \eqref{one-modulus-domain} of the one-modulus models. There a point $z$ can be reached from the large-volume point by passing above or below the mirror conifold point, and this gives two  different values of $\varpi_0$, and therefore of $X^0$. However, these two values differ only by a phase, and so  $|X^0|$ on the sides of the cut  $[1,\infty)$, is the same.   Hence $[1,\infty)$ is precisely the cut selected by our rule -- see Appendix~\ref{app2:one-modulus} for more details. It can be shown that this rule selects the standard fundamental domain of the modular group of the torus $|\Re \tau|\leq\frac12$, $|\tau|\geq1$, where among all the equivalent descriptions of a torus one keeps the one in which the reference period is the shortest. In addition, in the limit in which the base of the K3 fibrations considered below is large, $t^1$ reduces to the modulus of the K3 fiber, whose duality group $\Gamma_0(2)^+$ is generated by $t^1\rightarrow t^1+1$ and $t^1\rightarrow-1/(2t^1)$, it can be shown that same rule reproduces its fundamental domain, $|t^1|^2\geq\frac12$, once the axion shifts are used to set $|\Re t^1|\leq\frac12$ \cite{Lian:1995js}.}

With this prescription, each point $(z_1,z_2)$ of the moduli space is assigned a single value of ${\bm t}=(t^1,t^2)$ (up to integral axion shifts). This defines the enlarged moduli space $\widetilde\calm$ of Section~\ref{sec:IDBrealization}, in a fundamental domain which contains the large-volume limit. For each model we have computed ${\bm t}$ on several tens of thousands of points, distributed so as to cover the large-volume region, the neighborhood of all the singular loci and the regions lying beyond them. Figures~\ref{fig:two-moduli-A}--\ref{fig:two-moduli-D} show the resulting points in the plane of the saxions $(s^1,s^2)=(\Im t^1,\Im t^2)$, to be compared with the region ${\bm s}=\Im{\bm t}\in\overline\cale$ allowed by \Pred{cone}. These are selected by the two bounds \eqref{two-moduli-pred2}, in terms of the generators $\hat{\bf q}^1,\hat{\bf q}^2$ of the movable curve classes. The smallest values of their quantum corrected volumes $\langle\hat{\bf q}^1,{\bm s} \rangle$ and  $\langle\hat{\bf q}^2,{\bm s} \rangle$ found in each model  are collected in Table~\ref{table:two-moduli-results}.

 The examples below (Models A,B,C,D) confirm that the effective cone $\overline\cale$ provides the appropriate constraint on the exact special coordinates. In particular, model C exhibits non-geometric regions whose image crosses a wall of the extended K\"ahler cone $\Delta_{\rm ext}$ while remaining inside $\overline\cale$. There, pairings with non-movable curve classes can become negative, but they no longer measure volumes of holomorphic curves in a geometric description. Model D further shows that the bound can be saturated asymptotically, with a wall of $\overline\cale$ approached only at infinite distance in moduli space. With the above choice of domain, our numerical results therefore support the formulation of \Pred{cone} in terms of movable curve classes, rather than terms of all curve classes that are effective in a geometric phase.

Before discussing each model separately, let us anticipate some terminology and pictorial conventions that will be used throughout. In Figures~\ref{fig:two-moduli-A}--\ref{fig:two-moduli-D} the different colors  indicate the regions of the moduli space from which the points come, as in Figure~\ref{fig:one-modulus-points}. We distinguish three regions, whose precise definition is given in Appendix~\ref{app:two-moduli}. They are the counterparts, in the exact moduli space, of the phases of the linear sigma model \cite{Witten:1993yc,Aspinwall:1993nu}. The points which come before the mirror conifold locus, moving away from the large-volume point, form the {\em large-volume region}, drawn in blue. This is the region connected to the large-volume limit, in which the compactification has a geometric description in terms of $Y$ or, in models B and C, of the flopped Calabi--Yau $Y'$, whose large-volume limit is at $z_2=\infty$: it corresponds to the geometric phases. The points which come after the mirror conifold locus form the region {\em beyond the mirror conifold locus} , drawn in green, which is the counterpart of the region $|z|>1$ of the one-modulus models. Here the curves contained in a fiber of $Y$ have a volume of order one in string units -- below $1.8$ in all four models -- there is no geometric description, and the special coordinates are defined only by analytic continuation: this is the region in which the choice of the branch discussed above matters. It corresponds to the hybrid phases of the four models\footnote{In a hybrid phase the world-sheet theory is neither a sigma model on a Calabi--Yau three-fold nor a Landau--Ginzburg orbifold, but a combination of the two: a Landau--Ginzburg orbifold fiberd over a compact base, which keeps its geometric description. In models A, B and C the base is the $\mathbb{P}^1$ of the K3 fibration, and the fiber is replaced by the Landau--Ginzburg model of the quartic K3 surface; in model D the base is one of the two $\mathbb{P}^2$, and the fiber is replaced by the Landau--Ginzburg model of the cubic elliptic curve. This is the fiberwise analogue of the Landau--Ginzburg point of the one-modulus models.} and, in model A, also to a Landau--Ginzburg phase. Finally, models A and C contain a divisor which can collapse, onto a curve and onto a point respectively: the wall at which this happens classically is replaced, in the exact moduli space, by a whole region, located at large $|z_2|$, in which the divisor has shrunk to zero size while the rest of the Calabi--Yau can still be large. This is the region of the {\em collapsed divisor}, drawn in orange; in the usual terminology, it is an orbifold phase. The black dots in the figures are points of the mirror conifold locus  itself; since this curve has two real dimensions, its image in the saxion plane is in general a strip rather than a line. In the terminology of \cite{Witten:1996qb} recalled in Section~\ref{sec:predIDB}, the large-volume regions are in the geometric phases, while the region beyond the mirror conifold locus  and the region of the collapsed divisor contain the non-geometric phases.

\subsubsection*{Model A: a wall with enhanced gauge symmetry}

Model A can be defined as a hypersurface of degree eight in the weighted projective space $\mathbb{P}_{1^2,2^3}$, with a genus-three curve of singularities resolved \cite{Candelas:1993dm,Hosono:1993qy}. It is a fibration over $\mathbb{P}^1$ whose fiber is a quartic K3 surface. The K\"ahler cone is generated by the nef divisors $D_1,D_2$, where $D_2$ is the class of the K3 fiber, and $D_1=2D_2+E_1$, where $E_1$ is the exceptional divisor of the resolution. $E_1$ can be regarded as a  fibration of a curve $\ell\simeq \mathbb{P}^1$ over the original curve of singularities. We will denote by $\Sigma^2$ the curve class of $\ell$. Together with  a curve class $\Sigma^1$ of degree one inside the K3 fiber, it generates the Mori cone of effective curves. At the wall $s^1=0$ of the K\"ahler cone the classical volumes of $\Sigma^1$ and of the K3 fiber vanish. At the wall $s^2=0$ the curves $\ell$ shrink, the divisor $E_1$ collapses onto the curve of genus three, and the D2-branes wrapping $\ell$ provide the W-bosons of an ${\rm SU}(2)$ gauge theory \cite{Katz:1996ht}. One can continue $s^2$ to negative values, $s^2<0$, but the region obtained in this way is the image of the K\"ahler cone under the Weyl reflection of this ${\rm SU}(2)$,
\be\label{two-moduli-Weyl}
(t^1,t^2)\ \rightarrow\ (t^1+t^2,\,-t^2)\,,
\ee
which is a gauge symmetry. Hence there is no new phase, and $\Delta_{\rm ext}$ coincides with the K\"ahler cone. On the other hand, the effective cone is generated by $E_1=D_1-2D_2$ and $E_2=D_2$, and it is strictly larger: $\overline\cale=\{s^1\geq0,\ 2s^1+s^2\geq0\}$. Correspondingly, the cone of movable curves, generated by $\hat{\bf q}^1=(1,0)$ and $\hat{\bf q}^2=(2,1)$, is strictly smaller than the cone of effective curves, generated by $(1,0)$ and $(0,1)$. In particular, the curve $\ell$, which corresponds to the charge vector $(0,1)$, is effective but not movable, since it can move only inside $E_1$.

Let us start from \Pred{charges}. The genus-zero GV invariants of the movable classes are $n_{(1,0)}=640$, $n_{(2,0)}=10032$, $n_{(2,1)}=72224$, $n_{(3,0)}=288384$, $n_{(3,1)}=7539200$, and so on \cite{Candelas:1993dm,Hosono:1993qy}: they are non-vanishing for all the movable classes for which they have been computed, in agreement with \RefPred{charges}. Non-vanishing invariants are also found outside ${\rm Mov}_\mathbb{Z}$, for instance $n_{(0,1)}=4$ for the curve $\ell$, and $n_{(1,1)}=640$. As emphasized below \eqref{incCeft}, this does not contradict our predictions.

\begin{figure}[tbp]
\centering
\includegraphics[width=0.70\textwidth]{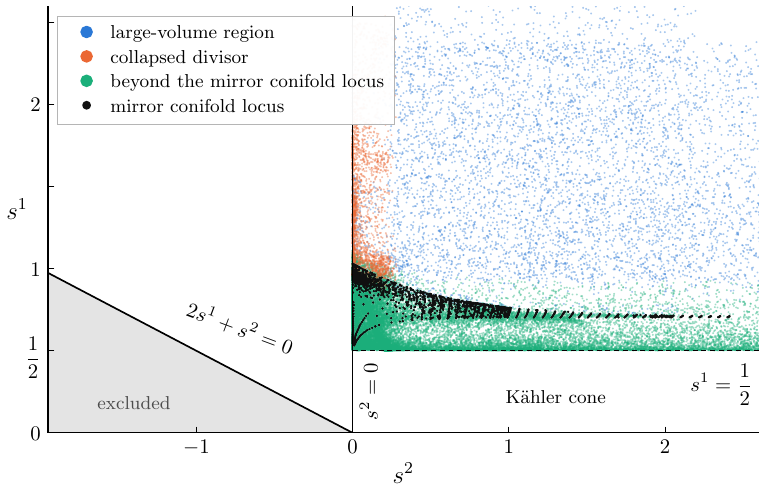}
\caption{Model A: the allowed points in the plane of the saxions $s^i=\Im t^i$. Each dot is a point of the moduli space $\widetilde\calm$. Blue dots come from the large-volume region, orange dots from the region in which the divisor $E_1$ has collapsed, green dots from the region beyond the mirror conifold locus, and black dots from the mirror conifold locus itself. The gray region lies outside the effective cone $\overline\cale$, and is excluded by \Pred{cone}.}
\label{fig:two-moduli-A}
\end{figure}

Coming to \Pred{cone}, we preliminarily observe that the two inequalities \eqref{two-moduli-pred2}, which define $\overline\cale$, do not constrain the sign of $s^2$ to be positive. The image of $\widetilde\calm$ in the saxion plane  can be computed by using mirror symmetry, following the procedure outlined above. The details are provided in Appendix \ref{app:two-moduli}, while here we just give  the result. This is shown in Figure~\ref{fig:two-moduli-A}, where we have used the reflection \eqref{two-moduli-Weyl} to map all the points to $s^2\geq0$. The result is remarkably simple: within the numerical accuracy, the image is the region
\be\label{two-moduli-A-result}
s^2\geq0\,,\qquad s^1\geq\tfrac12\,.
\ee
The wall $s^2=0$ of the K\"ahler cone, which is not a wall of $\overline\cale$, is reached at finite distance, on the locus where the W-bosons are massless and the non-movable curve $\ell$ has zero volume. By contrast, the wall $s^1=0$ of $\overline\cale$ is never approached: on our sample $s^1\geq0.5005$, and consequently $2s^1+s^2\geq1.01$.

\subsubsection*{Model B: a flop to an isomorphic Calabi--Yau}

Model B is the first example of \cite{Alim:2021vhs}: the intersection of two hypersurfaces of bidegree $(4,1)$ in $\mathbb{P}_{1^4,4}\times\mathbb{P}^1$. The coordinate of weight four appears linearly in both equations. Solving one of them for it, the other becomes an equation of bidegree $(4,2)$ in $\mathbb{P}^3\times\mathbb{P}^1$, so that the model is equivalently the hypersurface of this bidegree \cite{Hosono:1993qy}. We denote by $D_1$ and $D_2$ the hyperplane classes of $\mathbb{P}^3$ and $\mathbb{P}^1$. In the second description the fibration is manifest: at a generic point of $\mathbb{P}^1$ the equation defines a smooth quartic surface in $\mathbb{P}^3$, that is, a K3 surface. Hence the projection to $\mathbb{P}^1$ makes $Y$ again a fibration with a quartic K3 fiber, of class $D_2$, which shrinks at $s^1=0$.  Crossing the $s^2=0$ wall instead corresponds to a flop transition. The Calabi--Yau $Y'$ obtained in this way is isomorphic to $Y$. Its K\"ahler cone is $\{s^2<0,\ s^1+4s^2>0\}$, and its natural special coordinates are
\be\label{two-moduli-flopB}
t'^1=t^1+4t^2\,,\qquad t'^2=-t^2\,.
\ee
Therefore $\Delta_{\rm ext}=\{s^1\geq0,\ s^1+4s^2\geq0\}$. In this model there are no divisors which can collapse onto a curve or a point while leaving Calabi-Yau volume finite, and the effective cone coincides with the extended K\"ahler cone, $\overline\cale=\Delta_{\rm ext}$: both its walls are walls at which a K3 fiber shrinks. The cone of movable curves is generated by $\hat{\bf q}^1=(1,0)$ and $\hat{\bf q}^2=(1,4)$, which are the classes of the holomorphic curves and have degree one in a K3 fibers of $Y$ and of $Y'$ respectively, while the flopping curve $(0,1)$ is not movable.

The GV invariants computed in \cite{Alim:2021vhs}, for $q_1\leq3$, are non-vanishing for all the classes with $0\leq q_2\leq4q_1$, that is, for all the movable classes: for instance, $n_{(1,q_2)}=640,\,6912,\,14400,\,6912,\,640$ for $q_2=0,\ldots,4$. This agrees with \RefPred{charges}. The only other non-vanishing GV invariant is the one of the flopping class $(0,1)$.

\begin{figure}[tbp]
\centering
\includegraphics[width=0.62\textwidth]{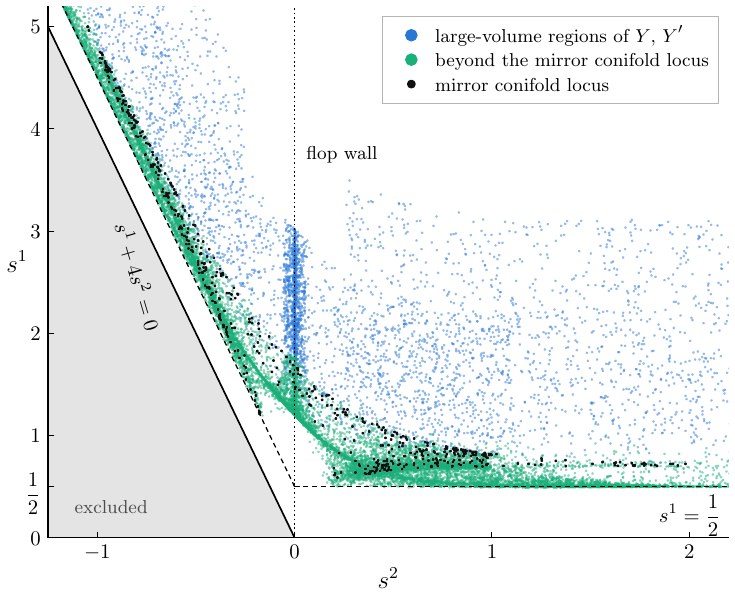}
\caption{Model B: the allowed points in the saxion plane, with the same conventions as in Figure~\ref{fig:two-moduli-A}. The dotted line is the flop wall between the K\"ahler cones of $Y$ (right) and $Y'$ (left), and the dashed lines are $s^1=\frac12$ and $s^1+4s^2=\frac12$.}
\label{fig:two-moduli-B}
\end{figure}

Coming to \Pred{cone}, the image of $\widetilde\calm$ is shown in Figure~\ref{fig:two-moduli-B}. It extends smoothly across the flop wall into the K\"ahler cone of $Y'$, and it is symmetric under \eqref{two-moduli-flopB}, as it should be, since $Y$ and $Y'$ are isomorphic.\footnote{For the same reason, the two halves of the image describe the same points of the moduli space, exactly as the two sides of the reflection \eqref{two-moduli-Weyl} of model A. We display both of them, since this makes the extended K\"ahler cone visible.} On our sample
\be\label{two-moduli-B-result}
\min\big(s^1,\,s^1+4s^2\big)\geq0.5000\,.
\ee
Both walls of $\overline\cale$ are thus kept at a finite distance, by the same amount $\frac12$ found in model A. A new feature is that the tip of the cone is cut off. On the flop wall one finds $s^1\geq1.20$, and this value has a simple interpretation. The lowest value of $s^1$  on the flop wall corresponds to $t^2=0$.

\subsubsection*{Model C: a flop to a different Calabi--Yau, and a collapsing divisor}

Model C is the intersection of two hypersurfaces of bidegrees $(4,1)$ and $(1,1)$ in $\mathbb{P}^4\times\mathbb{P}^1$, with $D_1$ and $D_2$ the hyperplane classes of the two factors. It is the Calabi--Yau which enters the conifold transition of the quintic studied in \cite{Greene:1995hu,Greene:1996dh}, and the second example of \cite{Alim:2021vhs}, where it is called the GMSV conifold. It is once more a fibration over $\mathbb{P}^1$ with a quartic K3 fiber of class $D_2$: at a given point of $\mathbb{P}^1$ the second equation selects a hyperplane $\mathbb{P}^3\subset\mathbb{P}^4$, and the first one a quartic surface in it. As in model B, $\Sigma^1$ is the class of the curves of degree one contained in a fiber, whose volume is $s^1$. At $s^2=0$ the curves of class $\Sigma^2$, that is of charge vector ${\bf q}=(0,1)$, can be flopped. This time, however, the flopped Calabi--Yau $Y'$ is not isomorphic to $Y$. Its K\"ahler cone is $\{s^2<0,\ s^1+4s^2>0\}$. The divisor class $E_1\equiv D_1-D_2$ is effective on both sides of the flop. In $Y$ it is a $\mathbb{P}^2$ blown up at a finite number of points, whose exceptional curves are the flopping curves. The flop contracts them, so that in $Y'$ it is a $\mathbb{P}^2$, which shrinks to a point at the second wall $s^1+4s^2=0$ of the K\"ahler cone of $Y'$. A curve of degree one in this $\mathbb{P}^2$ has charge vector ${\bf q}=(1,4)$. Together with the flopped curves, of charge vector $(0,-1)$, it generates the Mori cone of $Y'$; together with $\Sigma^1$, of charge vector $(1,0)$, it generates the cone dual to $\Delta_{\rm ext}$. Moreover, $E_1$ and $E_2\equiv D_2$ generate the effective cone. Therefore
\be\label{two-moduli-C-cones}
\Delta_{\rm ext}=\{s^1\geq0\,,\ s^1+4s^2\geq0\}\,,\qquad
\overline\cale=\{s^1\geq0\,,\ s^1+s^2\geq0\}\,,
\ee
and we conclude that the effective cone is strictly larger than the extended K\"ahler cone. 

The cone of movable curves is generated by curves $\hat C^1,\hat C^2$ satisfying \eqref{movcurve}, which therefore carry charge vectors $\hat{\bf q}^1=(1,0)$ and $\hat{\bf q}^2=(1,1)$. The class $(1,4)$, which bounds the cone dual to $\Delta_{\rm ext}$, is not movable, since its curves can move only inside the $\mathbb{P}^2$. This is the most interesting model for our purposes, because here \Pred{cone} differs from the natural guess that the quantum-corrected moduli space is confined to the extended K\"ahler cone: the inequalities \eqref{two-moduli-pred2} require $s^1\geq0$ and $s^1+s^2\geq0$, but they allow $s^1+4s^2$ to become negative.

\RefPred{charges} is again verified. The GV invariants of \cite{Alim:2021vhs} are positive for all the movable classes $0\leq q_2\leq q_1$ which have been computed, for instance $n_{(1,0)}=640$, $n_{(1,1)}=2144$, $n_{(2,1)}=231888$ and $n_{(2,2)}=356368$. They are also non-vanishing, with alternating signs, for the non-movable classes with $q_1<q_2\leq4q_1$: for example, $n_{(1,4)}=3$, $n_{(2,8)}=-6$ and $n_{(3,12)}=27$ are the invariants of the lines of the $\mathbb{P}^2$ and of their multiples.

\begin{figure}[h!]
\centering
\includegraphics[width=\textwidth]{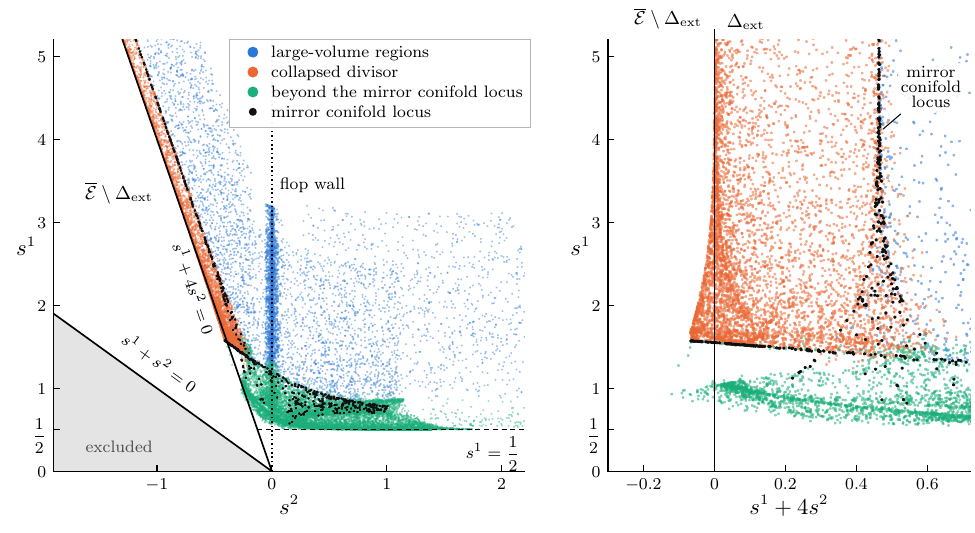}
\caption{Model C. Left: the allowed points in the saxion plane, with the same colours as in Figure~\ref{fig:two-moduli-A}; orange dots come from the region in which the $\mathbb{P}^2$ has collapsed. The effective cone $\overline\cale$, whose complement is in gray, is larger than the extended K\"ahler cone $\Delta_{\rm ext}$, which ends on the line $s^1+4s^2=0$. Right: the same points close to this line, as a function of the volume $s^1+4s^2$ of the lines of the $\mathbb{P}^2$. The points on the left of the vertical line lie outside $\Delta_{\rm ext}$.}
\label{fig:two-moduli-C}
\end{figure}

The image of $\widetilde\calm$ is shown in Figure~\ref{fig:two-moduli-C}. On our sample we find
\be\label{two-moduli-C-result}
s^1\geq0.5000\,,\qquad s^1+s^2\geq0.525\,,
\ee
so that both walls of $\overline\cale$ are again kept at a finite distance. The bound on $s^1$ has the same origin, and the same value, as in models A and B. The $s^1$ is the volume of the curves of degree one in the K3 fiber. The value $\frac12$ is the one which $s^1$ takes on the locus $z_1=\infty$, where the fiber is at the point $z=\infty$ of its own moduli space, the lowest point of the fundamental domain $|\Re t^1|\leq\frac12$, $|t^1|^2\geq\frac12$ of its duality group. The wall $s^1+4s^2=0$ of $\Delta_{\rm ext}$ behaves in a completely different way, as more clearly shown in the right plot of Figure~\ref{fig:two-moduli-C}. Coming from the large-volume region of $Y'$, the volume $s^1+4s^2$ of the degree-one $\mathbb{P}^1$ inside the exceptional $\mathbb{P}^2$ decreases until one meets the mirror conifold locus, at $s^1+4s^2\simeq0.46$.\footnote{For large $s^1$, where the neighbourhood of the $\mathbb{P}^2$ decouples from the rest of $Y'$, the value of $s^1+4s^2$ on the mirror conifold locus tends to $0.463$. This is the value taken at the mirror  conifold point of the non-compact Calabi--Yau $\mathcal{O}(-3)\rightarrow\mathbb{P}^2$, at which a D4-brane wrapped on the $\mathbb{P}^2$ becomes massless \cite{Douglas:2000qw}. } Beyond it lies the region in which the $\mathbb{P}^2$ has collapsed. Its image fills the strip between the mirror conifold locus and the wall, reaches the wall $s^1+4s^2=0$ along its entire length, and crosses it.

The points beyond the wall $s^1+4s^2=0$ are $3\%$ of the sample. All of them belong to the non-geometric phases: about nine out of ten come from the region of the collapsed $\mathbb{P}^2$ and the others from the region beyond the mirror conifold locus, while no point of the large-volume regions of $Y$ and $Y'$ lies beyond the wall. We recall that the regions are defined at the beginning of this section and, in terms of $(z_1,z_2)$, in Appendix~\ref{app:two-moduli}). The excursion outside $\Delta_{\rm ext}$  is largest, $s^1+4s^2\simeq-0.12$, where the curves in the K3 fiber have a volume of order one in string units, $s^1\simeq1$; it decreases as $s^1$ grows, to $-0.06$ at $s^1\simeq2$ and $-0.003$ at $s^1\simeq4$, and we find no points beyond the wall for $s^1>5$. The amount by which the wall is crossed is thus small, and it depends on the choice of the branch cuts -- in a second choice, which is equally acceptable according to our criterion, the image extends into the wedge between the two cones \eqref{two-moduli-C-cones} up to $s^1+4s^2=-1$ -- but we have not found an acceptable choice of the branch cuts that avoids the crossing altogether; see Appendix~\ref{app:two-moduli}. In all cases the image lies inside $\overline\cale$. Hence the cone which constrains the quantum-corrected moduli space is the effective cone, as predicted, and not the extended K\"ahler cone.

This result bears on the conjecture of \cite{Aspinwall:1993xz}, recalled at the end of Section~\ref{sec:predIDB} and in Section~\ref{sec:one-modulus-examples}. In the present notation, the conjecture states that every point of the moduli space admits a description in which all the holomorphic curves of one of the birational models of $Y$ have a non-negative quantum corrected volume, that is, a description with $\Im{\bm t}\in\Delta_{\rm ext}$. \Pred{cone} is weaker: it requires a non-negative quantum volume only for the movable curves, that is, $\Im{\bm t}\in\overline\cale$. In models A, B and D the two statements cannot be told apart. In models B and D the two cones coincide. In model A they do not, since $\overline\cale$ is strictly larger than $\Delta_{\rm ext}$, but the points with $s^2<0$ are identified with points with $s^2>0$ by the gauge symmetry \eqref{two-moduli-Weyl}, so that every point has a description inside $\Delta_{\rm ext}$ and both statements hold. In model C they can. 

In model C, one aspect of the picture of \cite{Aspinwall:1993xz} is confirmed: some curve volumes do shrink to zero at finite distance, and here this happens to the $\mathbb{P}^1$ inside the exceptional $\mathbb{P}^2$, which is not movable. However, in the region beyond the wall $s^1+4s^2=0$, \Pred{cone} is satisfied, while some non-movable effective curves acquire a negative quantum volume.

Our results therefore suggest that, in a compact model, the proposal of \cite{Aspinwall:1993xz} could  be refined as in \Pred{cone},  in terms of the movable curves and of the effective cone,  while the quantum volumes of effective non-movable curves, as measured by the special coordinates, are allowed to become negative. Notice that, in our example, this possibility  fades away for large $s^1$, that is, in the limit in which the neighbourhood of the $\mathbb{P}^2$ decouples from the rest of the Calabi--Yau. It is therefore a feature of the compact model, that is, of the four-dimensional theory with fully coupled gravitational sector, in agreement   with the purely quantum gravitational nature of the constraints considered in this paper!  We stress that this conclusion relies on our prescription for the choice of branch cuts, similar to what happens for the statement of \cite{Aspinwall:1993xz}.


\subsubsection*{Model D: walls at infinite distance}

Model D is the hypersurface of bidegree $(3,3)$ in $\mathbb{P}^2\times\mathbb{P}^2$ \cite{Hosono:1993qy} , with $D_1$ and $D_2$ the hyperplane classes of the two factors. Each of the two projections to $\mathbb{P}^2$ makes it a fibration by elliptic curves, and at each of the walls $s^1=0$ and $s^2=0$ the fibers of one of the two fibrations shrink. There are no flops, and no divisors which can collapse onto a curve or a point. Therefore the K\"ahler cone, $\Delta_{\rm ext}$ and $\overline\cale$ all coincide with the quadrant $s^1,s^2\geq0$ and every effective curve class is movable, $\hat{\bf q}^1=(1,0)$ and $\hat{\bf q}^2=(0,1)$, as in Models A and B. 

All the known GV invariants are positive \cite{Hosono:1993qy}: for instance $n_{(1,0)}=n_{(0,1)}=189$ and $n_{(1,1)}=8262$, while on the boundary rays $n_{(k,0)}=189,\,189,\,162$, repeated with period three. Therefore  \Pred{charges} is again verified. 

\begin{figure}[h!]
\centering
\includegraphics[width=0.56\textwidth]{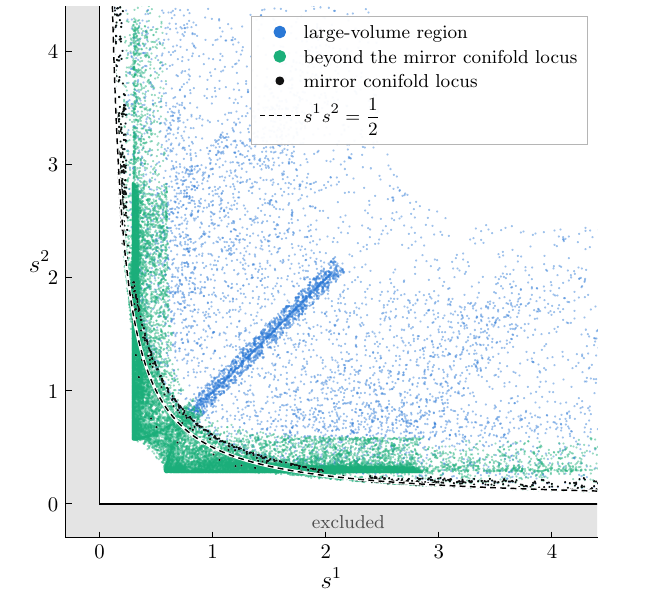}
\caption{Model D: the allowed points in the saxion plane. The effective cone  can be identified with the extended K\"ahler cone,  which in turn coincides with the K\"ahler cone. Their closure is given by the quadrant $s^1,s^2\geq0$. Its boundary walls are approached only  in the region above the dashed hyperbola $s^1s^2=\frac12$, which the mirror conifold locus (black dots) follows; the sample reaches this region along two thin horns.}
\label{fig:two-moduli-D}
\end{figure}

Regarding \Pred{cone}, as in the previous cases, the main question is whether the classical bounds  $s^1,s^2\geq0$ survive the quantum corrections, as predicted by \Pred{cone}. The image of $\widetilde\calm$, shown in Figure~\ref{fig:two-moduli-D}, lies in the open quadrant $s^1,s^2>0$ at all the points of the sample, so confirming \Pred{cone}. 
However, unlike what was observed for the previous models, there is no strictly positive lower bound on $s^1$ and $s^2$. The boundary wall associated with a vanishing saxion can only be approached asymptotically by making  the other saxion diverge. More precisely:
\be\label{two-moduli-D-result}
s^1\rightarrow0\qquad\text{only if}\qquad s^2\,\gtrsim\,\frac{1}{2s^1}\rightarrow\infty\,,
\ee
and similarly with $s^1$ and $s^2$ exchanged. The approach is logarithmically slow in the mirror parameters, $s^1\simeq\frac{2\pi}{3}/\log\frac{27}{|1-27z_1|}$ for $z_1\rightarrow\frac1{27}$ and $z_2\rightarrow0$, and the smallest value reached by our sample is $s^1\simeq0.08$. The tip of the cone is instead never approached: $s^1+s^2\geq0.869$.  The walls are therefore at infinite distance in field space. In our  sample they are approached along two thin horns, which follow the mirror conifold locus and the hyperbola $s^1s^2=\frac12$, because reaching small values of $s^1$ at larger $s^2$ requires extremely small values of $|z_2|$: for $s^1\simeq0.08$, $|z_2|\lesssim10^{-33}$. Hence in this model the bound \eqref{posCEFT01} is saturated   asymptotically at infinite infinite field space distance. This possibility is allowed by \Pred{cone}, in which the inequalities are not strict.

The difference between model D and models A, B and C can be traced back to the fiber. The quartic K3 fiber of the models A, B and C has a duality $t^1\rightarrow-1/(2t^1)$, which relates a small fiber to a large one, and its fundamental domain is bounded from below by $s^1=\frac12$. The elliptic fibre of model D has no such duality. In a fibration with a section the transformations of the modulus of the fibre generate ${\rm SL}(2,\mathbb{Z})$, which relates a small fibre to a large one. The fibrations of model D have only a three-section, the fibre having class $3\Sigma^1$, and in this case ${\rm SL}(2,\mathbb{Z})$ is broken to its subgroup $\Gamma_1(3)$ \cite{Cota:2019cjx}, generated by $t^1\rightarrow t^1+1$ and $t^1\rightarrow t^1/(1+3t^1)$. This group has two inequivalent cusps, $t^1\rightarrow\ii\infty$ and $t^1\rightarrow0$, both at infinite distance, and the second one is the wall.

\begin{table}[h!]
\centering
\footnotesize
\renewcommand{\arraystretch}{1.5}
\setlength{\tabcolsep}{6pt}
\begin{tabular}{@{}cccccc@{}}
\toprule
 & points & $\langle\hat{\bf q}^1,{\bm s}\rangle$ & $\langle\hat{\bf q}^2,{\bm s}\rangle$ & non-movable class & its volume \\
\midrule
A & $66{,}429$ & $s^1\geq0.5005$ & $2s^1+s^2\geq1.011$ & $(0,1)$ & reaches $0$ (reflection) \\
B & $23{,}009$ & $s^1\geq0.5000$ & $s^1+4s^2\geq0.5001$ & $(0,1)$ & changes sign \\
C & $34{,}859$ & $s^1\geq0.5000$ & $s^1+s^2\geq0.525$ & $(1,4)$ & $s^1+4s^2\geq-0.121$ \\
D & $37{,}802$ & $s^1>0$ & $s^2>0$ & none & -- \\
\bottomrule
\end{tabular}
\caption{Summary of the two-moduli tests. For each model we give the number of sampled points of the moduli space and the smallest values found for the volumes $\langle{\bf q},{\bm s}\rangle$, ${\bm s}=\Im{\bm t}$, of the two generators $\hat{\bf q}^1$, $\hat{\bf q}^2$ of the cone of movable curves, which \Pred{cone} requires to be non-negative. In models A, B and C the value $s^1=\frac12$ is the one taken on the locus $z_1=\infty$. This is related to the K3 fibration of these models.}
\label{table:two-moduli-results}
\end{table}


\section{Conclusion and outlook}
\label{sec:conclusions}

In this paper we have discussed the quantum gravitational (in)consistency of the four-dimensional $\caln=2$ axiverse models introduced in Section \ref{sec:4dmodels}. 

An important preliminary result regards their global symmetry structure: in Section \ref{sec:noninv} we have shown how these models are characterized by a quantum axion shift symmetry that, while apparently broken by flux quantization conditions, actually survives at the non-invertible level. We have constructed the corresponding non-invertible topological operators for any choice of rational axion-shift parameters, by specializing and completing the general construction for Gaillard--Zumino theories presented in \cite{Apruzzi:2025byj}. The  prepotential \eqref{N=2prep} is, in fact, the most general one compatible with these symmetries at the two-derivative level, thus providing a symmetry characterization of the EFT.

On the one hand, these non-invertible axion shift symmetries are clearly incompatible with one of the most accredited quantum gravity principles, namely the absence of global symmetries in quantum gravity \cite{Misner:1957mt,Hawking:1982dj,Banks:2010zn,Harlow:2018tng}, and therefore naturally call for symmetry-breaking corrections to the EFT we started from. On the other hand, these symmetries also clarify the underlying conceptual framework for addressing the main goal of the paper: understanding how axion wormholes encode qualitative and quantitative information on such quantum gravitational inconsistency and on the corrections that can cure it. As discussed in Section \ref{sec:WH}, axion wormholes admitting a controlled semiclassical description 
carry axion charges, measured by the corresponding topological -- though non-invertible -- defects. Following \cite{Coleman:1989zu,Arkani-Hamed:2007cpn,Witten:2026twr}, one can  describe their contribution to the path integral with Dirichlet  boundary conditions for the axions 
by means of a spectral decomposition into fixed charge constituents.

Building on the ideas of  \cite{DiUbaldo:2026rly,Maldacena:2026jqd}, we have then used this description to probe the quantum gravitational consistency of the EFT by analytically continuing the asymptotic axion values along imaginary field directions. Upon analytic continuation to the critical imaginary distance, infinitely many charge sectors lose their exponential suppression. The proposed Imaginary Wormhole Spectral Principle (IWSP) \eqref{IWSP} interprets their spectrum and bilocal F-term structure as coarse-grained information about the fundamental instantons realizing the Imaginary Distance Bound (IDB). These instantons are charged under the same non-invertible axion-shift symmetries, which are explicitly broken by their contributions to the prepotential. The spectral prediction selects infinite towers in the EFT-instanton sector and leads to non-negativity bounds on their actions throughout the enlarged quantum moduli space. Some consequences of this approach for $\mathcal{N}=1$ models have already been discussed in \cite{Licciardello:2026roi}, but here the $\mathcal{N}=2$ supersymmetry allows us to make sharper predictions on the  corrections that should realize the IDB on the one hand, and to test them more explicitly in UV-complete string theory models on the other. As discussed in Section \ref{sec:IDBrealization}, the main general predictions of the IDB and the IWSP are: 1) the existence of infinite towers of instanton corrections to the initial prepotential and 2) the existence of bounds on the quantum corrected saxion variables, delimiting the maximal analytic extension of the EFT moduli space. It would be interesting to investigate the relation of our approach with the possibly complementary bottom-up approach recently explored in \cite{Kaufmann:2026rcn}.

The string theory tests are discussed in Sections \ref{sec:tests} and \ref{sec:explCYtests}, focusing on  type IIA Calabi-Yau compactifications and exploiting mirror symmetry. The infinte towers of instanton corrections selected by the IWSP correspond to world-sheet instantons wrapping movable curve classes, and significant evidence for their existence has already been provided in \cite{Alim:2021vhs,Gendler:2022ztv}. We further confirm this result while explicitly testing, and confirming, the predicted bounds for the quantum corrected saxions
in   seven one-modulus  and four two-moduli models. We also discuss analogies and differences with the minimal quantum volume  conjecture of \cite{Aspinwall:1993xz}.  

We emphasize that the two-moduli tests are numerical and rely on a physically -- but not first-principles -- motivated prescription for the choice of the fundamental domain. An important next step would be to put them on the same footing as the one-modulus results and to extend them to models with more moduli. Comparing quantum corrections and genus-zero Gopakumar--Vafa invariants with the predicted charges and saxion bounds would probe the IDB and the IWSP along more complicated and generically non-simplicial cones, potentially further clarifying the relation between saturation loci, their field distance, and the chamber structure of the moduli space.

We also leave to the future a more complete treatment of fluctuation determinants and neck-localized fermionic zero modes, which would sharpen the proposed bilocal F-term interpretation. Non-homogeneous saddles may also carry information about further instanton sectors. Furthermore, extending the analysis to vector-multiplet sectors preserving only a subset of the axion shifts would clarify which spectral and geometric constraints persist under more general assumptions.

Finally, we observe that our analysis has exploited only the invertible 0-form charge information encoded in the non-invertible axion shift symmetries. It would be interesting to understand whether their genuinely non-invertible structure -- particularly the selection rules and action on extended defects -- can provide further insights into the wormhole spectrum and the instanton sectors realizing the IDB.



\section*{Acknowledgments}

\noindent We thank Davide Cassani and Alejandro Ruip\'erez for useful discussions. At various stages of this project we made use of the AI systems GPT Sol 6.1, 6.2 (OpenAI) and Claude Opus 5.5 and Fable 5.1 and 5.2 (Anthropic): in navigating the literature on mirror symmetry, in the numerical and analytical study of the Picard--Fuchs equations and of the analytic continuation of their solutions, in the design of the algorithm used to test the saxion bounds, in the production of the plots, in further computational checks, and in the writing. The authors have independently checked the identities derived with the help of AI, and take full responsibility for the content of the paper. This work was supported in part by the Italian MUR Departments of Excellence grant
2023-2027 “Quantum Frontiers” and by the MUR-PRIN contract 2022YZ5BA2 - “Effective Quantum Gravity”. The work of FA is partially supported by the Italian MUR FIS3 grant ``Topological calculus for quantum fields, strings and gravity" (TOPHOLOGR) FIS-2024-04390, by the University of Padua under the 2023 STARS Grants@Unipd programme (GENSYMSTR – Generalized Symmetries from Strings and Branes).


\newpage

\appendix


\section{$\caln=2$ EFT consistency constraints}
\label{app:constr}

In this appendix, we briefly spell out the conditions under which the prepotential \eqref{N=2prep}  defines a consistent EFT. These follow from requiring that \eqref{CYK} is well defined and the kinetic terms appearing in \eqref{defcalg} and \eqref{U(1)kin} are positive definite. 

First of all, \eqref{CYK} makes sense only for $4P({\bm s})>\rho$.
 Let $P_i({\bm s})\equiv\partial_iP({\bm s})$ and $P_{ij}({\bm s})\equiv\partial_i\partial_jP({\bm s})=\kappa_{ijk}s^k$. The (s)axion metric \eqref{defcalg} following from \eqref{CYK} is \begin{equation} \calg_{ij} = \frac{8P_iP_j}{\left(4P-\rho\right)^2} -\frac{2P_{ij}}{4P-\rho}\, . \label{scalar-metric} \end{equation} Its positivity can be characterized conveniently by separating the radial direction $s^i$ from the directions tangent to the hypersurfaces $P({\bm s})={\rm constant}$. By homogeneity, \begin{equation} P_is^i=3P\,, \qquad P_{ij}s^j=2P_i\,, \qquad P_{ij}s^is^j=6P\,. \label{homogeneity-identities} \end{equation} Therefore, 
\begin{equation} \calg_{i j}s^is^j = \frac{12P(2P+\rho)}{(4P-\rho)^2}\,. \label{radial-metric} \end{equation}
 and its positiveness requires that $2P({\bm s})>-\rho$. 

 If $w^i$ is tangent to a constant-$P$ hypersurface, namely $ P_i w^i=0$, then $\calg_{ij}s^iw^j=0$ and  \begin{equation}  \calg_{ij}w^iw^j = -\frac{2P_{ij}w^iw^j}{4P-\rho}\,. \label{transverse-metric} 
 \end{equation} 
 Taking into account that $4P>\rho$, this  is positive only if $P_{ij}w^iw^j<0$. 
 Thus, the consistency of the (s)axion sector requires that
\begin{subequations}\label{Prhocond}
\begin{align}
&\left\{\begin{array}{ll}P>\frac14\rho& \qquad \text{if $\rho\geq 0$}  \label{condition-one}\\ P>-\frac12\rho& \qquad \text{if $\rho\leq 0$} 
\end{array}\right.\qquad\Leftarrow\qquad P>\frac12|\rho|\geq 0\,\\ &\ P_{ij}w^iw^j<0 \qquad\text{for all } w^i\neq0 \text{ such that } P_iw^i=0\, . \label{condition-three} \end{align}
\end{subequations}
Notice in particular that $P_{ij}$ must have signature $(1,n-1)$: it is positive along the radial direction and negative on the constant-$P$ hypersurfaces.

 Let us now check the sign of the gauge kinetic terms \eqref{U(1)kin}, which are specified by the matrix \eqref{N=2caln}. We should impose that $\Im\caln_{IJ}$ is negative definite. First of all, the real quadratic term affects only $\Re\caln_{IJ}$, not the sign of the gauge kinetic terms. So, the constants $y_{IJ}$ are a priori arbitrary.  In order to investigate the  conditions imposed  by the negativity of the matrix $\Im\caln_{IJ}$, let us first compute it at $a^i=0$: 
 \begin{equation} \operatorname{Im}\mathcal{N}_{00} = -\frac{(4P-\rho)(2P+\rho)}{\rho+8P}\,, \qquad \operatorname{Im}\mathcal{N}_{0i}=0\, ,\quad \operatorname{Im}\mathcal{N}_{ij} = P_{ij} -\frac{8P_iP_j}{\rho+8P}\,. \label{imN-zero-axions} 
 \end{equation}   
 The conditions \eqref{condition-one} imply that $\operatorname{Im}\mathcal{N}_{00}<0$. So, it remains to verify that the $n\times n$ block  $\Im\mathcal{N}_{ij}$  is negative definite. This can be easily verified using \eqref{Prhocond} and repeating the same steps  followed to discuss the positivity of   $\calg_{ij}$.  
 This conclusion remains valid also for non-vanishing axions. Indeed, \eqref{calntrCY} implies that 
\be\label{imcalntrCY} 
\Im\caln_{IJ}({\bm s},{\bm a})=\big[\mathsf{A}^{-1{\rm t}}({\bm a})\Im\caln({\bm s},{\bm 0})\mathsf{A}^{-1}({\bm a})\big]_{IJ}\,.
\ee
 Since the matrix  $\mathsf{A}({\bm a})$ is real and invertible, see \eqref{pertsympl0a}, negative definiteness is preserved.  
 
In summary, the conditions \eqref{Prhocond} are necessary and sufficient
for the two-derivative vector-multiplet EFT to be locally well defined
in field space, and therefore must  hold along the saxionic domain $\Delta$.


\section{Classical shift invariance}
\label{app:shiftinv}

In this appendix we prove that \eqref{N=2prep} is the most general prepotential that gives a theory classically invariant under the axion shift symmetries \eqref{axionshift}. As already mentioned in Section \ref{sec:4dmodels}, this happens if and only if   $(X^I,\calf_J)$ transforms under the action of a symplectic matrix $\cals\in{\rm Sp}(2n+2,\mathbb{R})$, as discussed for instance in  \cite{deWit:2001pz,Freedman:2012zz}. 

In order to prove it, we can consider an infinitesimal axion shift $\delta t^i=\delta\alpha^i$ and require that it corresponds to infinitesimal symplectic rotation 
\be\label{infcals} 
\cals(\delta{\bm\alpha})\simeq \mathds{1}+T\quad,\quad T\equiv \left(\begin{array}{cc} \sfU & \sfV \\
\sfW & \sfY
\end{array}\right)\,,
\ee
of $(X^I,\calf_J)$. Namely
\be 
\delta X^I=\sfU^I{}_JX^J+\sfV^{IJ}\calf_J\quad,\quad \delta\calf_I=\sfW_{IJ}X^J+\sfY_I{}^J\calf_J\,,
\ee
with constant matrices 
\be 
\sfU^I{}_J=-\sfY^J{}_I\quad,\quad \sfV^{IJ}=\sfV^{JI}\quad,\quad \sfW_{IJ}=\sfW_{JI}\,.
\ee
By matching the infinitesimal version of \eqref{axionshift}, $\delta X^0=0$ and $\delta X^i=\delta\alpha^i X^0$, one immediately concludes that 
\be 
\sfV^{IJ}=0
\ee
and 
\be 
\sfU^I{}_J=-\sfY^J{}_I=\delta^0_J\,\delta^I_j\,\delta\alpha^j\,.
\ee
In order to check the infinitesimal symmetry, we should then verify that
\be 
\delta\calf_I=\sfW_{IJ}X^J-\sfU^J{}_I\calf_J=\sfW_{IJ}X^J-\delta_I^0\,\delta\alpha^j\calf_j\,,
\ee
for some ($\delta\alpha^i$-dependent) choice of  the constants $\sfW_{IJ}=\sfW_{JI}$, where 
\be 
\delta\calf_I=\calf_{IJ}\delta X^J=\calf_{Ij}\delta\alpha^j\, X^0\,.
\ee
We must therefore impose the conditions
\be\label{condsymm} 
\boxed{\calf_{ij}\delta\alpha^j\, X^0=\sfW_{iJ}X^J\quad,\quad \calf_{0i}\delta\alpha^i\, X^0+\calf_i\delta\alpha^i=\sfW_{0I}X^I}\,,
\ee
which should hold for any $\delta\alpha^i\in\mathbb{R}$, for some choice of $\sfW_{IJ}$.

Taking the derivatives with respect to $X^k$ of the first condition in \eqref{condsymm} we get
\be 
\calf_{ijk}\delta\alpha^j X^0=\sfW_{ik}\,.
\ee
Since $\delta\alpha^i$ is arbitrary and $\sfW_{ij}$ are constant, $\calf_{ijk}$ must necessarily take the form
\be\label{Fijk} 
\calf_{ijk}=-\frac1{X^0}\kappa_{ijk}\,,
\ee
for some real constants $\kappa_{ijk}$, which also determine $\sfW_{ij}=-\kappa_{ijk}\delta\alpha^k$. 

Taking now the derivative with respect to $X^0$ of the first condition in \eqref{condsymm}, we get 
\be 
\calf_{ij0}\delta\alpha^j X^0+\calf_{ij}\delta\alpha^j=\sfW_{i0}\,.
\ee
On the other hand $\calf_{ij0}X^0=-\calf_{ijk}X^k$, since $\calf_{ij}$ is homogeneous of degree-0. Therefore, by using \eqref{Fijk}, we get 
\be 
\frac{1}{X^0}\kappa_{ijk}X^k\delta\alpha^j +\calf_{ij}\delta\alpha^j=\sfW_{i0}\,.
\ee
Using again the fact that $\delta\alpha^j$ is arbitrary, we conclude that
\be\label{calfij} 
\calf_{ij}=-\frac{1}{X^0}\kappa_{ijk}X^k+y_{ij}\,,
\ee
for some real constants $y_{ij}$. Furthermore, $\sfW_{i0}=y_{ij}\delta\alpha^j$.  

Let us now focus on $\calf_{0i}$. By using \eqref{calfij} we get the differential equation
\be\label{diffeq} 
\frac{\del\calf_{0i}}{\del X^j}=\frac{\del\calf_{ij}}{\del X^0}=\frac1{(X^0)^2}\kappa_{ijk} X^k\,.
\ee
which can be immediately integrated into
\be\label{calfi0} 
\calf_{0i}=\frac1{2(X^0)^2}\kappa_{ijk} X^jX^k+y_{0i}\,,
\ee
for some integration constants $y_{0i}$,  which for the moment may be complex.\footnote{Just by integrating \eqref{diffeq}, $y_{0i}$  may a priori depend on $X^0$. However, by scale invariance, this dependence must be trivial.}

We can repeat precisely the same steps,  to determine $\calf_{00}$. Indeed,  using \eqref{calfi0}, we get the differential equation
\be 
\frac{\del\calf_{00}}{\del X^j}=\frac{\del\calf_{0j}}{\del X^0}=-\frac1{(X^0)^3}\kappa_{jkl} X^{k}X^{l}\,,
\ee
which can be immediately integrated into 
\be\label{calf00} 
\calf_{00}=-\frac{1}{3(X^0)^3}\kappa_{ijk}X^iX^jX^k+h_{00}\,.
\ee

Finally,  by using \eqref{calfi0}, \eqref{calf00} and the identity $\calf_i=\calf_{iJ}X^J$, the second condition in \eqref{condsymm} reduces to
\be 
2y_{0i}\delta\alpha^i X^0+y_{ij}\delta\alpha^i X^j=\sfW_{0J}X^J\,.
\ee
This gives  $\sfW_{i0}=\sfW_{0i}=y_{ij}\delta\alpha^j$, already found below \eqref{calfij}, and $\sfW_{00}=2y_{0i}\delta\alpha^{i}$. Note that, since  $\sfW_{00}$ and the arbitrary $\delta\alpha^j$ are real,  $y_{0i}$ must be real too. On the other hand, no further condition constrains the integration constant $h_{00}$ in \eqref{calf00}, which therefore can be written as 
\be 
h_{00}=y_{00}+\ii\rho\,.
\ee

Exploiting homogeneity, one can now easily conclude that the prepotential takes the form \eqref{N=2prep}, as it follows from  $\calf=\frac12\calf_{IJ}X^IX^J$, by using \eqref{calfij}, \eqref{calfi0} and \eqref{calf00}. As a further check, note also that by expanding \eqref{pertsympl0} to first order in $\delta\alpha^i$ around $\alpha^i=0$, as in \eqref{infcals}, we get precisely the matrices $\sfU,\sfV,\sfW$ and $\sfY$ found in this Appendix.


\section{Gauge invariance of non-invertible defects}
\label{app:non-minimal}

To unclutter the formulas, in this appendix we will adopt the index-free notation for the field strengths
\be 
F=\d A\equiv \{F^I=\d A^I\}\in \Omega^2_X\otimes  W_\mathbb{R}
\ee
where $W_\mathbb{R}\simeq \mathbb{R}^{n+1}$ and $\Omega^2_X$ refers to the space of two-forms on the spacetime manifold $X$.  We will use  a similar notation also for other forms taking values in $W_\mathbb{R}$ or the dual space $W^*_\mathbb{R}\simeq \mathbb{R}^{n+1}$. Furthermore,   we will keep  implicit the wedge products between differential forms.  Therefore, the interfaces \eqref{nonminWalpha0} and \eqref{nonminWm0} take the form
\be\label{nonminWalpha} 
\begin{aligned}
\calw_{\bm\alpha}=&\int\cald a\cald c\,\exp\left(-\frac{\ii}{4\pi}N({\bm\alpha})\oint_\Sigma  a^{\rm t}\tilde\sfP({\bm\alpha}) \d a+\frac\ii{2\pi}\oint_\Sigma c^{\rm t} \left[N({\bm\alpha}) \d a-F_{\text{\tiny L}}\right]\right)\\
&\int\cald b\exp\left(\frac\ii{2\pi}\oint_\Sigma b^{\rm t} \left[\sfE({\bm\alpha}) F_{\text{\tiny L}}-\sfM({\bm\alpha}) F_{\text{\tiny R}}\right]\right) \,,
\end{aligned}
\ee
and 
\be\label{nonminWm} 
\begin{aligned}
\calw_{\bf m}=&\exp\left(-\frac{\ii}{4\pi}\oint_\Sigma  A_\tL^{\rm t} \tilde\sfC({\bf m})F_\tL\right)\int\cald b\exp\left(\frac\ii{2\pi}\oint_\Sigma b^{\rm t} \left[F_{\text{\tiny L}}-\sfA({\bf m}) F_{\text{\tiny R}}\right]\right) \,,
\end{aligned}
\ee
respectively.

\subsection{Gluing conditions}

Let us first review in which sense \eqref{nonminWalpha} induces the symplectic rotation \eqref{bF} of the bulk field strengths \cite{Apruzzi:2025byj}. More explicitly, we would like to check that \eqref{nonminWalpha} induces the following gluing conditions
\begin{subequations} \label{gluecond}
\begin{align}
F_\tL|_\Sigma&=\sfA({\bm\alpha})F_\tR|_\Sigma\,,\label{glueconda}\\
G_\tL|_\Sigma&=\sfA^{-1{\rm t}}({\bm\alpha})G_\tR|_\Sigma+\sfC({\bm\alpha})F_\tR|_\Sigma\,. \label{gluecondb}
\end{align}
\end{subequations}

First of all notice that integrating out $b$ in \eqref{nonminWalpha} imposes the projection condition
\be 
\sfE({\bm\alpha}) F_{\text{\tiny L}}|_\Sigma=\sfM({\bm\alpha}) F_{\text{\tiny R}}|_\Sigma\,,
\ee
which, recalling \eqref{Afact}, implies \eqref{glueconda}. 

In order to reproduce \eqref{gluecondb}, we have to recall that the dual field strengths $G=\{G_I\}$ are defined 
by the variation  
\be 
\delta_F\call=\frac1{2\pi} G_I\wedge \delta F^I\,, 
\ee
of the Lagrangian density with respect of the field strengths $F^I$. 
Therefore, extremizing the bulk+interface action  with respect to the bulk gauge fields, we get the following constraints localized on $\Sigma$:
\be\label{Gconstr} 
G_\tL|_\Sigma=\sfE^{\rm t}({\bm\alpha})\d b+\d c\quad,\quad G_\tR|_\Sigma=\sfM^{\rm t}({\bm\alpha})\d b\quad\Rightarrow\quad G_\tL|_\Sigma= \sfA^{-1{\rm t}}({\bm\alpha})G_\tR|_\Sigma+\d c\,,
\ee
where we have again used \eqref{Afact}. 
On the other hand, the Gaussian path integral in the first line of \eqref{nonminWalpha} reduces to the sum of saddle contributions, multiplied by a common overall one-loop factor. The saddle conditions imply that
\be 
N({\bm\alpha}) \d a=F_{\text{\tiny L}}|_\Sigma\quad,\quad      \tilde\sfP({\bm\alpha}) \d a= \d c\quad\Rightarrow\quad \d c=N^{-1}({\bm\alpha})\tilde\sfP({\bm\alpha})F_{\text{\tiny L}}|_\Sigma\,.
\ee
Combining the latter identity with \eqref{tildeC} and \eqref{gluecond}, we get $\d c=\sfC({\bm\alpha})F_{\text{\tiny R}}|_\Sigma$. By  plugging it  in  \eqref{Gconstr}, we finally obtain  \eqref{gluecondb}.

\subsection{Invariance under integral shifts}

We would like to prove \eqref{commcond2}. Denoting by $f\equiv\d a$ the field strength of $a$, we start by computing the fusions
\be\label{calw1}
\begin{aligned}
\calw_{\bm\alpha}\times \calw_{\bf m}&= \int\cald a\cald c\,\exp\left(-\frac{\ii}{4\pi}N({\bm\alpha})\oint_\Sigma  a^{\rm t}\tilde\sfP({\bm\alpha}) f+\frac\ii{2\pi}\oint_\Sigma c^{\rm t} \left[N({\bm\alpha}) f-F_{\text{\tiny L}}\right]\right)\\
&\exp\left(-\frac{\ii}{4\pi}\oint_\Sigma  A_\tR^{\rm t}(\sfA^{\rm t}\tilde\sfC\sfA)({\bf m}) F_\tR\right)\int\cald b\exp\left(\frac\ii{2\pi}\oint_\Sigma b^{\rm t} \left[\sfE({\bm\alpha})F_{\text{\tiny L}}-\sfM({\bm\alpha})\sfA({\bf m}) F_{\text{\tiny R}}\right]\right)\,,
\end{aligned}
\ee
and 
\be\label{calw2}
\begin{aligned}
 \calw_{\bf m}\times \calw_{\bm\alpha}&= \int\cald a\cald c\,\exp\left(-\frac{\ii}{4\pi}N({\bm\alpha})\oint_\Sigma  a^{\rm t}\tilde\sfP({\bm\alpha}) f+\frac\ii{2\pi}\oint_\Sigma c^{\rm t} \left[N({\bm\alpha}) f-\sfA^{-1}({\bf m})F_{\text{\tiny L}}\right]\right)\\
&\exp\left(-\frac{\ii}{4\pi}\oint_\Sigma  A_\tL^{\rm t}\tilde\sfC({\bf m}) F_\tL\right)\int\cald b\exp\left(\frac\ii{2\pi}\oint_\Sigma b^{\rm t} \left[\sfE({\bm\alpha})\sfA^{-1}({\bf m})F_{\text{\tiny L}}-\sfM({\bm\alpha}) F_{\text{\tiny R}}\right]\right)\,.
\end{aligned}
\ee

Notice that 
\be\label{UEM}
\begin{aligned}
&\sfE({\bm\alpha})\sfA({\bf m})=\sfU\sfE({\bm\alpha})\quad,\quad \sfM({\bm\alpha})\sfA({\bf m})=\sfU\sfM({\bm\alpha})\\
&\sfE({\bm\alpha})\sfA^{-1}({\bf m})=\sfU^{-1}\sfE({\bm\alpha})\quad,\quad \sfM({\bm\alpha})\sfA^{-1}({\bf m})=\sfU^{-1}\sfM({\bm\alpha})
\end{aligned}
\ee
where $\sfU$ is the unimodular matrix 
\be 
\mathsf{U}^I{}_J({\bm\alpha},{\bf m})=\left(\begin{array}{cc}\mathsf{U}^0{}_0 & \mathsf{U}^0{}_j\\
\mathsf{U}^i{}_0 & \mathsf{U}^i{}_j
\end{array}\right)=\left(\begin{array}{cc}1 & 0\\
m^ip^i & \delta^i{}_j
\end{array}\right)
\ee
In \eqref{calw2} we can  redefine 
\be 
 b\rightarrow \sfU^{\rm t}b\quad,\quad a\rightarrow \sfA^{-1}({\bf m})a\quad,\quad   c\rightarrow \sfA^{{\rm t}}({\bf m})c\,, \,,
\ee
 and  rewrite it as follows \be\label{calw3}
\begin{aligned}
\calw_{\bf m}\times \calw_{\bm\alpha}&= \int\cald a\cald c\,\exp\left(-\frac{\ii}{4\pi}N({\bm\alpha})\oint_\Sigma  a^{\rm t}\sfA^{-1{\rm t}}({\bf m})\tilde\sfP({\bm\alpha}) \sfA^{-1}({\bf m})f+\frac\ii{2\pi}\oint_\Sigma c^{\rm t} \left[N({\bm\alpha}) f-F_{\text{\tiny L}}\right]\right)\\
&\exp\left(-\frac{\ii}{4\pi}\oint_\Sigma  A_\tL^{\rm t}\tilde\sfC({\bf m}) F_\tL\right)\int\cald b\exp\left(\frac\ii{2\pi}\oint_\Sigma b^{\rm t} \left[\sfE({\bm\alpha})F_{\text{\tiny L}}-\sfM({\bm\alpha}) \sfA({\bf m})F_{\text{\tiny R}}\right]\right)
\end{aligned}
\ee

We should compare \eqref{calw1} and \eqref{calw3}. It is clear that, by integrating out  the Lagrange multiplier $b_I$ and $c_I$, both interfaces give the same conditions. These are,  respectively,
\begin{subequations} \label{Wcond1} 
\begin{align}
\sfE({\bm\alpha})A_\tL|_\Sigma&=\sfM({\bm\alpha})\sfA({\bf m})A_\tR|_\Sigma\,,\label{Wcond1a}\\
A_\tL|_{\Sigma}&= N({\bm\alpha})a\,,\label{Wcond1b}
\end{align}
\end{subequations}
This implies the equivalence of the gluing conditions for $A_\tL|_\Sigma$ and $A_\tR|_\Sigma$ imposed by \eqref{calw1} and \eqref{calw3}. Note that \eqref{Wcond1} are implemented by the insertion  of the corresponding delta-functions 
\be\label{deltaAa} 
\delta\big[\sfE({\bm\alpha})A_\tL|_\Sigma-\sfM({\bm\alpha})\sfA({\bf m})A_\tR|_\Sigma\big]\delta\big[ A_\tL|_{\Sigma}-N({\bm\alpha})a\big]\,, 
\ee
in the path integral.

Our aim is now to establish the complete  identification of \eqref{calw1} and \eqref{calw3}. First note  the following identities
\be\label{tildeCsplit} 
\tilde\sfC({\bm\alpha}+{\bf m})=\tilde\sfC({\bf m})+\sfA^{-1{\rm t}}({\bf m})\tilde\sfC({\bm\alpha})\sfA^{-1}({\bf m})=\tilde\sfC({\bm\alpha})+\sfA^{-1{\rm t}}({\bm\alpha})\tilde\sfC({\bf m})\sfA^{-1}({\bm\alpha})\,.
\ee  
Together with  $\sfE({\bm\alpha}+{\bf m})=\sfE({\bm\alpha})$, the first identity \eqref{tildeCsplit} implies that  $N({\bm\alpha}+{\bf m})=N({\bm\alpha})$. In turn, combining this observation with  \eqref{tildePdef2} and   \eqref{tildeCsplit}, we get the identities 
\be\label{tildePsplit}
\begin{aligned} 
\tilde\sfP({\bm\alpha}+{\bf m})&=\tilde\sfP({\bm\alpha})+N({\bm\alpha})\sfA^{-1{\rm t}}({\bm\alpha})\tilde\sfC({\bf m})\sfA^{-1}({\bm\alpha})\\
&=\sfA^{-1{\rm t}}({\bf m})\tilde\sfP({\bm \alpha})\sfA^{-1}({\bf m})+N({\bm\alpha})\tilde\sfC({\bf m})\,.
\end{aligned}
\ee

 By using the first identity in \eqref{tildePsplit}, we can rewrite \eqref{calw1} as follows
\be\label{calw1rew}
\begin{aligned}
\calw_{\bm\alpha}\times \calw_{\bf m}=&\, \int\cald a\cald c\,\exp\left(-\frac{\ii}{4\pi}N({\bm\alpha})\oint_\Sigma  a^{\rm t}\tilde\sfP({\bm\alpha}+{\bf m}) f+\frac\ii{2\pi}\oint_\Sigma c^{\rm t} \left[N({\bm\alpha}) f-F_{\text{\tiny L}}\right]\right)\\
&\exp\left(\frac{\ii}{4\pi}N^2({\bm\alpha})\oint_\Sigma  a^{\rm t}\sfA^{-1{\rm t}}({\bm\alpha})\tilde\sfC({\bf m})\sfA^{-1}({\bm\alpha}) f-\frac{\ii}{4\pi}\oint_\Sigma  A_\tR^{\rm t}(\sfA^{\rm t}\tilde\sfC\sfA)({\bf m}) F_\tR\right)\\
&\int\cald b\exp\left(\frac\ii{2\pi}\oint_\Sigma b^{\rm t} \left[\sfE({\bm\alpha})F_{\text{\tiny L}}-\sfM({\bm\alpha})\sfA({\bf m}) F_{\text{\tiny R}}\right]\right)
\end{aligned}
\ee
The first term in the second line of  \eqref{calw1rew} is well defined thanks to the second condition in \eqref{tildePdef2}. 
Note that the second condition also implies that all
 the matrices 
\be\label{factcond} 
N({\bm\alpha})\sfE^{-1}({\bm\alpha})\,,\ N({\bm\alpha})\sfM^{-1}({\bm\alpha})\,,\  N({\bm\alpha})\sfA({\bm\alpha})\,,\ N({\bm\alpha})\sfA^{-1}({\bm\alpha})\,,
\ee
 have integral entries.
Note now that the projection conditions \eqref{Wcond1} imply in particular that\footnote{For our purposes, we can assume that the bulk torsion is trivial, which in turn assures  that possible torsion corrections to \eqref{aArel} vanish. }
\be\label{aArel} 
N({\bm\alpha})\sfA^{-1}({\bm\alpha})a=\sfA({\bf m})A_\tR|_\Sigma\,.
\ee
The delta functions  \eqref{deltaAa} imply that we can use this identity inside the path integral. Therefore the first term in the second line of  \eqref{calw1rew}   precisely cancels the second term in the second line.  Therefore, \eqref{calw1rew} reduces to   
\be\label{calw1rew2}
\begin{aligned}
\calw_{\bm\alpha}\times \calw_{\bf m}=&\, \int\cald a\cald c\,\exp\left(-\frac{\ii}{4\pi}N({\bm\alpha})\oint_\Sigma  a^{\rm t}\tilde\sfP({\bm\alpha}+{\bf m}) f+\frac\ii{2\pi}\oint_\Sigma c^{\rm t} \left[N({\bm\alpha}) f-F_{\text{\tiny L}}\right]\right)\\
&\int\cald b\exp\left(\frac\ii{2\pi}\oint_\Sigma b^{\rm t} \left[\sfE({\bm\alpha})F_{\text{\tiny L}}-\sfM({\bm\alpha})\sfA({\bf m}) F_{\text{\tiny R}}\right]\right)
\end{aligned}
\ee

Similarly, by using the second identity  in  \eqref{tildePsplit}  we can rewrite  \eqref{calw3} as follows  
\be\label{calw3rew}
\begin{aligned}
\calw_{\bf m}\times \calw_{\bm\alpha}=&\, \int\cald a\cald c\,\exp\left(-\frac{\ii}{4\pi}N({\bm\alpha})\oint_\Sigma  a^{\rm t}\tilde\sfP({\bm\alpha}+{\bf m}) f+\frac\ii{2\pi}\oint_\Sigma c^{\rm t} \left[N({\bm\alpha}) f-F_{\text{\tiny L}}\right]\right)\\
&\exp\left(\frac{\ii}{4\pi}N^2({\bm\alpha})\oint_\Sigma  a^{\rm t}\tilde\sfC({\bf m}) f-\frac{\ii}{4\pi}\oint_\Sigma  A_\tL^{\rm t}\tilde\sfC({\bf m}) F_\tL\right)\\
&\int\cald b\exp\left(\frac\ii{2\pi}\oint_\Sigma b^{\rm t} \left[\sfE({\bm\alpha})F_{\text{\tiny L}}-\sfM({\bm\alpha})\sfA({\bf m}) F_{\text{\tiny R}}\right]\right)\\
&=\,\, \int\cald a\cald c\,\exp\left(-\frac{\ii}{4\pi}N({\bm\alpha})\oint_\Sigma  a^{\rm t}\tilde\sfP({\bm\alpha}+{\bf m}) f+\frac\ii{2\pi}\oint_\Sigma c^{\rm t} \left[N({\bm\alpha}) f-F_{\text{\tiny L}}\right]\right)\\
&\int\cald b\exp\left(\frac\ii{2\pi}\oint_\Sigma b^{\rm t} \left[\sfE({\bm\alpha})F_{\text{\tiny L}}-\sfM({\bm\alpha})\sfA({\bf m}) F_{\text{\tiny R}}\right]\right)
\end{aligned}
\ee
where, in the second identity, we have used the projection condition \eqref{Wcond1b}. 

Equations \eqref{calw1rew2}
and \eqref{calw3rew} make fully manifest the identification of the interfaces $\calw_{\bm\alpha}\times \calw_{\bf m}$ and  $\calw_{\bf m}\times \calw_{\bm\alpha}$. Actually, recalling \eqref{nonminWalpha} and the identity $\sfE({\bm\alpha}+{\bf m})=\sfE({\bm\alpha})$, and observing that $\sfM({\bm\alpha}+{\bf m})=\sfM({\bm\alpha})\sfA({\bf m})$, these interfaces coincide with  $\calw_{{\bm\alpha}+{\bf m}}$. We have therefore proved \eqref{commcond2}. 

\section{Bounding the mirror map along the removed ray}
\label{app:cut}

In this appendix we describe the proof of the bound \eqref{one-modulus-sharp-bound}, which in Section~\ref{sec:one-modulus-examples} is obtained numerically, and of the limit \eqref{one-modulus-endpoint}. The logic is the following. The endpoint value \eqref{one-modulus-endpoint} alone does not establish a lower bound on $s$. For this, we also use the continued solutions to bound the operator $\xi$ on both sides of the ray $[1,\infty)$, that is, of the branch cut of Section~\ref{sec:one-modulus-examples}. We show that, in all seven examples,
\be\label{one-modulus-cut-bound}
\big|\xi(R\pm\ii\varepsilon)\big|
<e^{-\pi\cot(\pi\nu_1)}\,,\qquad 1\leq R<\infty\,, \qquad \varepsilon \rightarrow 0,
\ee
including the finite limit at the conifold singularity. Since $|\xi|=e^{-2\pi s}$, this is the statement that $s>s_{\rm min}$ on the two sides of the ray. The argument is computer-assisted. The difference $s-\Im t_\infty$ on the ray is first expressed as an explicit quadratic form in three positive functions of $1/R$, which can be shown to be increasing. The positivity of this quadratic form on the entire interval $0\leq1/R\leq1$ is then reduced to a finite number of inequalities, which are checked numerically in a way that keeps track of all the rounding errors and of all the terms omitted in the series expansions, so that the result is rigorous. The list of inequalities and of the bounds obtained is discussed below. Together with the uniform limit \eqref{one-modulus-endpoint}, the boundary estimate \eqref{one-modulus-cut-bound} controls $|\xi|$ everywhere on $\cald$: a holomorphic function cannot have a larger modulus in the interior than on the boundary.

The appendix is organized as follows. In Appendix~\ref{app:zeros} we show that $\varpi_0$ has no zeros, so that $\xi$ is holomorphic on $\cald$. In Appendix~\ref{app:infinity} we express $t$ in terms of the solutions around $z=\infty$, and we obtain the limit \eqref{one-modulus-endpoint}. The estimate \eqref{one-modulus-cut-bound} is proven in the following three sections: in Appendix~\ref{app:quadratic} it is reduced to the positivity of a function $F$ of three ratios of solutions; in Appendix~\ref{app:monotonicity} we show that these ratios increase along the ray, and we bound the series which define them; in Appendix~\ref{app:positivity} we use these two facts to reduce the positivity of $F$ to finitely many inequalities, which are verified with a rigorous control of the errors. Finally, in Appendix~\ref{app:interior} the bound is extended from the ray to the whole of $\cald$.

Throughout, $0<\nu_1<\nu_2<\nu_3<\nu_4<1$ are distinct rational numbers with $\sum_j\nu_j=2$; for the seven models of Table~\ref{table:one-modulus-bounds} they have the form $\{\nu_1,\nu_2,1-\nu_2,1-\nu_1\}$, with $\nu_1\leq\frac14$. We write $s_{\rm min}=\frac12 h_1$, where $h_j\equiv\cot(\pi\nu_j)$, so that $h_1>h_2>h_3>h_4$.

\subsection{Absence of zeros of $\varpi_0$}
\label{app:zeros}

For the examples at hand, $\varpi_0$ has no zeros on $\cald$, including the two sides of the removed ray, and $\xi$ extends holomorphically to $z=0$, with $\xi(0)=0$. One way to see the absence of zeros is to express $\varpi_0$ as an integral with positive weights of $(1-zT)^{-\nu_1}$, with $0<T<1$, namely $T=x_2x_3x_4$:
\be\label{one-modulus-euler}
\varpi_0(z)=\int_{[0,1]^3}\d\beta(x_2)\,\d\beta(x_3)\,\d\beta(x_4)\,\big(1-z\,x_2x_3x_4\big)^{-\nu_1}\,,\qquad
\d\beta(x_j)=\frac{x_j^{\nu_j-1}(1-x_j)^{-\nu_j}\,\d x_j}{\Gamma(\nu_j)\Gamma(1-\nu_j)}\,.
\ee
Since $\nu_1<\frac12$, every such integrand has a strictly positive real part on $\cald$ and on both sides of the ray, and so does $\varpi_0$. Indeed, for $z\in\cald$ and $0<T<1$ the number $1-zT$ is neither zero nor real and negative, so that the phase of $(1-zT)^{-\nu_1}$ is smaller than $\pi\nu_1<\frac\pi2$ in absolute value; on the two sides of the ray it is at most $\pi\nu_1$. Since $\varpi_0$ does not vanish, the ratio $B/\varpi_0$ in \eqref{one-modulus-coordinate} is holomorphic on $\cald$, and so is $\xi$.

\subsection{Behavior at $z=\infty$}
\label{app:infinity}

Near $z=\infty$, the differential equation \eqref{one-modulus-period-equation} has four solutions which behave as $z^{-\nu_j}$, $j=1,\ldots,4$, each multiplied by a power series in $1/z$. Since the exponents $\nu_j$ are distinct, no logarithms appear. The large-volume solutions $\varpi_0$ and $\varpi_1$ are linear combinations of these four solutions, with coefficients which can be computed from a standard contour-integral representation of $\varpi_0$ \cite[\S16.8]{DLMF}. One finds, for $|z|>1$ and $z\in\cald$,
\be\label{app:barnes}
\varpi_0(z)=\sum_{j=1}^4 w_j(z)\,,\qquad
t(z)=\frac{\sum_{j=1}^4 G_j\,w_j(z)}{\sum_{j=1}^4 w_j(z)}\,,\qquad
G_j=\frac12+\frac{\ii}{2}\,h_j\,,
\ee
with
\be\label{app:wj}
w_j(z)=\gamma_j\,(-z)^{-\nu_j}\,H_j(1/z)\,,\qquad
\gamma_j=\frac{\prod_{k\neq j}\Gamma(\nu_k-\nu_j)}{\Gamma(1-\nu_j)^3\prod_{k\neq j}\Gamma(\nu_k)}\,,
\ee
where $H_j(v)=\sum_{n\geq0}f_{j,n}v^n$ is the hypergeometric series with coefficients
\be\label{app:fjn}
f_{j,n}=\frac{(\nu_j)_n^{\,4}}{n!\,\prod_{k\neq j}(1+\nu_j-\nu_k)_n}\,,\qquad
(a)_n\equiv a(a+1)\cdots(a+n-1)=\frac{\Gamma(a+n)}{\Gamma(a)}\,,
\ee
so that $f_{j,0}=1$ and
\be\label{app:recursion}
\frac{f_{j,n+1}}{f_{j,n}}=\frac{P_j(n)}{Q_j(n)}\,,\qquad
P_j(n)=(n+\nu_j)^4\,,\qquad
Q_j(n)=(n+1)\prod_{k\neq j}(n+1+\nu_j-\nu_k)\,.
\ee
All the coefficients $f_{j,n}$ are positive and, since $\sum_k\nu_k=2$, the asymptotic behavior of the Gamma functions in \eqref{app:fjn} gives $f_{j,n}\simeq K_j/n^2$ for large $n$, with $K_j\equiv\prod_{k\neq j}\Gamma(1+\nu_j-\nu_k)/\Gamma(\nu_j)^4$. Hence the series $H_j(v)$ converge for $|v|\leq1$, including the mirror conifold point $v=1$. In \eqref{app:wj}, $(-z)^{-\nu_j}$ is defined with the principal branch, which is continuous across the negative real axis, and the corresponding branch of $t$ is the one which is continuous in the upper half-plane, as in the definition \eqref{one-modulus-domain} of $\cald$. Since all the differences $\nu_k-\nu_j$ lie in $(-1,1)$, the constants $\gamma_j$ are real, with sign $(-1)^{j-1}$. As $|z|\rightarrow\infty$ the term $w_1$ dominates, and \eqref{app:barnes} gives $t\rightarrow G_1$ uniformly in the direction of approach, which is \eqref{one-modulus-endpoint}. Correspondingly, $\xi=e^{2\pi\ii t}\rightarrow e^{2\pi\ii G_1}=-e^{-\pi h_1}$, whose modulus is $e^{-2\pi s_{\rm min}}$.

\subsection{Reduction to a quadratic form}
\label{app:quadratic}

We now turn to the estimate \eqref{one-modulus-cut-bound} on the ray. Since $G_j-G_1=\frac{\ii}{2}(h_j-h_1)$, the formula \eqref{app:barnes} for $t$ can be written as
\be\label{app:deviation}
t-t_\infty=\frac{\ii}{2}\,\frac{\sum_{j=2}^4(h_j-h_1)\,u_j}{1+\sum_{j=2}^4u_j}\,,\qquad u_j\equiv\frac{w_j}{w_1}\,,
\ee
which isolates the deviation of $t$ from its endpoint value in terms of the three subleading solutions, measured in units of the dominant one. Taking the imaginary part,
\be\label{app:E}
s-s_{\rm min}=\frac{E}{2\,\big|1+\sum_{j=2}^4u_j\big|^2}\,,\qquad
E\equiv\Re\Big[\sum_{j=2}^4(h_j-h_1)\,u_j\Big(1+\sum_{k=2}^4\overline{u}_k\Big)\Big]\,.
\ee
Note that the coefficients $h_j-h_1$ are all negative: if the $u_j$ were positive numbers, $t$ would be a weighted average of the $G_j$ and $s$ would lie {\em below} $s_{\rm min}$. The phases of the $u_j$ are therefore essential. On the upper side of the removed ray, $z=R+\ii0$ with $R\geq1$, we have $(-z)^{-\nu_j}=R^{-\nu_j}e^{\ii\pi\nu_j}$, so that
\be\label{app:uj}
u_j=(-1)^{j-1}\,r_j\,e^{\ii\pi(\nu_j-\nu_1)}\,,\qquad r_j\equiv\frac{A_j}{A_1}\,,\qquad A_j(v)\equiv|\gamma_j|\,v^{\nu_j}H_j(v)>0\,,\qquad v=\frac1R\in[0,1]\,.
\ee
The phases are constant along the ray, and $E$ is a quadratic polynomial in the three positive functions $r_2$, $r_3$, $r_4$, with coefficients which are explicit trigonometric expressions of the $\nu_j$. All the $r_j$ vanish at $v=0$, and the leading term for small $v$ is $E\simeq(h_1-h_2)\,r_2\cos\pi(\nu_2-\nu_1)>0$: this is why $s$ approaches $s_{\rm min}$ from above. In order to control the whole ray, we factor out this leading behavior and introduce
\be\label{app:ratios}
b=r_2=\frac{A_2}{A_1}\,,\qquad c=\frac{r_3}{r_2}=\frac{A_3}{A_2}\,,\qquad d=\frac{r_4}{r_2}=\frac{A_4}{A_2}\,,
\ee
in terms of which $E=b\,F(b,c,d)$, with
\be\label{app:F}
\begin{aligned}
F(b,c,d)=\,&k_{12}+k_{13}\,c+k_{14}\,d\\
&+b\Big[(h_2-h_1)+(h_3-h_1)\,c^2+(h_4-h_1)\,d^2+k_{23}\,c+k_{24}\,d+k_{34}\,cd\Big]\,,
\end{aligned}
\ee
and
\be\label{app:kjk}
k_{jk}=(-1)^{j+k}\,(h_j+h_k-2h_1)\cos\pi(\nu_k-\nu_j)\,,\qquad j<k\,.
\ee
For the seven models, whose exponents have the form $\{\nu_1,\nu_2,1-\nu_2,1-\nu_1\}$, one has $h_3=-h_2$ and $h_4=-h_1$, and the coefficients of \eqref{app:F} become
\be\label{app:ksigns}
\begin{aligned}
&h_2-h_1<0\,,\qquad h_3-h_1=-(h_1+h_2)<0\,,\qquad h_4-h_1=-2h_1<0\,,\\
&k_{12}=(h_1-h_2)\cos\pi(\nu_2-\nu_1)>0\,,\qquad k_{34}=(3h_1+h_2)\cos\pi(\nu_2-\nu_1)>0\,,\\
&k_{14}=-2h_1\cos2\pi\nu_1\leq0\,,\qquad k_{23}=-2h_1\cos2\pi\nu_2\geq0\,,\\
&k_{13}=(h_1+h_2)\cos\pi(\nu_1+\nu_2)\,,\qquad k_{24}=(3h_1-h_2)\cos\pi(\nu_1+\nu_2)\,,
\end{aligned}
\ee
where we used $\nu_1\leq\frac14\leq\nu_2$ and $\nu_2-\nu_1<\frac12$. Note that all these coefficients are constants, fixed by the exponents: along the ray, $F$ depends on $v$ only through the three ratios $b$, $c$, $d$. In particular, the overall normalization of the solutions $w_j$ drops out, as it must, since $t$ is a ratio of periods. The last two coefficients have the sign of $\cos\pi(\nu_1+\nu_2)$, which is negative for $Y_5$ and $Y_{3,4}$, positive for $Y_{10}$ and $Y_{4,6}$, and zero for $Y_6$, $Y_8$ and $Y_{2,12}$. Since $b>0$ for every finite $R$, the inequality $s>s_{\rm min}$ on the upper side of the ray, that is \eqref{one-modulus-cut-bound}, is equivalent to $F>0$ for $0<v\leq1$, and $F(0,0,0)=k_{12}=(h_1-h_2)\cos\pi(\nu_2-\nu_1)>0$ is the positive leading term found above. On the lower side of the ray, the reality of the coefficients of \eqref{one-modulus-period-equation} implies $t(\bar z)=-\overline{t(z)}$ up to integers, so that $s$ takes the same values and no separate argument is needed.

We have thus reduced the problem to showing that the polynomial $F$ of \eqref{app:F} is positive for $0<v\leq1$. This cannot be done by inspection. The coefficients \eqref{app:ksigns} have both signs -- the diagonal ones are all negative -- and the ratios are not small near the mirror conifold point: for the quintic, $b\simeq0.96$, $c\simeq0.38$ and $d\simeq0.03$ at $v=1$. Numerically, $F$ is found to decrease along the ray, from $F=k_{12}$ at $z=\infty$ to its smallest value at the mirror conifold point, where $F\simeq0.19$ for the quintic. We turn this into a proof in two steps. First, we show analytically that $b$, $c$ and $d$ are increasing functions of $v$: on any interval $u\leq v\leq v'$ their values are then confined between their values at $u$ and at $v'$. Second, we split $[0,1]$ into a finite number of such intervals and, on each of them, we bound $F$ from below by inserting these ranges into \eqref{app:F}, taking the worst case term by term. This gives a lower bound on $F$ over the whole interval which involves only the values of $b$, $c$, $d$ at its endpoints, that is, finitely many numbers; these can be evaluated with a rigorous control of the error, as explained below. If the lower bound is positive, $F>0$ on that interval. The two steps are described in the next two subsections.

\subsection{Monotonicity of the ratios and bounds on the series}
\label{app:monotonicity}

The ratios \eqref{app:ratios} are increasing functions of $v$ on $[0,1]$, vanishing at $v=0$. To see this, consider two power series with positive coefficients, $A(v)=\sum_na_nv^n$ and $B(v)=\sum_nb_nv^n$, and suppose that the ratio $a_n/b_n$ of their coefficients increases with $n$. Then $A/B$ is an increasing function of $v$. Indeed, the numerator of its derivative is
\be\label{app:lemma}
A'B-AB'=\sum_{m>n}(m-n)\big(a_mb_n-a_nb_m\big)v^{m+n-1}
=\sum_{m>n}(m-n)\,b_mb_n\Big(\frac{a_m}{b_m}-\frac{a_n}{b_n}\Big)v^{m+n-1}\geq0\,.
\ee
We apply this to $A=H_j$ and $B=H_i$. The polynomials $P_j$ and $Q_j$ in \eqref{app:recursion} give the ratio of two consecutive coefficients of $H_j$, and therefore
\be
\frac{f_{j,n+1}/f_{i,n+1}}{f_{j,n}/f_{i,n}}=\frac{P_j(n)\,Q_i(n)}{P_i(n)\,Q_j(n)}\,:
\ee
the ratio $f_{j,n}/f_{i,n}$ increases with $n$ provided the polynomial $P_j(n)Q_i(n)-P_i(n)Q_j(n)$ is positive for all integers $n\geq0$. This is a polynomial of degree six in $n$ with rational coefficients, which can be computed exactly. For the three pairs $(j,i)=(2,1),(3,2),(4,2)$ and for all seven models, all its coefficients turn out to be non-negative and its constant term positive, which is more than enough. Hence $H_2/H_1$, $H_3/H_2$ and $H_4/H_2$ are increasing on $[0,1]$. Finally, by \eqref{app:uj} and \eqref{app:ratios},
\be
b=\Big|\frac{\gamma_2}{\gamma_1}\Big|\,v^{\nu_2-\nu_1}\,\frac{H_2}{H_1}\,,\qquad
c=\Big|\frac{\gamma_3}{\gamma_2}\Big|\,v^{\nu_3-\nu_2}\,\frac{H_3}{H_2}\,,\qquad
d=\Big|\frac{\gamma_4}{\gamma_2}\Big|\,v^{\nu_4-\nu_2}\,\frac{H_4}{H_2}\,,
\ee
and since $\nu_1<\nu_2<\nu_3<\nu_4$ the power prefactors are increasing functions of $v$ vanishing at $v=0$. So are therefore $b$, $c$ and $d$.

The values of $b$, $c$, $d$ at the endpoints of an interval involve the series $H_j$, which cannot be summed exactly: we need two-sided bounds on them, in terms of their partial sums. We know from \eqref{app:fjn} that $n^2f_{j,n}\rightarrow K_j$. If the sequence $n^2f_{j,n}$ is increasing, then $f_{j,n}\leq K_j/n^2$ for all $n$; if it is decreasing for $n\geq N$, then $f_{j,n}\leq N^2f_{j,N}/n^2$ for $n\geq N$. Which of the two cases occurs is again decided by the sign of a polynomial: by \eqref{app:recursion},
\be
(n+1)^2f_{j,n+1}-n^2f_{j,n}=f_{j,n}\,\frac{\Delta_j(n)}{Q_j(n)}\,,\qquad
\Delta_j(n)\equiv(n+1)^2P_j(n)-n^2Q_j(n)\,,
\ee
so that $n^2f_{j,n}$ is increasing if $\Delta_j(n)\geq0$ for all $n\geq0$, and decreasing for $n\geq N$ if $\Delta_j(n)\leq0$ for all $n\geq N$. In the first case one checks that $\Delta_j$ has non-negative coefficients; in the second, that $-\Delta_j(n+N)$ has. One of the two checks succeeds for every $j$ and every model, and gives an explicit constant $L_j$ (equal to $K_j$ or to $N^2f_{j,N}$, respectively) such that $f_{j,n}\leq L_j/n^2$ for $n>N$, where $N$ is the order at which we truncate the series. Therefore, for $0\leq v\leq1$,
\be\label{app:tails}
S_j(v)\leq H_j(v)\leq S_j(v)+\frac{L_j}{N}\,v^{N+1}\,,\qquad S_j(v)=\sum_{n=0}^Nf_{j,n}\,v^n\,.
\ee
The lower bound is simply the partial sum; the upper bound adds a rigorous estimate of the omitted terms, obtained from $\sum_{n>N}v^n/n^2\leq v^{N+1}/N$.

As an illustration, consider the quintic, $\nu=(\frac15,\frac25,\frac35,\frac45)$, and the ratio $b=A_2/A_1$. The two series are
\be
H_1(v)=\sum_{n\geq0}f_{1,n}v^n=1+\frac{v}{120}+\frac{3v^2}{1400}+\ldots\,,\qquad
H_2(v)=\sum_{n\geq0}f_{2,n}v^n=1+\frac{2v}{45}+\frac{2401v^2}{178200}+\ldots\,,
\ee
with
\be
\frac{f_{1,n+1}}{f_{1,n}}=\frac{(n+\frac15)^4}{(n+1)(n+\frac25)(n+\frac35)(n+\frac45)}\,,\qquad
\frac{f_{2,n+1}}{f_{2,n}}=\frac{(n+\frac25)^4}{(n+1)(n+\frac35)(n+\frac45)(n+\frac65)}\,.
\ee
The ratio of the coefficients, $f_{2,n}/f_{1,n}=1,\ \frac{16}{3},\ 6.29,\ 6.68,\ 6.89,\ldots$, increases towards $K_2/K_1\simeq7.60$, as guaranteed by
\be
P_2(n)Q_1(n)-P_1(n)Q_2(n)=\frac{(n+1)(5n+3)(5n+4)(1250n^3+1000n^2+275n+26)}{5^7}\,,
\ee
and therefore $H_2/H_1$ increases with $v$. The polynomials $\Delta_1(n)=(n+1)(50n^2+21n+1)/625$ and $\Delta_2(n)=2(n+1)(125n^3+200n^2+88n+8)/625$ have non-negative coefficients, so that $n^2f_{j,n}$ increases to its limit and $L_j=K_j$, with $K_1\simeq0.00866$ and $K_2\simeq0.0658$. Truncating at $N=4$, the bounds \eqref{app:tails} at $v=\frac12$ give $1.00486\leq H_1(\frac12)\leq1.00493$ and $1.02662\leq H_2(\frac12)\leq1.02714$; with $|\gamma_2/\gamma_1|\simeq0.9024$ and $(\frac12)^{1/5}\simeq0.8706$, this encloses $b(\frac12)$ between $0.8026$ and $0.8031$. Five terms of the series thus determine the ratio to four digits, with a guaranteed error.

\subsection{Positivity of the quadratic form}
\label{app:positivity}

Consider an interval $[u,v']\subset[0,1]$ with rational endpoints. By \eqref{app:tails}, each of $H_j(u)$ and $H_j(v')$ lies between two explicitly computable numbers, and therefore so does each of $b$, $c$, $d$ at the two endpoints; by monotonicity, the lower bound at $u$ and the upper bound at $v'$ enclose the function on the whole interval. Inserting these three ranges in \eqref{app:F} and taking, in each term, the extreme value which makes it smallest, we obtain a number $F_{\min}[u,v']$ such that $F\geq F_{\min}[u,v']$ for all $u\leq v\leq v'$. If $F_{\min}[u,v']>0$ the interval is accepted. Otherwise, it is split in two halves and the procedure is repeated: on a shorter interval the ranges of $b$, $c$, $d$ are narrower, and the lower bound is closer to the actual minimum of $F$. The procedure terminates with a finite set of adjacent intervals covering $[0,1]$, including both endpoints, and a positive lower bound on $F$ on each of them. For the quintic, for instance, the four intervals $[0,\frac18]$, $[\frac18,\frac14]$, $[\frac14,\frac12]$ and $[\frac12,1]$ are accepted, with lower bounds $0.031$, $0.236$, $0.161$ and $0.021$ on $F$. The positivity of $F$ along the whole ray thereby follows from finitely many inequalities between explicit numbers.

A toy example may help to visualize the procedure. Suppose that we had a single increasing function $g$ on $[0,1]$, with $g(0)=0$ and $g(1)=1$, and that we wanted to prove the positivity of $F=1-2g+2g^2$ without noticing that $F=2(g-\frac12)^2+\frac12$. On an interval $[u,v']$ we only use $g(u)\leq g\leq g(v')$, and we bound each term by its worst case: the negative term $-2g$ is smallest for the largest value of $g$, and the positive term $2g^2$ for the smallest one. Hence
\be\label{app:toy}
F\geq F_{\min}[u,v']\equiv1-2\,g(v')+2\,g(u)^2\qquad\text{for all } u\leq v\leq v'\,.
\ee
Note that $F_{\min}[u,v']$ is not the value of $F$ at any point: the two terms are bounded at different values of $g$, as if $g$ could be equal to $g(v')$ in the first and to $g(u)$ in the second. This is what makes the bound safe, and also what makes it crude. On the whole interval, $F_{\min}[0,1]=1-2+0=-1$, which is inconclusive (in fact $F(0)=F(1)=1$), so we split. We get $F_{\min}[0,\frac12]=1-1+0=0$, still inconclusive, then $F_{\min}[0,\frac14]=1-\frac12+0=\frac12$ and $F_{\min}[\frac14,\frac12]=1-1+\frac18=\frac18$, and both intervals are accepted. On the other half, $F_{\min}[\frac12,1]=1-2+\frac12=-\frac12$; splitting, $F_{\min}[\frac34,1]=1-2+\frac98=\frac18$ is accepted, while $F_{\min}[\frac12,\frac34]=1-\frac32+\frac12=0$ requires one more splitting, into $[\frac12,\frac58]$ and $[\frac58,\frac34]$, with $F_{\min}=1-\frac54+\frac12=\frac14$ and $F_{\min}=1-\frac32+\frac{25}{32}=\frac9{32}$. The five intervals $[0,\frac14]$, $[\frac14,\frac12]$, $[\frac12,\frac58]$, $[\frac58,\frac34]$, $[\frac34,1]$ cover $[0,1]$, and $F>0$ is proved, with the certified lower bound $\frac18$: smaller than the true minimum $\frac12$, as a consequence of the worst-case treatment of the terms, but positive.

The rule for \eqref{app:F} is the same, with three ratios instead of one. In each monomial, every ratio is replaced by the endpoint value which makes that monomial smallest, given the sign of its coefficient: for instance, in $k_{34}\,bcd$, where $k_{34}>0$, by the lower endpoints of $b$, $c$ and $d$, and in $(h_4-h_1)\,bd^2$, where $h_4-h_1<0$, by the upper ones. For the terms grouped in the square bracket of \eqref{app:F}, one first bounds the bracket from below in this way, and then multiplies by the lower endpoint of $b$ if this bound is positive and by the upper endpoint if it is negative. Finally, since $b$, $c$, $d$ at the endpoints are themselves known only within the error of \eqref{app:tails}, one uses the lower bound of their value at $u$ and the upper bound of their value at $v'$; the conclusion is unaffected, only the margin shrinks.

It remains to make sure that these inequalities are verified exactly, and not up to rounding errors. The coefficients $f_{j,n}$ and the sign conditions on the polynomials of the previous subsection are handled exactly, as rational numbers. The remaining ingredients -- the Gamma functions in the constants $\gamma_j$, the trigonometric functions in $h_j$ and $k_{jk}$, the powers $v^{\nu_j}$ and the remainders in \eqref{app:tails} -- are irrational numbers, which are evaluated by interval arithmetic: each of them is replaced by an interval of rational numbers which is guaranteed to contain its exact value, and every operation is performed on intervals, so that all the rounding errors are automatically included in the result. 
The lower bound $F_{\min}[u,v']$ obtained in this way is a rational number which is rigorously smaller than $F$ on the interval. The outcome for the seven models, with the series truncated at order $N=64$ and the irrational constants evaluated with $192$ binary digits of precision, is summarized in Table~\ref{table:cut-certificate}; the same conclusions are already reached with $N=4$ and $96$ binary digits. Note that the certified lower bounds are considerably smaller than the actual minima of $F$ (for the quintic, $0.02$ versus $\simeq0.19$): the worst-case treatment of the terms is crude, but this only affects the margin, not the conclusion.

\begin{table}[tbp]
\centering
\small
\renewcommand{\arraystretch}{1.3}
\begin{tabular}{@{}lccccccc@{}}
\toprule
 & $Y_5$ & $Y_6$ & $Y_8$ & $Y_{10}$ & $Y_{3,4}$ & $Y_{4,6}$ & $Y_{2,12}$ \\
\midrule
number of intervals covering $0\leq v\leq1$ & 4 & 1 & 1 & 1 & 5 & 1 & 2 \\
lower bound on $F$ & $0.0214$ & $0.0777$ & $0.0306$ & $0.7811$ & $0.0115$ & $0.1011$ & $0.1955$ \\
\bottomrule
\end{tabular}
\caption{Proof of the positivity of the quadratic form \eqref{app:F} along the removed ray, for the seven models of Table~\ref{table:one-modulus-bounds}. The lower bounds are rounded down; the exact values, together with the list of intervals, are provided as an ancillary file.}
\label{table:cut-certificate}
\end{table}

\subsection{From the boundary to the interior}
\label{app:interior}

The operator $\xi$ is holomorphic on $\cald\cup\{0\}$ (Appendix~\ref{app:zeros}), its boundary values on the two sides of the removed ray satisfy \eqref{one-modulus-cut-bound}, it is continuous at the conifold singularity, where three solutions of \eqref{one-modulus-period-equation} are analytic and the fourth behaves as $(1-z)\log(1-z)$, so that all of them have finite limits, and it tends uniformly to $\xi(\infty)$ as $|z|\rightarrow\infty$ by \eqref{app:barnes}. Since a holomorphic function cannot have a larger modulus in the interior than on the boundary, we can apply this principle to the region $\cald\cap\{|z|<R\}$ with a small disk around $z=1$ removed, and then let $R\rightarrow\infty$ and shrink the disk. This gives $|\xi|\leq e^{-2\pi s_{\rm min}}$ on $\cald$. The inequality is strict in the interior, because $\xi$ is not constant, and on the removed ray by \eqref{one-modulus-cut-bound}; the value $e^{-2\pi s_{\rm min}}$ is approached only at $z=\infty$. This is \eqref{one-modulus-sharp-bound}. We stress that this argument does not use, and does not establish, that the map $t(z)$ is one-to-one on $\cald$ or on its boundary.

Finally, an AI-assisted semi-analytic proof of \Pred{cone} has also been obtained for some of the two-moduli models of Section~\ref{sec:two-moduli-examples}: model A and the other K3 fibration of \cite{Candelas:1993dm}, the degree-twelve hypersurface in $\mathbb{P}_{1^2,2^2,6}$. As in this appendix, the maximum-modulus argument of Appendix~\ref{app:interior} reduces the bounds \eqref{two-moduli-pred2} to a real region where the cuts of the periods overlap, the analogue of the removed ray, and there an integral representation of the periods, obtained by averaging over the K3 fiber, shows that they hold. Some steps of the argument are so far understood only partially, at leading order and numerically, and we hope to report on it in the future.

\section{Numerical reconstruction of the two-moduli moduli spaces}
\label{app:two-moduli}

This appendix describes how the numerical results of Section~\ref{sec:two-moduli-examples} are obtained: the periods, the samples, the choice of the fundamental domain, and the application to the one-modulus models of Section~\ref{sec:one-modulus-examples}.

\subsection{Periods}

Near the large-volume point $z_1=z_2=0$ the periods are given by power series \cite{Hosono:1993qy,Hosono:1994ax}. The regular one is
\be\label{app2:varpi0}
X^0=\varpi_0(z)=\sum_{n_1,n_2\geq0}c(n_1,n_2)\,z_1^{n_1}z_2^{n_2}\,,
\ee
with the coefficients of Table~\ref{table:two-moduli-periods}, and the two solutions with a single logarithm are $\varpi_i=\frac{1}{2\pi\ii}\big[\varpi_0\log z_i+B_i(z)\big]$, with
\be\label{app2:Bi}
B_i(z)=\sum_{n_1,n_2\geq0}c(n_1,n_2)\,h_i(n_1,n_2)\,z_1^{n_1}z_2^{n_2}\,,\qquad
h_i\equiv\frac{\partial\log c}{\partial n_i}\,.
\ee
Here the factorials are continued to non-integer arguments, so that the $h_i$ are combinations of the harmonic numbers $H_n=\sum_{k=1}^n\frac1k$:
\be\label{app2:hi}
\begin{aligned}
&{\rm A}:&\quad h_1&=4H_{4n_1}-3H_{n_1}-H_{n_1-2n_2}\,,&\qquad h_2&=2H_{n_1-2n_2}-2H_{n_2}\,,\\
&{\rm B}:&\quad h_1&=8H_{4n_1+n_2}-4H_{4n_1}-4H_{n_1}\,,&\qquad h_2&=2H_{4n_1+n_2}-2H_{n_2}\,,\\
&{\rm C}:&\quad h_1&=4H_{4n_1+n_2}+H_{n_1+n_2}-5H_{n_1}\,,&\qquad h_2&=H_{4n_1+n_2}+H_{n_1+n_2}-2H_{n_2}\,,\\
&{\rm D}:&\quad h_1&=3H_{3n_1+3n_2}-3H_{n_1}\,,&\qquad h_2&=3H_{3n_1+3n_2}-3H_{n_2}\,.
\end{aligned}
\ee
In model A the terms with $n_1<2n_2$ are absent from $\varpi_0$ but not from the $B_i$, where $c\,h_1$ is replaced by $(-1)^{n_1+1}(4n_1)!\,(2n_2-n_1-1)!/[(n_1!)^3(n_2!)^2]$ and $c\,h_2$ by $-2$ times the same expression. We normalize the periods so that $X^0=1$ at the large-volume point; then $X^i=\varpi_i$. The periods $\calf_I$ are obtained in the same way from the data of Table~\ref{table:two-moduli-models}, and they reproduce the GV invariants quoted in the main text.

\begin{table}[tbp]
\centering
\footnotesize
\renewcommand{\arraystretch}{2.0}
\setlength{\tabcolsep}{6pt}
\begin{tabular}{@{}ccl@{}}
\toprule
 & $c(n_1,n_2)$ & singular loci \\
\midrule
A & $\dfrac{(4n_1)!}{(n_1!)^3\,(n_2!)^2\,(n_1-2n_2)!}$ & $z_2=\tfrac14\,,\qquad (1-256z_1)^2=2^{18}z_1^2z_2$ \\
B & $\dfrac{[(4n_1+n_2)!]^2}{(4n_1)!\,(n_1!)^4\,(n_2!)^2}$ & $z_2=1\,,\qquad 256\,z_1=(1\pm\sqrt{z_2})^8$ \\
C & $\dfrac{(4n_1+n_2)!\,(n_1+n_2)!}{(n_1!)^5\,(n_2!)^2}$ & $z_2=1\,,\qquad (z_2-1)^5+z_1p(z_2)-2^{16}z_1^2=0$ \\
D & $\dfrac{(3n_1+3n_2)!}{(n_1!)^3\,(n_2!)^3}$ & $(1-27z_1-27z_2)^3=27^3z_1z_2$ \\
\bottomrule
\end{tabular}
\caption{Coefficients of the series \eqref{app2:varpi0} and singular loci of the Picard--Fuchs equations in the four models, in addition to the lines $z_i=0$ and $z_i=\infty$. In model C, $p(z_2)=512+2816z_2-320z_2^2+144z_2^3-27z_2^4$. On the locus $z_2=\frac14$ of model A the W-bosons are massless, on the locus $z_2=1$ of models B and C the flopping curves have zero size, and on the remaining loci, which form the mirror conifold locus, a hypermultiplet becomes massless, as at the mirror conifold point of the one-modulus models.}
\label{table:two-moduli-periods}
\end{table}

The series converge only near $z=0$. Elsewhere we integrate the Picard--Fuchs equations numerically, in double precision and with a relative tolerance of $10^{-12}$, along a path which starts in the region of convergence. We have checked that the result agrees with the series where both are available; that the periods transform by integral symplectic matrices around the singular loci; that the one-modulus results are recovered where a model reduces to its fiber, or to the Calabi--Yau obtained by contracting the flopping curves; that the images of models B and D have the expected symmetries; and that the extreme values of Table~\ref{table:two-moduli-results} are stable when the tolerance is varied. Very close to the singular loci the accuracy degrades, which is why the horns of model D are followed only down to $s^1\simeq0.08$.

\subsection{Samples and regions}

The sample points are drawn at random in $(z_1,z_2)$, uniformly in $\log|z_i|$ and in the phases of $z_i$, with additional points around the singular loci and in each of the regions which they separate. In model A the sample also contains points obtained by solving for $(z_1,z_2)$ at given ${\bm t}$; they lie on regular grids, and they are not drawn in Figure~\ref{fig:two-moduli-A}.

The colours of Figures~\ref{fig:two-moduli-A}--\ref{fig:two-moduli-D} are assigned as follows. In models A, B and C the mirror conifold locus contains two values of $z_1$ for each $z_2$, and a point belongs to the large-volume region (blue) if $|z_1|$ is smaller than both; in model D, if it comes before the mirror conifold locus on the line $z_2/z_1={\rm const.}$ which joins it to the large-volume point. The region of the collapsed divisor (orange) consists, in model A, of the points of this kind with $|z_2|>\frac14$ and, in model C, of the points with $|z_2|>4.5$ for which $|z_1|$ lies between the two values on the mirror conifold locus. All the remaining points are beyond the mirror conifold locus (green). The correspondence between these regions and the phases of the linear sigma model is described in Section~\ref{sec:two-moduli-examples}. The black dots are the points within a relative distance $3\times10^{-3}$ of the mirror conifold locus.

\subsection{The choice of the domain}

A fundamental domain assigns to each point $(z_1,z_2)$ a path from the large-volume point, up to deformations which do not cross the singular loci. In the one-modulus models this was done by removing the ray $[1,\infty)$ from the $z$-plane, which is also the choice selected by the rule described below, see Appendix~\ref{app2:one-modulus}.

In models A and B, fix $z_2$ and let $w=1/z_1$. Besides the large-volume point $w=\infty$ and the point $w=0$, the $w$-plane contains the two points $w_\pm(z_2)$ of the mirror conifold locus, which for $z_2\rightarrow0$ merge into the mirror conifold point $w=256$ of the K3 fiber. We cut it from $w_+$ to $w_-$, and from $w=0$ to a point of this first cut. Nothing fixes this point, and moving it changes the description of the points swept by the second cut by
\be\label{app2:Fricke}
X^0\ \rightarrow\ \calf_2-X^0\,,
\ee
up to an axion shift, where $\calf_2=\partial\calf/\partial X^2$; for $z_2\rightarrow0$ this is the duality $t^1\rightarrow-1/(2t^1)$ of the K3 fiber. We keep the description with the smaller $|X^0|$, that is, we place the cut where the two values of $|X^0|$ coincide; for $z_2\rightarrow0$ this is the arc $|t^1|^2=\frac12$ which bounds the standard fundamental domain of the fiber. Model C is treated in the same way, with cuts from $w_\pm$ to $w=0$. In model D the two candidates are the continuations along straight lines through the large-volume point and through the limit in which the model reduces to its elliptic fiber.

The rule does not use the saxions, but its effect on them is clear. In the discarded descriptions the smaller of the two volumes in \eqref{two-moduli-pred2} goes down to $0.47$ in model A and to $0.06$ in model B, and in model D the image approaches the tip $s^1=s^2=0$ of the cone; in those which are kept, the bounds of Table~\ref{table:two-moduli-results} hold. The rule is applied to these two candidates only: by going repeatedly around the mirror conifold locus, $X^0$ can be mapped to periods which vanish at ordinary points of the moduli space, so that minimizing $|X^0|$ over all the integral symplectic transformations would not be meaningful.

In model C a residual freedom remains. A region at large $|z_2|$, enclosed by the mirror conifold locus, can be reached through the limit $z_2\rightarrow0$ or through the K\"ahler cone of $Y'$ and its wall $s^1+4s^2=0$, and in neither description is $|X^0|$ systematically smaller. Figure~\ref{fig:two-moduli-C} uses the first, in which the wall of $\Delta_{\rm ext}$ is crossed only slightly, $s^1+4s^2\geq-0.121$, at $3\%$ of the points; the part of the region with $|z_2|>10^3$, where this description cannot be computed accurately, is not sampled. In the second, part of the image forms a tongue which extends from that wall into the wedge between $\Delta_{\rm ext}$ and $\overline\cale$, up to a point with $s^1+4s^2=-1$ and $s^1+s^2=\frac12$. In both, the image lies in $\overline\cale$, with $s^1\geq\frac12$ and $s^1+s^2\geq\frac12$, and not in $\Delta_{\rm ext}$.

Finally, we have looked for a domain whose image lies in $\Delta_{\rm ext}$. For each point we have considered the two descriptions above and those obtained from them by up to two further transformations around the singular loci, keeping those which are acceptable according to our rule and have $s^1\geq\frac12$. For about $1\%$ of the points, all close to the wall $s^1+4s^2=0$, none lies in $\Delta_{\rm ext}$: the best has $s^1+4s^2\geq-0.054$, and descriptions in $\Delta_{\rm ext}$ exist only with $s^1$ as small as $0.08$.

\subsection{The one-modulus models}
\label{app2:one-modulus}

The same procedure, applied to the seven models of Section~\ref{sec:one-modulus-examples}, gives Figure~\ref{fig:one-modulus-points}, and it reproduces their exact results. Each sample contains $21{,}500$ points of $\cald$, drawn at random uniformly in $\log|z|$ and in the phase of $z$, with additional points around the mirror conifold point and next to, and on, the two sides of the ray $[1,\infty)$. Since $s-s_{\rm min}\propto|z|^{-(\nu_2-\nu_1)}$ for large $|z|$, see \eqref{app:deviation}, the samples extend up to $|z|=10^{6/(\nu_2-\nu_1)}$, which is $10^{72}$ for $Y_{3,4}$ and $Y_{4,6}$. At all the points $s>s_{\rm min}$, and the smallest values, found among the points with the largest $|z|$, exceed $s_{\rm min}$ by $2$--$4\times10^{-7}$. Away from the unit circle the results agree with the series around $z=0$ and with the expression \eqref{app:barnes} to better than $10^{-11}$; they are stable when the tolerance is varied; and at the mirror conifold point, where the period $\calf_0=\partial\calf/\partial X^0$ vanishes, they reproduce the values $s_c$ of Table~\ref{table:one-modulus-bounds}.

As for the domain, a point which is not on the ray can be reached by passing above or below the mirror conifold point, and we find that the two continuations differ by
\be\label{app2:conifold}
X^0\ \rightarrow\ X^0\mp\calf_0\qquad\text{for}\quad\Im z\gtrless0\,,
\ee
with the other periods unchanged. On the ray the two values of $X^0$ are complex conjugate to each other, and $|X^0|$ is the same. At all the $20{,}500$ points of each sample which are not on the ray, $|X^0|$ is smaller in the continuation which does not cross it. This agrees with the behavior at large $|z|$ which follows from \eqref{app:barnes},
\be\label{app2:ratio}
\frac{|X^0\mp\calf_0|}{|X^0|}-1\ \simeq\ 2\,\Big|\frac{\gamma_2}{\gamma_1}\Big|\,\sin\big[\pi(\nu_2-\nu_1)\big]\,\sin\big[(\nu_2-\nu_1)\,|\arg z|\big]\;|z|^{-(\nu_2-\nu_1)}\,,
\ee
where $|\arg z|\leq\pi$: the right-hand side is positive, and it vanishes only on the ray. Hence the rule of the smallest $|X^0|$ selects the domain $\cald$, and the removed ray is the locus on which the two values of $|X^0|$ coincide. In the descriptions which are discarded, $s<s_{\rm min}$ at $18\%$ to $47\%$ of the points. Note that \eqref{app2:conifold} is not the transformation \eqref{app2:Fricke} of the two-moduli models: what is tested here is the rule, in a case in which the cut is not in doubt.

\begin{figure}[h!]
\centering
\includegraphics[width=0.6\textwidth]{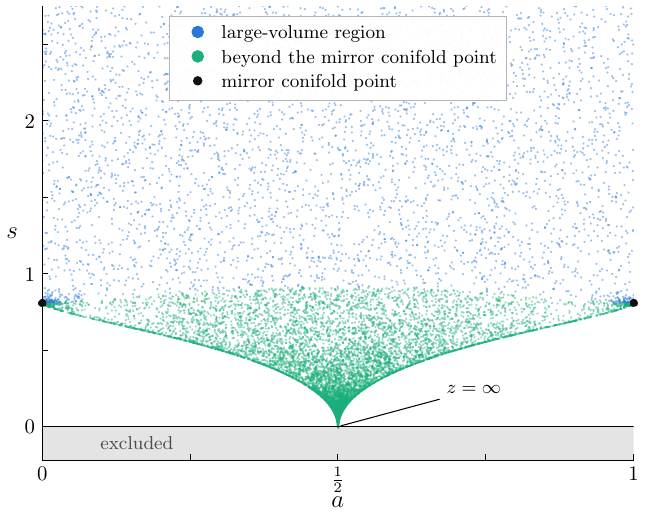}
\caption{The model $Y_{2,2,2,2}\subset\mathbb{P}^7$: the allowed points in the plane of $t=a+\ii s$, with the axion $a$ taken in the interval $[0,1]$, as in Figure~\ref{fig:one-modulus-points}. Each dot is a point of the domain $\cald$. Blue dots come from the region $|z|<1$, green dots from the region $|z|>1$, and the black dots are the mirror conifold point, at $a=0\simeq1$ and $s=s_c=0.807$. The lower edges of the image are the images of the two sides of the removed ray. They meet on the real axis at $t=\frac12$, the image of the point $z=\infty$, which is at infinite distance: the saxion is positive on $\cald$, and it tends to zero only there. The gray region $s<0$ is excluded by \Pred{cone}.}
\label{fig:one-modulus-Y2222}
\end{figure}

Finally, we have applied the same procedure to $Y_{2,2,2,2}\subset\mathbb{P}^7$ \cite{Libgober:1993hq}, the model with $d_{\max}=2$, in which all the exponents coincide, $\nu_j=\frac12$. Then \eqref{app:barnes} does not apply, and $z=\infty$ is a second point of maximal unipotent monodromy, at infinite distance \cite{Joshi:2019nzi}. The equation \eqref{one-modulus-period-equation} is mapped to itself by $z\rightarrow1/z$, $\varpi\rightarrow z^{-1/2}\varpi$, and correspondingly we find that the periods $\Pi=(X^0,X^1,\calf_0,\calf_1)^{\rm t}$ on $\cald$ obey
\be\label{app2:inversion}
\Pi(z)=N_\pm\,z^{-1/2}\,\Pi(1/z)\quad\text{for}\quad\Im z\gtrless0\,,\qquad
N_\pm=\left(\begin{array}{cccc}-1&0&\mp\frac12&\frac14\\[1pt]0&1&-\frac14&0\\[1pt]0&0&-1&0\\0&0&0&1\end{array}\right),   
\ee
where $N_\pm$ is symplectic and rational, but not integral; we have checked \eqref{app2:inversion} to 40 digits. Hence the periods at $|z|>1$ are given by the series around $z=0$, evaluated at $1/z$, and for $z\rightarrow\infty$ with $\Im z>0$
\be\label{app2:cusp}
t=\frac12-\frac{3}{4\tau}+\mathcal{O}(\tau^{-2})\,,\qquad \tau\equiv t(1/z)\simeq\frac{\ii}{2\pi}\log(2^8z)\,,
\ee
so that $t\rightarrow\frac12$ and $s\simeq3\pi/(2\log|z|)\rightarrow0^+$; for $\Im z<0$ the axion is shifted by $-1$. We have computed $t$ on $21{,}500$ points chosen as for the other models, up to $|z|=10^{72}$, and, by means of \eqref{app2:inversion}, on $3{,}000$ more points up to $|z|\simeq10^{6\times10^5}$. The result is shown in Figure~\ref{fig:one-modulus-Y2222}. At all these points $s>0$, with $s=0.807$ at the mirror conifold point, and at all those which are not on the ray $|X^0|$ is again smaller in the continuation which does not cross it. Hence $\inf_\cald s=0$, as \eqref{one-modulus-sharp-bound} would give for $d_{\max}=2$, and this value is approached only at infinite distance.

\bibliographystyle{jhep}
\bibliography{references}

\end{document}